\documentclass[12pt]{article}

\usepackage{url}
\usepackage{mathtools}
\usepackage[margin=1in]{geometry}

\usepackage{booktabs}
\usepackage{tabularx}
\usepackage{ragged2e}
\usepackage{array}
\usepackage{makecell}
\usepackage{multirow}
\usepackage{graphicx}
\usepackage{enumitem}
\usepackage{amsfonts,amsmath, amssymb, amsthm}
\newtheorem{proposition}{Proposition}
\newtheorem{corollary}{Corollary}
\newtheorem{remark}{Remark}
\newcommand{\indep}{\perp \!\!\! \perp}
\newcommand{\E}{\mathbb E}

\newcommand{\supp}{\text{supp}}
\usepackage{algorithm}
\usepackage{algpseudocode}
\usepackage{pdflscape}
\newcolumntype{P}[1]{>{\RaggedRight\arraybackslash}p{#1}}
\newcolumntype{Y}{>{\RaggedRight\arraybackslash}X}
\newcolumntype{L}[1]{>{\RaggedRight\arraybackslash}p{#1}}
\newcolumntype{C}[1]{>{\Centering\arraybackslash}p{#1}}
\usepackage{hyperref}
\hypersetup{colorlinks=true, linkcolor=blue, citecolor=blue, urlcolor=black}
\usepackage{pifont}
\usepackage{comment}
\usepackage{xcolor}

\usepackage[section]{placeins}

\makeatletter
\renewcommand\paragraph{\@startsection{paragraph}{4}{\z@}%
  {1.25ex \@plus .5ex \@minus .2ex}%
  {-0.75em}%
  {\normalfont\normalsize\bfseries}}
\makeatother

\usepackage{caption}
\newcolumntype{L}[1]{>{\raggedright\arraybackslash}m{#1}}
\newcolumntype{C}[1]{>{\centering\arraybackslash}m{#1}}

\newcolumntype{Y}{>{\raggedright\arraybackslash}X}

\usepackage[numbers,sort&compress]{natbib}

\begin{document}

\title{Few-Shot Causal Effect Estimation for New Continuous Treatments via Foundation Model Embeddings}
\author{Sophie M. Woodward$^{1}$ \quad James C. Kitch$^{1}$ \quad Mauricio Tec$^{2}$\\[2pt]
Francesca Dominici$^{1}$ \quad Claudio Battiloro$^{3}$\\[8pt]
$^{1}$Harvard University \quad $^{2}$Amazon AGI \quad $^{3}$Brown University}
\date{}
\maketitle

\begin{abstract}
 Estimating exposure–response functions (ERFs) for continuous treatments is a central problem in causal inference. Existing methods are typically developed for a fixed treatment type and do not address few-shot settings, where a new, sparsely observed treatment is of interest. In many such settings, structured but complex multimodal attributes of the new treatment, such as text descriptions of environmental exposures or graph-structured representations of chemical properties, may be available. Pretrained foundation models, including large language and vision models, can now encode these attributes as embeddings, i.e., as low-dimensional vectors in which treatments with similar properties plausibly lie close together. Here, we study ERF estimation for a new, sparsely observed continuous treatment by borrowing information from multiple datasets involving other treatments, confounders, and outcomes. Viewing each treatment type as a task, we propose a transfer framework that combines task-specific outcome models using weights based on embeddings of treatment attributes. Our method is lightweight, interpretable, and compatible with distributed or privacy-constrained settings. A theoretical analysis characterizes how task similarity, sample size, and covariate shift determine when borrowing across tasks is beneficial. Finally, experiments on synthetic and real-world data demonstrate the effectiveness of our framework for estimating ERFs of new treatments in few-shot settings.
\end{abstract}

\newpage
\section{Introduction}

Estimating the exposure–response function (ERF), which characterizes the relationship between a continuous treatment and an outcome, is a central problem in causal inference with observational data. Existing methods for ERF estimation typically focus on
a fixed treatment type for which treatment, confounder, and outcome data are sufficiently observed. %
These include parametric and semi-parametric models \citep{steenland2004practical,cork2025methods}, matching and balancing approaches \citep{fong2018covariate,wu2024matching, vegetabile2021nonparametric}, doubly-robust approaches \citep{kennedy2017non, westling2020causal, colangelo2025double}, and neural network-based methods \citep{bica2020estimating, collier2021neural, nie2021quasi, schwab2020learning, zhang2022exploring}. 

\paragraph{Motivation.} In many applications, the treatment of interest is new, rare, or imprecisely measured. %
For example, clinical decisions may require effect estimates for new pharmaceuticals or rare treatment regimens before substantial outcome data have accumulated. Similarly, environmental health and policy evaluation may study (possibly location-specific) exposures, pollutants, or policies whose effects have not been estimated due to data scarcity. In these settings, two additional sources of information may be available: (i) observed data for related treatment types, and (ii) rich, potentially multimodal attributes describing each treatment type, including the treatment of interest. %
These attributes may include chemical structure graphs, text descriptions of physicochemical properties, or satellite-derived images of regional air pollution. %
Here, pretrained foundation models, such as large language and vision models, offer an important opportunity \citep{vaswani2017attention,brown2020language}. %
These models encode complex, heterogeneous, multimodal data as low-dimensional vectors, or \textit{embeddings} \citep{bengio2013representation}. %
By pretraining on large and diverse datasets, distances in embedding space can capture semantic, structural, or functional similarity, so treatments with similar attributes plausibly lie close together. A natural idea is therefore to estimate the ERF of a new treatment by borrowing information across treatment types through embeddings of their attributes, based on the intuition that nearby treatments may also have similar effects on outcomes. However, this raises new statistical challenges. Most notably, valid transfer relies on assumptions linking embedding distances to similarities in causal nuisance functions, e.g., the outcome and treatment models. It is also unclear how covariate shift across datasets, sample sizes, estimation error, and embedding distances jointly determine performance.

\paragraph{Contribution.} In this paper, we address these gaps and study ERF estimation for a new continuous treatment by borrowing information, through embeddings, from datasets involving previously observed treatments, confounders, and outcomes. We consider a \textit{few-shot} setting in which only a limited number of complete observations are available for the new treatment. Our contributions are as follows:
\begin{description}[leftmargin=0pt, labelindent=0pt, itemsep=0pt, topsep=0pt, parsep=0pt]
    \item[C1: Few-shot causal transfer with embeddings.] By framing ERF estimation for each treatment type as a \textit{task}, we provide a new estimator of the ERF that uses embeddings of treatment attributes to guide transfer across tasks. Specifically, we estimate the target ERF by combining task-specific outcome model estimators using kernel weights that depend on embedding distances and task-specific estimation difficulty. We learn a low-complexity weighted distance that identifies embedding directions predictive of cross-task differences in outcome models. The resulting estimator adaptively balances borrowing from related source tasks against relying on limited target task data. Our method is lightweight, interpretable, and compatible with distributed or privacy-constrained settings.

    \item[C2: Theoretical guarantees.] We provide finite-sample and asymptotic bounds characterizing the roles of sample size, covariate shift, source task estimation error, and embedding distance. The estimator remains consistent when its weights either concentrate on the target task or favor well-estimated source tasks that approach the target in embedding space. In the latter regime, borrowing can improve on the rate guarantee of the target-only estimator.

    \item[C3: Real-world experiments.] Two large-scale real-world applications showcase the performance of our method. The first estimates ERFs relating cumulative fluid balance to length of ICU stay under each antibiotic regimen in MIMIC-Sepsis \citep{huang2025mimic,johnson2023mimic}, using embeddings of textual descriptions of the antibiotics to borrow information across regimens. The second estimates ERFs relating annual fine particulate matter (PM$_{2.5}$) exposure to mortality among Medicare beneficiaries within each state, using embeddings of satellite-derived images of aerosol optical depth to borrow information across states. In both experiments, kernel weighting with embeddings and descriptors has the lowest mean RMISE across ten target tasks for every target sample size up to 100, reducing mean RMISE by 8--21\% and 7--19\% relative to the strongest baseline. The learned task weights reflect clinical and geographic information, respectively.
\end{description}

\section{Related work}
\label{sec:related-work}

\paragraph{Transportability and causal transfer.} 
Transportability methods study how causal effects generalize across populations or environments \citep{pearl2022external, degtiar2023review, bareinboim2016causal}, often by accounting for differences in the distributions of effect modifiers \citep{degtiar2023review, zeng2025efficient}. %
Related transfer, meta-learning, and federated approaches borrow information across datasets through data-driven similarities, weights, or representations \citep{aloui2023transfer, iwata2024meta, han2025federated, vo2021federated, vo2022adaptive, tan2022tree}. %
With some exceptions \citep{lim2025estimation}, these works primarily focus on estimating effects of binary treatments. In contrast, we consider transfer across \textit{continuous treatment types} to estimate the shape of the entire target exposure-response curve, even in parts of the exposure range with few target observations. We allow both the conditional outcome distribution and the treatment density to vary across datasets. To make this transfer tractable, we assume that these conditional distributional shifts are governed by treatment attributes.

\paragraph{Embeddings and foundation models in causal inference.} A growing body of work uses text, image, and video representations %
in causal inference \citep{feder2022causal, egami2022make}, to adjust for confounding \citep{keith2020text, roberts2020adjusting, mozer2020matching, veitch2020adapting, weld2022adjusting, zhang2023causal, mozer2023leveraging, klaassen2024doublemldeep}. These representations are used as effect modifiers \citep{bach2024adventures}, as auxiliary variables in proximal causal inference \citep{chen2024proximal}, to annotate outcomes \citep{cadei2025prediction}, or to adjust for the rest of a text or image containing the treatment \citep{pryzant2021causal, gui2022causal, imai2025genai, nakamura2026genaipowereddynamiccausal, imai_causal_2026, nakamura2026causalinferencevideofeatures}. Whereas these methods use embeddings to describe attributes of an individual unit, we leverage embeddings to represent \textit{treatment types} across studies. A separate line of work pretrains foundation models on simulated or semi-synthetic data and then uses them to estimate causal effects in new datasets \citep{zhang2023towards, balazadeh2025causalpfn, robertson2025pfn, ma2025foundation, sauter2025activa}, including those with continuous treatments \citep{stith2026causal}. %
These causal foundation models typically represent treatments as values or labels, without incorporating descriptions or other attributes of treatment types. 
Here, we instead use foundation models as fixed encoders of multimodal treatment attributes to guide borrowing across treatment types. We then estimate causal effects using an interpretable weighted combination of task-specific outcome models.

\paragraph{New and structured treatments.} Recent methods estimate causal effects of graph- or image-valued treatments, including treatments not observed during training  %
\citep{kaddour2021causal, harada2021graphite, thorat2024see}. 
In federated causal inference, \citet{makhija2024federated} use language model embeddings of treatment descriptions to estimate individual effects of unseen treatments across sites. In chemical screening, \citet{moran2021bayesian} use molecular structure to predict dose-response curves for untested compounds. In drug development settings, \citet{couetoux2025predicting} and others \citep{blanchon2026causal, hetzel_predicting_2022} provide frameworks to combine molecular or pathway embeddings with observational data to predict outcomes under untested drugs. %
The most closely related approach is CaML \citep{nilforoshan2023zero}, which uses treatment attributes, such as drug embeddings derived from knowledge graphs, to predict the CATE of a new treatment in a zero-shot setting. Unlike our approach, CaML considers binary treatment comparisons, does not use any target observations, and its theoretical guarantee bounds error averaged over the treatment distribution rather than for a specific target treatment. To our knowledge, no prior work borrows across treatment types to estimate the ERF of a new continuous treatment from observational data with limited target observations.

\paragraph{Task similarity in transfer learning.} Task similarity guides source selection and model adaptation in transfer and meta-learning \citep{zamir2018taskonomy, achille2019task2vec, chen2020mate, liu2025wasserstein}. These approaches typically estimate task similarity from labeled task data, so their similarity estimates depend on the amount and quality of the training data. \citet{isele2016using} avoid this problem by using hand-crafted task descriptors to learn new policies without training data, including reinforcement learning. More broadly, theoretical work characterizes when shared representations or common task environments improve prediction \citep{baxter2000model, maurer2016benefit, tripuraneni2020theory}, and shows that borrowing from misaligned task data can cause negative transfer \citep{wu2020understanding}. 
We study this question for ERF estimation of a new continuous treatment with limited target observations, using embeddings of complex multimodal treatment attributes to represent task similarity. Our analysis characterizes how embeddings, covariate shift, and task sample sizes jointly affect error.

\section{Problem setup}
\label{sec:setup}
We consider independent units indexed by $i=1,\ldots,n$, each associated with measured covariates $X_i \in \mathbb{R}^p$, a continuous treatment intensity $Z_i \in \mathbb{R}$, a continuous outcome $Y_i \in \mathbb{R}$, a task label $S_i \in \{0,1,2,\ldots\}$, and task attributes $a_{S_i}$. Each task corresponds to a distinct treatment type. For the MIMIC-Sepsis experiment, in one task $Z_i$ may represent cumulative fluid balance in combination with Cefepime, while in another $Z_i$ may represent cumulative fluid balance with Amoxicillin. For the air pollution experiment, in one task $Z_i$ may represent the PM$_{2.5}$ mixture in California, while in another $Z_i$ may represent the PM$_{2.5}$ mixture in Pennsylvania.  %

For task $s$, let $N_s := \sum_{i=1}^n \mathbf{1}(S_i=s)$ denote the \textit{task sample size}, and let $\mathcal D_s := \{(X_i,Z_i,Y_i):S_i=s\}$ denote the corresponding \textit{task dataset}. We index the target task by
$s=0$ and refer to tasks $s\neq 0$ as source tasks. Throughout, we consider a \textit{few-shot} setting in which only a small number of complete target task observations are available, i.e. $ \mathcal D_0 := \{(X_i,Z_i,Y_i):S_i=0\},  N_0 := |\mathcal D_0| \ll N_s$ for all source tasks $s\neq 0$. Let $\mathcal{S}_n := \{s: N_s>0\}$ be the set of observed tasks, and let $\mathcal S_{\mathrm{tr},n}:=\mathcal S_n\setminus\{0\}$ be the set of observed source tasks. %

Each task $s$ is accompanied by observed attributes $a_s\in\mathcal A$ describing the corresponding treatment type. These attributes may be multimodal: for example, $a_s$ may encode the molecular structure of a chemical pollutant, or it may be an unstructured text description of a pollutant or clinical intervention. We assume access to a fixed embedding model
\begin{align}
    \varphi: \mathcal{A} \to \mathbb{R}^d,
\end{align}
and write $e_s:=\varphi(a_s)$ for the embedding of task $s$. The attributes, and therefore the embeddings, are observed for all tasks, including the target task.

In the MIMIC-Sepsis experiment, we construct treatment attributes $a_s$ from structured text describing the clinical sepsis interventions and obtain embeddings $\varphi(a_s)$ of these textual descriptions using the large language model ClinicalBERT \citep{alsentzer2019publiclyavailableclinicalbert}. In the air pollution experiment, the treatment attributes $a_s$ are satellite-derived images of aerosol optical depth (AOD), and we %
obtain embeddings $\varphi(a_s)$ using DINOv3 \citep{simeoni2025dinov3}. %

For each $n$, we assume
$S_1,\ldots,S_n\overset{\mathrm{iid}}{\sim}P_{S,n}$,
where $P_{S,n}$ is a distribution on $\{0,1,2,\ldots\}$
with possibly countably infinite support.
Write $p_{0,n}:=\Pr(S_i=0)>0$ and assume
$np_{0,n}\to\infty$.
The task-conditional distributions
$P_{X,Z,Y\mid S=s}$ do not depend on $n$. Conditional on $S_i =s$, covariates, treatment, and outcome are generated as
\begin{align}
    X_{i} \sim P_{X \mid S=s},\qquad
Z_{i} \sim P_{Z \mid X,S=s}, \qquad
Y_{i} \sim P_{Y \mid Z,X,S=s}.
\end{align}
Thus, the covariate distribution, treatment assignment mechanism, and outcome regression may all vary across tasks.
Let $Y_{i}(z)$ denote the potential outcome for unit $i$ under treatment intensity $Z_i = z \in (0,1)$ \citep{imbens2015causal}. Within each task, we assume: (i) consistency, $Y_i = Y_i(z)$ if $Z_i = z$; (ii) conditional ignorability within each task,
$
Z_i \indep Y_i(z) \mid X_{i}, S_i=s \text{ for all } z \in (0,1),
$
and (iii) positivity, the conditional density $f_{Z\mid X,S}(z\mid x,s)$
is bounded away from zero for all $z \in (0,1)$ and $x \in \mathrm{supp}(X\mid S=s)$ for each
$s$. Appendices \ref{suppsec:mimic} and \ref{suppsec:airpoll} discuss the plausibility of these assumptions in the real-world data experiments.

\begin{figure}
    \centering
    \includegraphics[width = 0.75\linewidth]{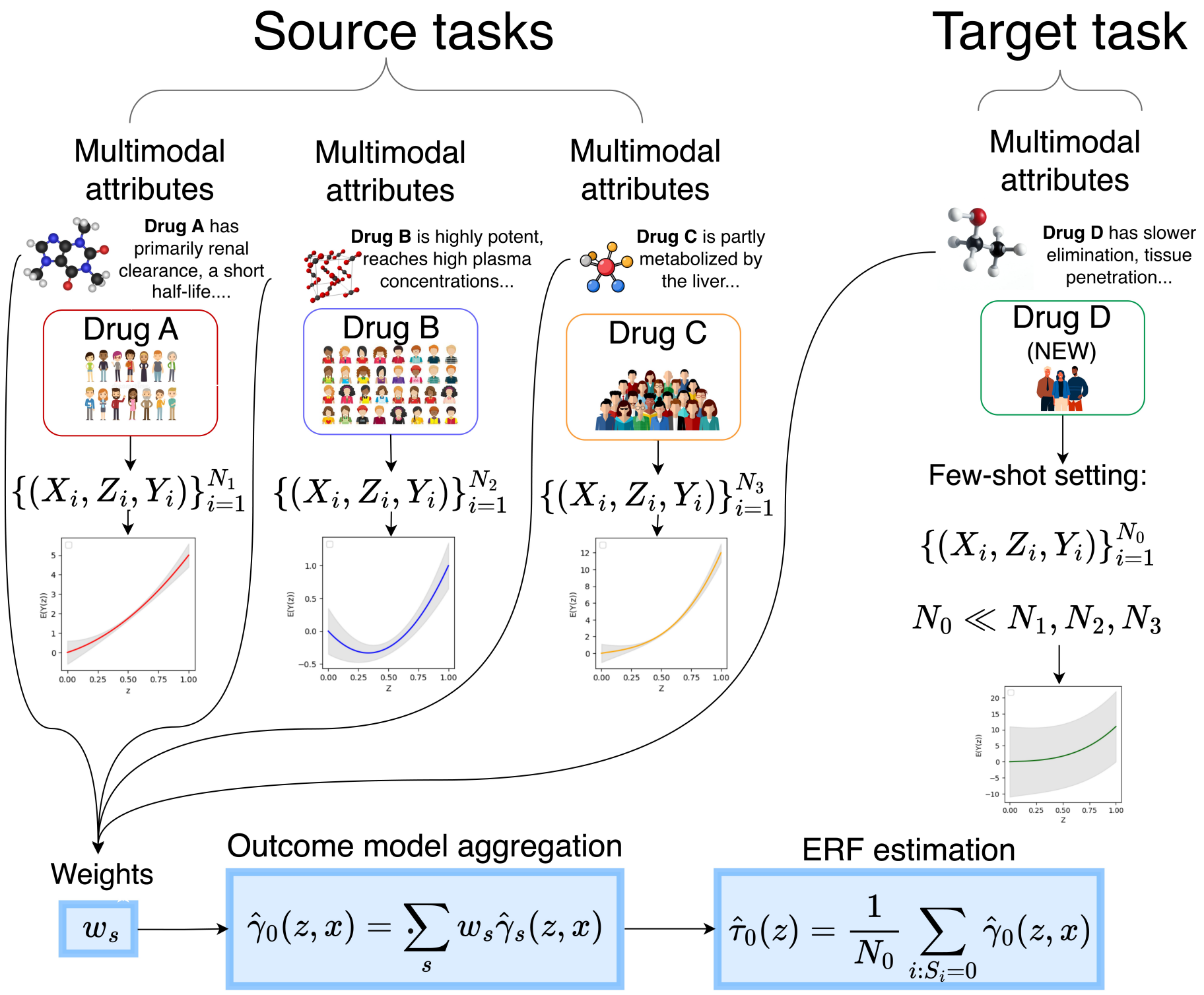}
    \caption{Illustration of the embedding-based transfer framework for ERF estimation.
    }
    \label{fig:diagram}
\end{figure}

Under these assumptions, the exposure-response function (ERF) $\tau_s(z)$ for task $s$ is identified by
\begin{align}
\MoveEqLeft[4]\tau_s(z)
:= \E[Y_i(z)\mid S_i=s]
 = \E[\gamma_s(z,X_i)\mid S_i=s],\\
\gamma_s(z,x)
&:= \E[Y_i\mid Z_i=z,X_i=x,S_i=s]. \label{eq:outcome_model}
\end{align}
We estimate $\tau_{0}(z)$ in a %
few-shot regime by leveraging information from related tasks. Figure \ref{fig:diagram} provides an overview of our problem setting and approach.

\section{Few-shot ERF estimation with embeddings}
\label{sec:fewshot}

The target task ERF could be estimated directly from the $N_0$ complete target task observations,
$\{(X_i,Z_i,Y_i):S_i=0\}$. However, this estimator is expected to be imprecise because $N_0$ is small. We instead borrow information from source tasks using weights that depend on source-target similarity in embedding space and task-specific estimation difficulty.

For each task $s$, recall the outcome model $\gamma_s$ as defined in (\ref{eq:outcome_model}). We estimate $\gamma_s$ using only observations from task $s$, yielding $\hat\gamma_s(z,x)$. %
In our implementation, we use $K$-fold averaging within each task: for fold $k$, $\hat\gamma_s^{(-k)}$ is fit on $\mathcal D_s\setminus\mathcal D_s^{(k)}$, and $\hat\gamma_s(z,x)=K^{-1}\sum_{k=1}^K\hat\gamma_s^{(-k)}(z,x)$.

Given task-specific outcome model estimators $\{\hat{\gamma}_{s}:s\in\mathcal S_{\mathrm{tr}}\cup\{0\}\}$, we then estimate the outcome model in the target task by a weighted combination of the source and target task estimators: 

\begin{align}
\hat{\gamma}_0^{\mathrm{fs}}(z,x)
&=
\sum_{s\in\mathcal S_{\mathrm{tr}}\cup\{0\}}
w_{s}\hat{\gamma}_s(z,x),\\
\hat{\tau}_0^{\mathrm{fs}}(z)
&=
\frac{1}{N_0}\sum_{i:S_i=0}
\hat{\gamma}_0^{\mathrm{fs}}(z,X_i),\label{eq:fewshot-estimator}
\end{align}
with $ w_{s} \geq 0, \sum_{s \in \mathcal{S}_{\mathrm{tr}}\cup\{0\}} w_{s} = 1.$

\paragraph{Theoretical properties.} %

Our goal is to understand when borrowing from other treatment types can improve estimation of the target ERF. When target data are limited, borrowing from larger source tasks can reduce reliance on an imprecisely estimated target outcome model. It can also introduce bias if the source and target outcome models differ. To quantify this trade-off, we first derive a finite-sample error bound at a given treatment intensity \(z\) for a fixed embedding distance and weighting rule. The bound separates the contribution of error in estimating the task-specific outcome models from the bias that can arise when borrowing across tasks. The key assumption is A3, which links distance in embedding space to similarity between source and target outcome models. This condition allows information to be borrowed across tasks. The proposition also motivates our weighting rule, which favors source tasks with larger sample sizes and treatment embeddings closer to the target.

\begin{proposition}[Finite-sample bound]
\label{prop:fs_finite_sample}
Fix $z \in (0,1)$ and $\eta \in (0,1)$. %
Consider the estimator in \eqref{eq:fewshot-estimator}, writing $w_{n,s}$ for $w_s$ and $\mathcal{S}_{\mathrm{tr},n}$ for $\mathcal{S}_{\mathrm{tr}}$ to make their dependence on $n$ explicit. Suppose the following assumptions hold.
\begin{enumerate}
    \item[\textnormal{(A1)}] \textbf{Target sample.} $N_0>0$ and $\Pr(S=0)>0$.
    
    \item[\textnormal{(A2)}] \textbf{Uniform boundedness and stability.} There exist $B_0, H_z < \infty$ with $B:= B_0 + 2H_z$ such that
    $
    \sup_{x\in\supp(P_{X\mid S=0})}|\hat\gamma_0^{\mathrm{fs}}(z,x)|\le B_0
    $
    almost surely, and, whenever target samples \(D,D'\) of size \(N_0\) differ in one observation,
\(
\sup_{x\in\supp(P_{X\mid S=0})}
|\hat\gamma_{0,D}^{\mathrm{fs}}(z,x)
-\hat\gamma_{0,D'}^{\mathrm{fs}}(z,x)|
\le \frac{H_z}{N_0}.
\)
    
   \item[\textnormal{(A3)}] \textbf{Task smoothness in embedding space.} There exist $L(z) < \infty$ and a pseudometric\footnote{A pseudometric satisfies the usual metric axioms except that $\delta(e,e')=0$ need not imply $e=e'$. For simplicity, we refer to $\delta$ as a distance throughout.} $\delta$ on $\mathbb R^d$ such that for every $s \in \mathcal{S}_{\mathrm{tr},n}$,
    $
    \sup_{x \in \supp(P_{X \mid S=0})}
    \bigl|\gamma_s(z,x) - \gamma_0(z,x)\bigr|
    \le
    L(z)\delta(e_s, e_0).
    $

    \item[\textnormal{(A4)}] \textbf{Bounded covariate shift.} For every $s \in \mathcal{S}_{\mathrm{tr},n}$, $P_{X \mid S=0} \ll P_{X \mid S=s}$ and
\[
\left\| dP_{X \mid S=0}/dP_{X \mid S=s} \right\|_{\infty} \leq C
\]
for some $C < \infty$.
    
    \item[\textnormal{(A5)}] \textbf{Task-specific estimation rates.} There exist $\alpha, \beta > 0$ and constants $K, K_0 < \infty$ such that, with probability at least $1-\eta/2$ simultaneously over all $s\in \mathcal{S}_{\mathrm{tr},n} \cup \{0\}$,
    \begin{align*}
\E_{P_{X\mid S=s}}
\bigl|
\hat{\gamma}_s(z,X)-\gamma_s(z,X)
\bigr|
&\le
K N_s^{-\alpha}
\hspace{0.1in }\forall s\in\mathcal{S}_{\mathrm{tr},n},\\
\E_{P_{X\mid S=0}}
\bigl|
\hat{\gamma}_0(z,X)-\gamma_0(z,X)
\bigr|
&\le
K_0 N_0^{-\beta}.
\end{align*}
\end{enumerate}

Then, with probability at least $1-\eta$,
\begin{align}
    \bigl|
\hat{\tau}_0^{\mathrm{fs}}&(z)-\tau_0(z)
\bigr|
\le
B\sqrt{\frac{2\log(4/\eta)}{N_0}}
+
K_0 w_{n,0}N_0^{-\beta}\notag\\
&
\hspace{0.3in}+
CK\sum_{s \in \mathcal{S}_{\mathrm{tr},n}} w_{n,s}N_s^{-\alpha}
+
L(z)\sum_{s \in \mathcal{S}_{\mathrm{tr},n}} w_{n,s}\delta(e_s,e_0). \label{eq:estimation_rates}
\end{align}
\end{proposition}

Proposition \ref{prop:fs_finite_sample} identifies the terms that control the finite-sample error of the few-shot kernel weighting estimator. The first term is a target covariate averaging error and decreases with the number of target task observations, $N_0$. The second term is the target task estimation error, weighted by $w_{n,0}$, and also decreases with $N_0$. The third term is a weighted source task estimation error. It is smaller when the source task sample sizes $N_s$ are large and is amplified by the covariate shift constant $C$. The final term is the embedding mismatch bias, which is small when the weighting scheme places most of its mass on source tasks whose embeddings are close to the target embedding $e_0$.

Assumption A3 requires that differences between the source and target outcome models are bounded by embedding distances, pointwise in $z$ and uniformly over the covariate support in the target task. This assumption reflects the intuition that treatments with similar attributes should have similar effects on the outcome, conditional on covariates. For example, this may be reasonable in pharmacology, where molecular structure can inform cellular response \citep{chen2015relating} or in nutrition, where co-administered supplements can inform metabolic response \citep{repin2017investigation}. However, this assumption may fail when embeddings do not capture outcome-relevant treatment attributes, or when baseline outcome levels differ across tasks even
after conditioning on $X$ and these differences are not explained by
the embeddings. In such cases, it may still be plausible to assume that contrasts of the outcome model, $\gamma_s(z,x)-\gamma_s(z_0,x)$, or its derivative with respect to exposure $\partial \gamma_s(z,x)/ \partial z $, vary smoothly with embedding distance. Corollary \ref{cor:fs_contrasts_derivatives} in Appendix A provides corresponding error bounds under the appropriate smoothness and estimation assumptions. %

The decomposition in (\ref{eq:estimation_rates}) suggests two regimes for consistency. In the first, the target task dominates: if $w_{n,0}\stackrel{p}{\to}1$, then the source task contributions vanish, and consistency does not require the source task embeddings to approach the target task embedding. In the second, borrowing is beneficial: the estimator may place non-negligible weight on source tasks, provided that the weighted source task estimation error and weighted embedding mismatch bias are asymptotically negligible. In this regime, borrowing can improve the rate guarantee relative to the target-only estimator,
\(
\hat{\tau}_0^{\mathrm{tgt}}(z)
=
\frac{1}{N_0}\sum_{i:S_i=0}\hat{\gamma}_0(z,X_i),
\)
which has rate
\(
|
\hat{\tau}_0^{\mathrm{tgt}}(z)-\tau_0(z)
|
=
O_p\!(N_0^{-1/2}+N_0^{-\beta}).
\)
Together, these regimes show that the few-shot kernel weighting estimator can fall back on the target task for robustness or exploit well-matched source tasks for improved efficiency.

\begin{corollary}[Two regimes for few-shot consistency]
\label{cor:fs_consistency_informal}
Suppose the conditions of Proposition \ref{prop:fs_finite_sample} hold uniformly in $n$, and suppose the source and target task outcome model estimators satisfy the rates in (A5) with probability tending to one. Suppose
also that the embedding distances $\delta(e_s, e_0)$ are uniformly bounded, i.e. $\sup_n \sup_{s \in \mathcal S_{\mathrm{tr},n}} \delta(e_s, e_0) < \infty$. Then, for each fixed $z\in(0,1)$, the following hold.

\begin{enumerate}
    \item \textbf{Target task dominance.} If
    $w_{n,0}\stackrel{p}{\to}1$, then
    \(
    \hat\tau_0^{\mathrm{fs}}(z)\stackrel{p}{\to}\tau_0(z).
    \)

    \item \textbf{Beneficial borrowing.} If, for some deterministic sequence
    $r_n\to0$,
    \[\hspace{-0.3in}
    \sum_{s\in\mathcal S_{\mathrm{tr},n}} w_{n,s}N_s^{-\alpha}=O_p(r_n),\hspace{-0.1in}
    \sum_{s\in\mathcal S_{\mathrm{tr},n}} w_{n,s}\delta(e_s,e_0)=O_p(r_n),
    \]
    \[\hspace{-0.2in}\text{ then }
    \bigl|\hat\tau_0^{\mathrm{fs}}(z)-\tau_0(z)\bigr|
    =
    O_p\!\left(N_0^{-1/2}+w_{n,0}N_0^{-\beta}+r_n\right).
    \]
\end{enumerate}
\end{corollary}
In particular, if $w_{n,0}N_0^{-\beta}=O_p(r_n)$, then
\(
    \bigl|\hat\tau_0^{\mathrm{fs}}(z)-\tau_0(z)\bigr|
    =
    O_p\!(N_0^{-1/2}+r_n).
\) Thus, when $r_nN_0^\beta=o_p(1)$ and $\beta<1/2$, the few-shot kernel weighting estimator improves on the target-only rate guarantee $O_p(N_0^{-1/2}+N_0^{-\beta})$. Appendix \ref{suppsec:corollaries} provides a formal statement of this corollary. 

\paragraph{Choice of weights $w_{s}$.}
Proposition \ref{prop:fs_finite_sample} suggests that the weights should balance three sources of error: source task estimation error, embedding mismatch bias, and target task estimation error. For a source task, the relevant quantities are its estimation difficulty and its distance from the target task in embedding space. For the target task, the relevant quantity is its own estimation difficulty. Thus, source tasks should receive substantial weight only when their combined transfer cost, namely source task estimation error plus embedding mismatch bias, is small relative to the difficulty of estimating the outcome model in the target task directly.

As a practical implementation, we give the target task a weight $w_0\in[0,1]$ and let the source tasks share the remaining weight: 

\begin{align}
w_s &= (1-w_0)\,\frac{\exp(-R_s/\lambda)}{\sum_{t\in\mathcal S_{\mathrm{tr}}}\exp(-R_t/\lambda)},\quad s\in\mathcal S_{\mathrm{tr}},\label{eqn:fewshot-scores}\\
R_s &= \delta(e_s,e_0)+\kappa q_s,\qquad w_0=\frac{b^2}{b^2+v_0},\label{eqn:target-weight}
\end{align}
where $q_s$ measures the estimation difficulty of source task $s$; we use $q_s=N_s^{-1/2}$. Here $\lambda>0$ controls the concentration of the source task weights and $\kappa\ge 0$ the penalty on poorly estimated source tasks. %
In practice, we select $(\lambda,\kappa)$ by leave-one-task-out validation on the source tasks closest to the target, and set $w_0$ by comparing the resulting validation error $b^2$ with the bootstrap variance $v_0$ of the target-only estimator (Algorithm~\ref{alg:fewshot}). The weight $w_0$ balances the variance of target-only estimation against the potential bias from borrowing from the source tasks: it approaches 1 when $v_0$ is small relative to $b^2$ and 0 when $v_0$ is large by comparison. Moreover, this choice of $w_0$ is analogous to empirical Bayes shrinkage for normal means \citep{morris1983parametric}. In the real-world data experiments, we stabilize the learned distance and the tuning by repeating this procedure on 20 random subsets (bags) of 90\% of the source tasks and averaging the resulting weights, which remain nonnegative and sum to one.

The distance $\delta$ in \eqref{eqn:fewshot-scores} may be fixed a priori or learned. We consider a learned weighted distance,
\begin{align}
      \delta_A(e_s,e_0)=\|e_s-e_0\|_M,
  \quad M=A^\top A\succeq 0,
\end{align}
where $\|v\|_M := \|A v \|_2$, and a low-rank or diagonal $A$ is estimated from discrepancies between source task outcome model estimates. This allows the kernel weights to discover embedding directions that are predictive of cross-task outcome model discrepancies, while using a low-complexity parameterization to limit overfitting. %
The distance-learning procedure is target-blind: it uses only data from the source tasks and target covariates. Details are provided in Appendix \ref{suppsec:learned-distance}.

\section{Experiments}
\label{sec:experiments}
In this section, we examine the performance of the proposed estimator in comparison with several baseline methods. We compare estimators with root mean integrated squared error (RMISE) relative to the target task ERF. Details on baselines, outcome model estimation, hyperparameters, and sensitivity analyses are given in Appendix \ref{suppsec:baselines}, and code is available at \url{https://github.com/NSAPH-Projects/causal_learning/}.

\paragraph{Baselines.} We compare kernel weighting with the following methods. \textit{Target-only} fits the outcome model on the $N_0$ target observations alone. \textit{Naive pooling} fits a single outcome model to all source and target data, ignoring task identity. \textit{Pooling with embeddings} adds the task embedding as a covariate to this pooled model. \textit{Meta-learning}, our adaptation of CaML \citep{nilforoshan2023zero}, trains one model that maps exposure, covariates, and the task embedding to the task-specific outcome model estimates, and evaluates it at the target embedding. In the real-world data experiments, we also include \textit{pooling with descriptors}, which adds hand-crafted task descriptors (antibiotic indicators in MIMIC-Sepsis, census-region indicators in air pollution) as covariates to the pooled model, and a \textit{kernel weighting} variant that concatenates these descriptors with the embeddings.

\paragraph{Synthetic data experiments.} The synthetic data experiments are designed to study how performance varies with the key quantities emphasized in Proposition \ref{prop:fs_finite_sample}, namely covariate shift, embedding distances, the number of source tasks, source task sample sizes, and target task sample size. We additionally evaluate whether the proposed estimator exhibits the two regimes suggested by the theory: borrowing from well-matched source tasks and falling back on the target task when transfer is unreliable. We evaluate the estimator in a controlled synthetic setting where Assumptions (A1)--(A5) are satisfied by construction. Each replicate contains one target task and $K$ source tasks, with task embeddings $e_s\in\mathbb R^d$; see %
Appendix \ref{suppsec:synthetic-experiment}. 
We estimate the target ERF and vary five quantities highlighted by the proposition: covariate shift, the number of source tasks, source task sample sizes, source-target embedding distances, and the number of complete target task observations.  %

\begin{figure}[!ht]
    \centering
    \includegraphics[width = 0.7\linewidth]{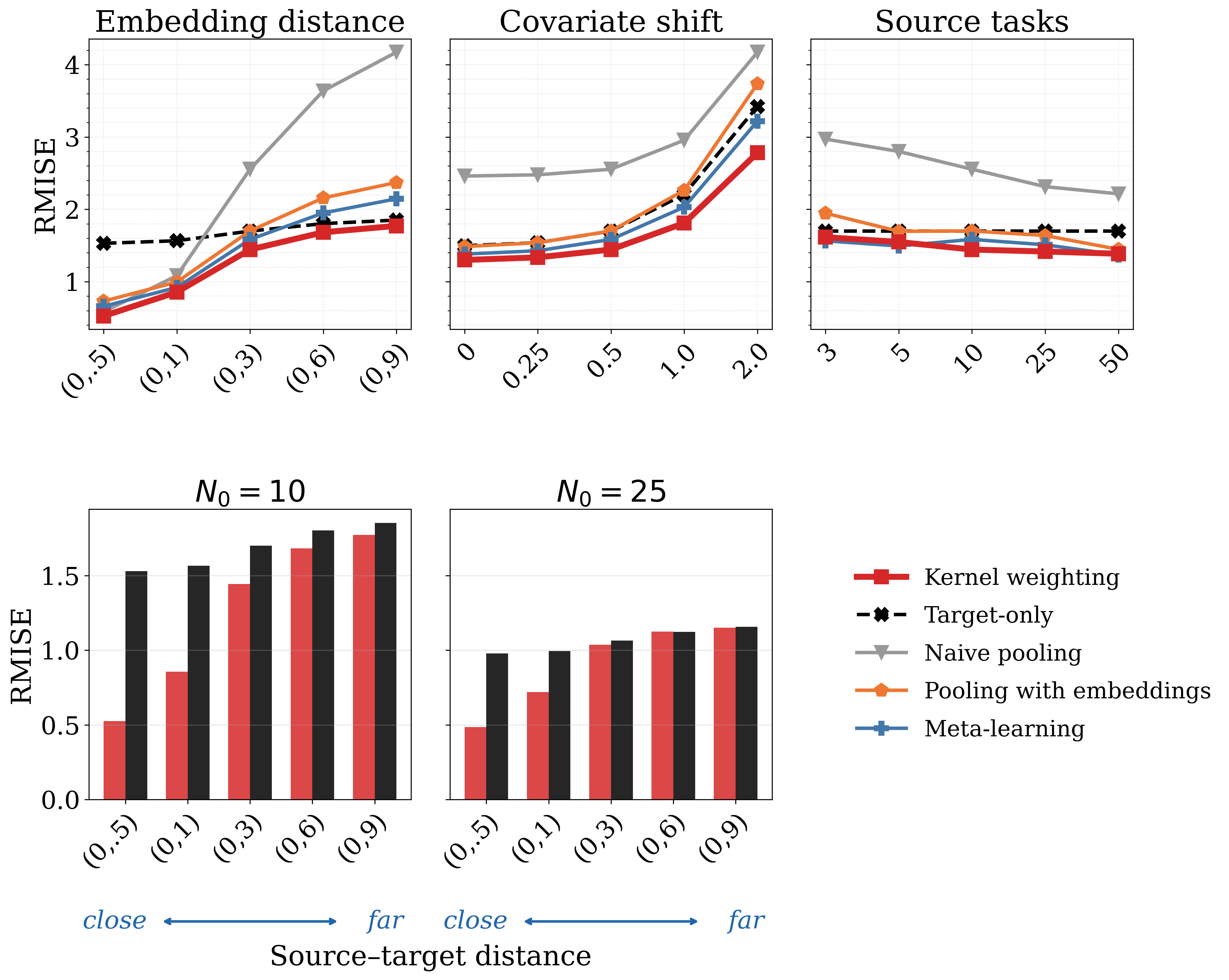}

    \caption{Few-shot ERF estimation on synthetic data. \textit{Top panels:} RMISE averaged over $1000$ replications as each experimental factor is varied while the others are held at their baseline values, setting $N_0 = 10$. %
    \textit{Bottom panels:} RMISE of the few-shot kernel weighting estimator versus a target-only estimator as source–target embedding distance and target sample size vary.}
    \label{fig:synthetic}
\end{figure}

Figure \ref{fig:synthetic} summarizes some of the synthetic results. Consistent with Proposition \ref{prop:fs_finite_sample}, estimation error increases with source-target embedding distance and with covariate shift across tasks, while error decreases as the number of source tasks increases. Crucially, the few-shot estimator provides the largest gains over target-only estimation when $N_0$ is small and source tasks
are close to the target in embedding space. As source tasks become more distant from the target, the performance of the few-shot kernel weighting estimator approaches that of the target-only estimator, reflecting the shift in weight toward the target task, thus providing evidence for Corollary \ref{cor:fs_consistency_informal}. %

\paragraph{Real-world data experiments.} We evaluate the proposed estimator in two large-scale real-world data experiments. The first relates cumulative fluid balance to  length of stay in MIMIC-Sepsis among ICU patients (see Appendix \ref{suppsec:mimic}). Thirty treatment types are defined by 24-hour cumulative fluid balance paired with a specific antibiotic regimen. We use the ClinicalBERT text foundation model \cite{alsentzer2019publiclyavailableclinicalbert} to embed natural language descriptions of the antibiotic regimen, %
which characterize the regimen and its route of administration. Previous work suggests that pharmacokinetic interactions between drugs and fluids may influence the relationship between fluid balance and outcomes \citep{pavrizkova2021impact, ronaldo2024impact}. This motivates using the embeddings to identify regimens with similar conditional outcome models after adjustment for patient characteristics. We use the ten treatment types with the largest number of observations as held-out target tasks, and we estimate the ERF $\tau_0(z)$ between cumulative fluid balance and length of ICU stay. %

The second experiment is a nationwide analysis relating fine particulate matter exposure (PM$_{2.5}$) to mortality among Medicare beneficiaries (see Appendix \ref{suppsec:airpoll}). We define 48 treatment types, one for each state in the contiguous United States, representing state-specific PM$_{2.5}$ mixtures. For each state, we use the DINOv3 Satellite vision foundation model \cite{simeoni2025dinov3} to %
embed state-wide satellite images of aerosol optical depth (AOD). AOD reflects aerosol properties
that depend partly on PM$_{2.5}$ composition \citep{zhu2024importance}, and previous work suggests that PM$_{2.5}$ composition may influence the PM$_{2.5}$-mortality association \citep{chung2015associations, henneman2023inequitable, aguilera2021fine}. These images may therefore be informative about similarities in exposure-response relationships across states. We again use the ten treatment types with the largest number of observations as held-out target tasks, and we estimate the ERF $\tau_0(z)$ between PM$_{2.5}$ exposure and mortality.

For each target task, we use all available target observations to estimate the reference ERF. To emulate a few-shot setting, we retain only $N_0$ target observations, fit each estimator using the source data and limited target data, and compare the estimates against the full-data reference using root mean integrated squared error (RMISE). For kernel weighting, we reduce embeddings to $25$ principal components and learn a low-rank distance.

\begin{table}[!ht]
\centering
\caption{RMISE relative to the target-only estimator: mean RMISE over the 10 target tasks divided by that of target-only. Values below 1 indicate lower error than target-only. The last row of each panel divides the mean RMISE of kernel weighting (embeddings + descriptors) by that of the baseline with the lowest mean RMISE at that $N_0$ (naive pooling in MIMIC-Sepsis and meta-learning in air pollution, at every $N_0$). Standard error across targets in parentheses (computed by bootstrap resampling of the target tasks). Bold: lowest ratio in each column.}
\label{tab:ratio-target}
\small
\resizebox{\linewidth}{!}{%
\begin{tabular}{lccccc}
\toprule
Method & $N_0=5$ & $N_0=10$ & $N_0=20$ & $N_0=50$ & $N_0=100$ \\
\midrule
\multicolumn{6}{c}{\textit{MIMIC-Sepsis}} \\
\midrule
\multicolumn{6}{l}{Kernel weighting (ours)} \\
\quad Embeddings & 0.12 (0.01) & 0.24 (0.04) & 0.37 (0.06) & 0.57 (0.08) & 0.74 (0.11) \\
\quad Embeddings + descriptors & \textbf{0.11} (0.01) & \textbf{0.22} (0.05) & \textbf{0.34} (0.06) & \textbf{0.51} (0.08) & \textbf{0.68} (0.10) \\
\addlinespace
\multicolumn{6}{l}{Baselines} \\
\quad Naive pooling & 0.12 (0.02) & 0.27 (0.04) & 0.42 (0.07) & 0.64 (0.09) & 0.85 (0.15) \\
\quad Pooling with descriptors & 0.39 (0.15) & 0.65 (0.16) & 0.82 (0.17) & 1.00 (0.16) & 1.10 (0.15) \\
\quad Pooling with embeddings & 0.39 (0.11) & 0.94 (0.23) & 1.01 (0.13) & 1.07 (0.08) & 1.15 (0.08) \\
\quad Meta-learning & 0.31 (0.08) & 0.68 (0.18) & 0.97 (0.23) & 1.22 (0.20) & 1.15 (0.13) \\
\cmidrule(lr){1-6}
\makecell[l]{\textit{Kernel weighting (embeddings + descriptors)}\\\textit{relative to best competitor}} & 0.92 (0.13) & 0.81 (0.10) & 0.81 (0.11) & 0.80 (0.12) & 0.79 (0.11) \\
\midrule
\multicolumn{6}{c}{\textit{Air pollution}} \\
\midrule
\multicolumn{6}{l}{Kernel weighting (ours)} \\
\quad Embeddings & 0.03 (0.03) & 0.31 (0.07) & 0.42 (0.09) & 0.59 (0.11) & 0.66 (0.13) \\
\quad Embeddings + descriptors & \textbf{0.02} (0.03) & \textbf{0.27} (0.05) & \textbf{0.38} (0.07) & \textbf{0.54} (0.10) & \textbf{0.62} (0.13) \\
\addlinespace
\multicolumn{6}{l}{Baselines} \\
\quad Naive pooling & 0.02 (0.03) & 0.31 (0.06) & 0.45 (0.09) & 0.68 (0.14) & 0.79 (0.17) \\
\quad Pooling with descriptors & 0.03 (0.03) & 0.32 (0.07) & 0.47 (0.11) & 0.71 (0.17) & 0.82 (0.21) \\
\quad Pooling with embeddings & 0.03 (0.03) & 0.31 (0.06) & 0.46 (0.09) & 0.69 (0.12) & 0.80 (0.14) \\
\quad Meta-learning & 0.02 (0.03) & 0.30 (0.07) & 0.44 (0.11) & 0.66 (0.17) & 0.76 (0.19) \\
\cmidrule(lr){1-6}
\makecell[l]{\textit{Kernel weighting (embeddings + descriptors)}\\\textit{relative to best competitor}} & 0.93 (0.24) & 0.91 (0.24) & 0.88 (0.22) & 0.82 (0.20) & 0.81 (0.20) \\
\bottomrule
\end{tabular}}
\end{table}

Table \ref{tab:ratio-target} illustrates the results. In the MIMIC-Sepsis experiment, the two kernel weighting estimators have the lowest mean RMISE across the ten targets at every $N_0 \le 100$. Relative to its best competitor, naive pooling, kernel weighting with embeddings and descriptors reduces mean RMISE by 8--21\%. Per target, it is significantly more accurate than naive pooling (difference larger than twice its standard error over the ten subsampling seeds) at nearly every $N_0 \le 100$ for five of the ten targets, with 27--53\% lower RMISE on average. These five targets with significant gains are those for which Assumption A3 holds most clearly at the source tasks that receive the largest weights (Appendix \ref{suppsec:mimic-results}). The largest advantage occurs at $N_0 = 5$ for the task corresponding to the antibiotic regimen Sulfamethoxazole/Trimethoprim, where kernel weighting with embeddings and descriptors has RMISE $0.010$, compared with $0.020$ for naive pooling, $0.039$ for meta-learning, $0.100$ for pooling with embeddings, $0.195$ for the target-only baseline, and $0.459$ for pooling with descriptors. As $N_0$ grows, the weight on the target task increases and the estimator converges to the target-only estimator, as reflected by Corollary~\ref{cor:fs_consistency_informal}.

In the air pollution experiment, kernel weighting with embeddings and descriptors again has the lowest mean RMISE across the ten targets at every $N_0 \le 100$. Relative to its best competitor, meta-learning, kernel weighting with embeddings and descriptors reduces mean RMISE by 7--19\%. Per target, it is significantly more accurate than meta-learning at every $N_0 \leq 100$ for five of the ten states, with 46--66\% lower RMISE on average. Gains are largest where Assumption A3 holds most clearly at the most heavily weighted source tasks, as in MIMIC-Sepsis, although the pattern is less consistent across states (Appendix \ref{suppsec:airpoll-results}). The largest advantage at $N_0 = 10$ occurs for Ohio, where kernel weighting with embeddings and descriptors has RMISE $0.31 \times 10^{-3}$, compared with $0.89 \times 10^{-3}$ for naive pooling, $0.96 \times 10^{-3}$ for meta-learning, $1.07 \times 10^{-3}$ for pooling with descriptors, $1.12 \times 10^{-3}$ for pooling with embeddings, and $3.30 \times 10^{-3}$ for the target-only baseline. As $N_0$ grows, kernel weighting approaches the target-only estimator.

\begin{figure}[!htbp]
    \centering
    \textbf{\small MIMIC-Sepsis}\par
\smallskip
\includegraphics[width = 0.8\linewidth]{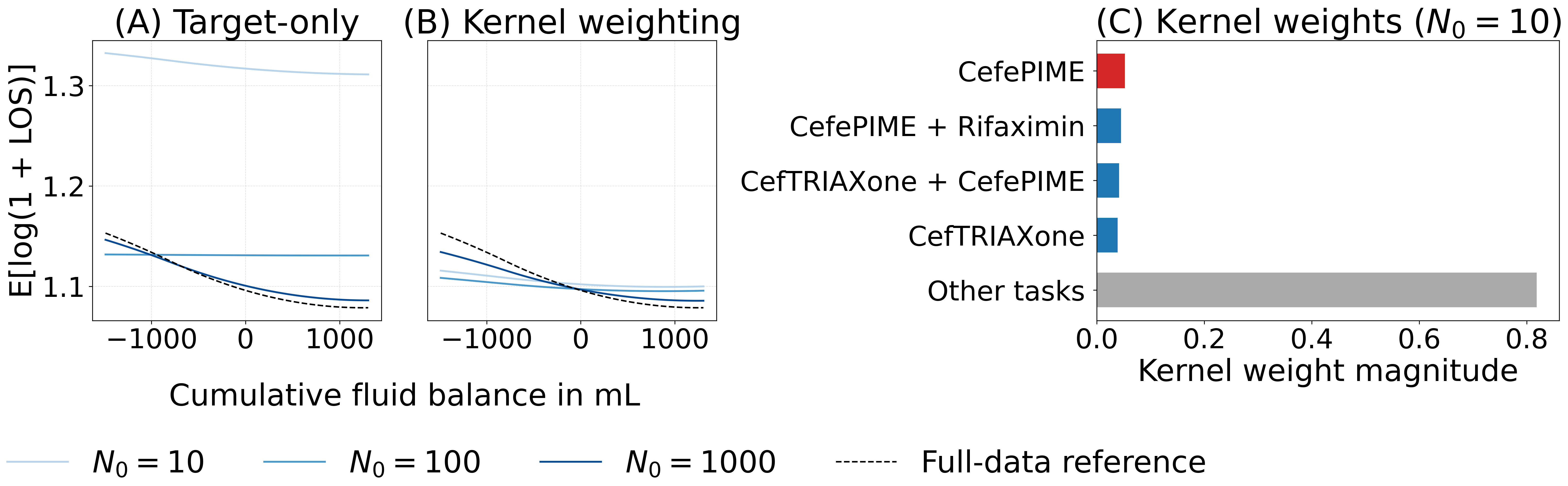}\par
\smallskip
    \textbf{\small Air pollution}\par
\smallskip
\includegraphics[width = 0.8\linewidth]{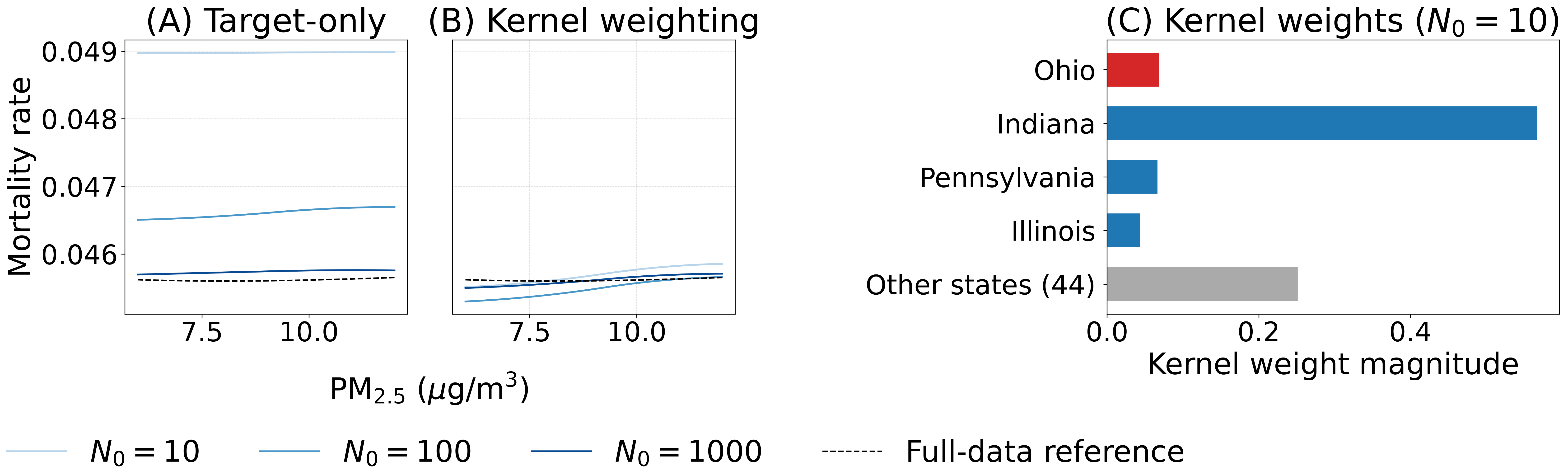}
    \caption{Panels (A) and (B) compare the kernel weighting and target-only ERF estimates across target task sample sizes $N_0 \in \{10,100, 1000\}$. Panel (C) shows the task weights used by the few-shot estimator for $N_0 = 10$. \textit{Top:} MIMIC-Sepsis; the held-out target task corresponds to cumulative fluid balance among patients receiving Cefepime. \textit{Bottom:} Air pollution; the held-out target task corresponds to the PM$_{2.5}$ mixture in Ohio.}
    \label{fig:mimic-sepsis}
\end{figure}

\begin{figure}[!ht]
    \centering
    \begin{minipage}[c]{0.26\linewidth}
        \centering
        \textbf{\small MIMIC-Sepsis}\par\smallskip
        \includegraphics[width=\linewidth]{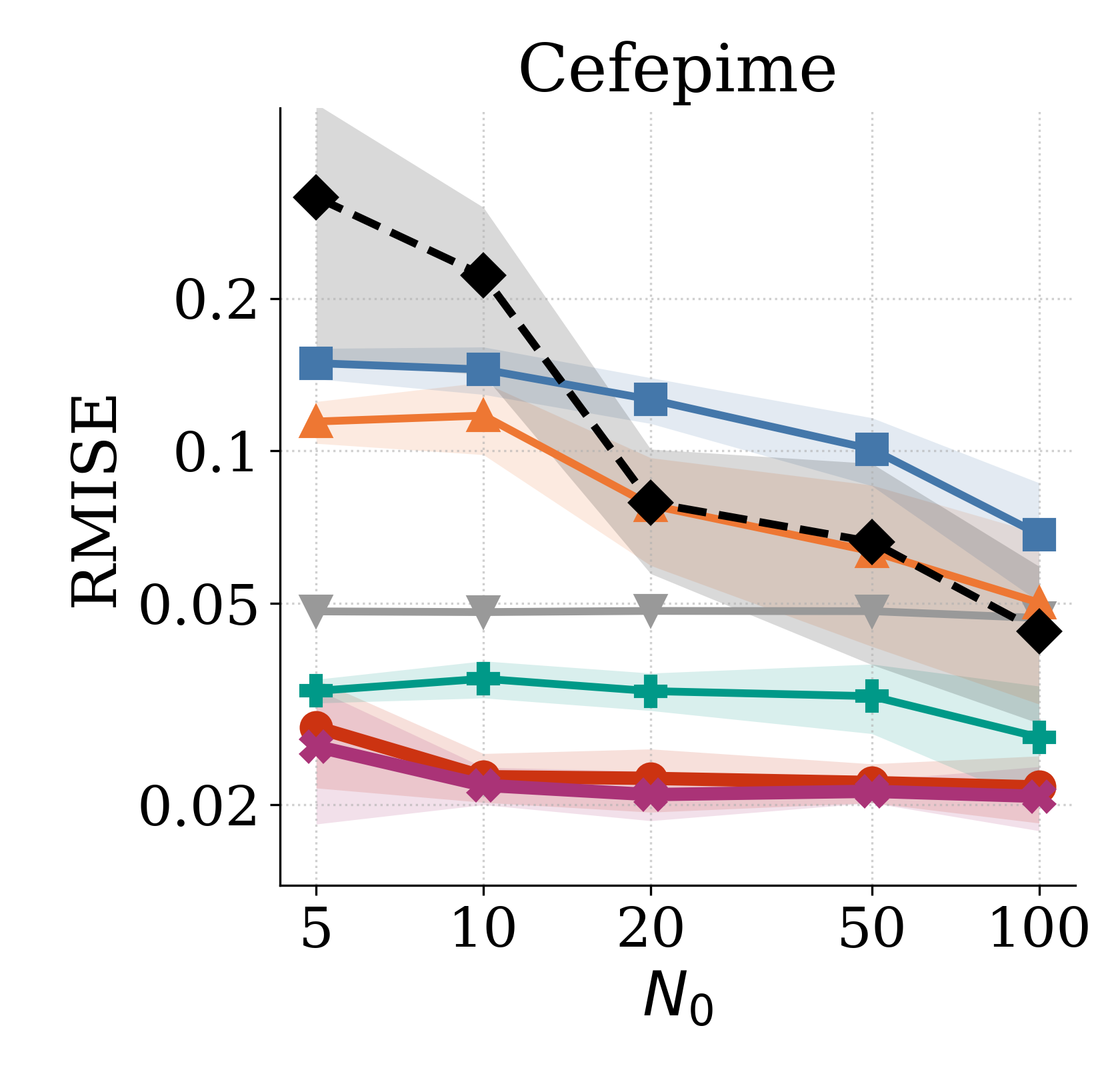}
    \end{minipage}\hfill
    \begin{minipage}[c]{0.26\linewidth}
        \centering
        \textbf{\small Air pollution}\par\smallskip
        \includegraphics[width=\linewidth]{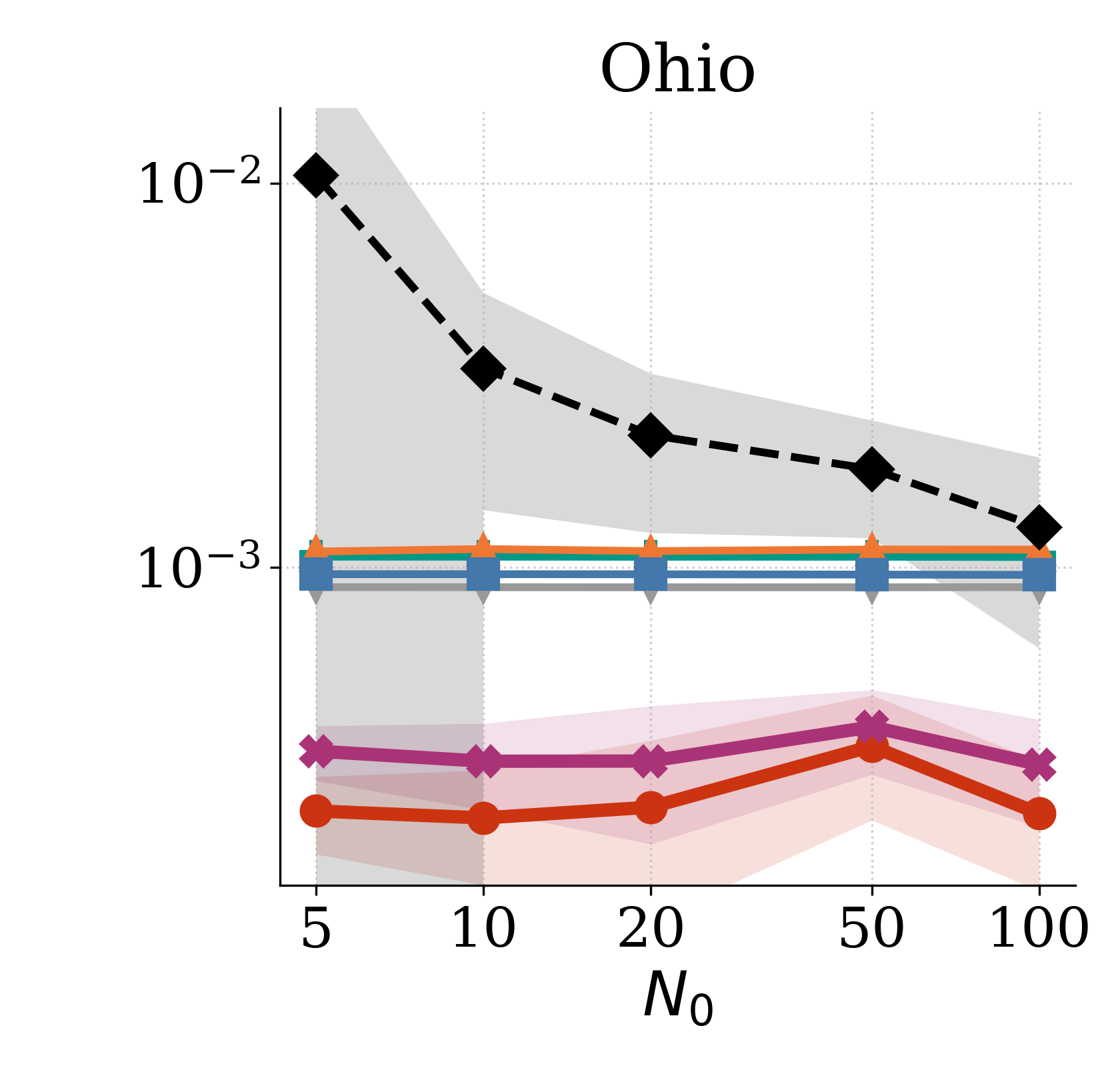}
    \end{minipage}\hfill
    \begin{minipage}[c]{0.25\linewidth}
        \centering
        \includegraphics[width=\linewidth]{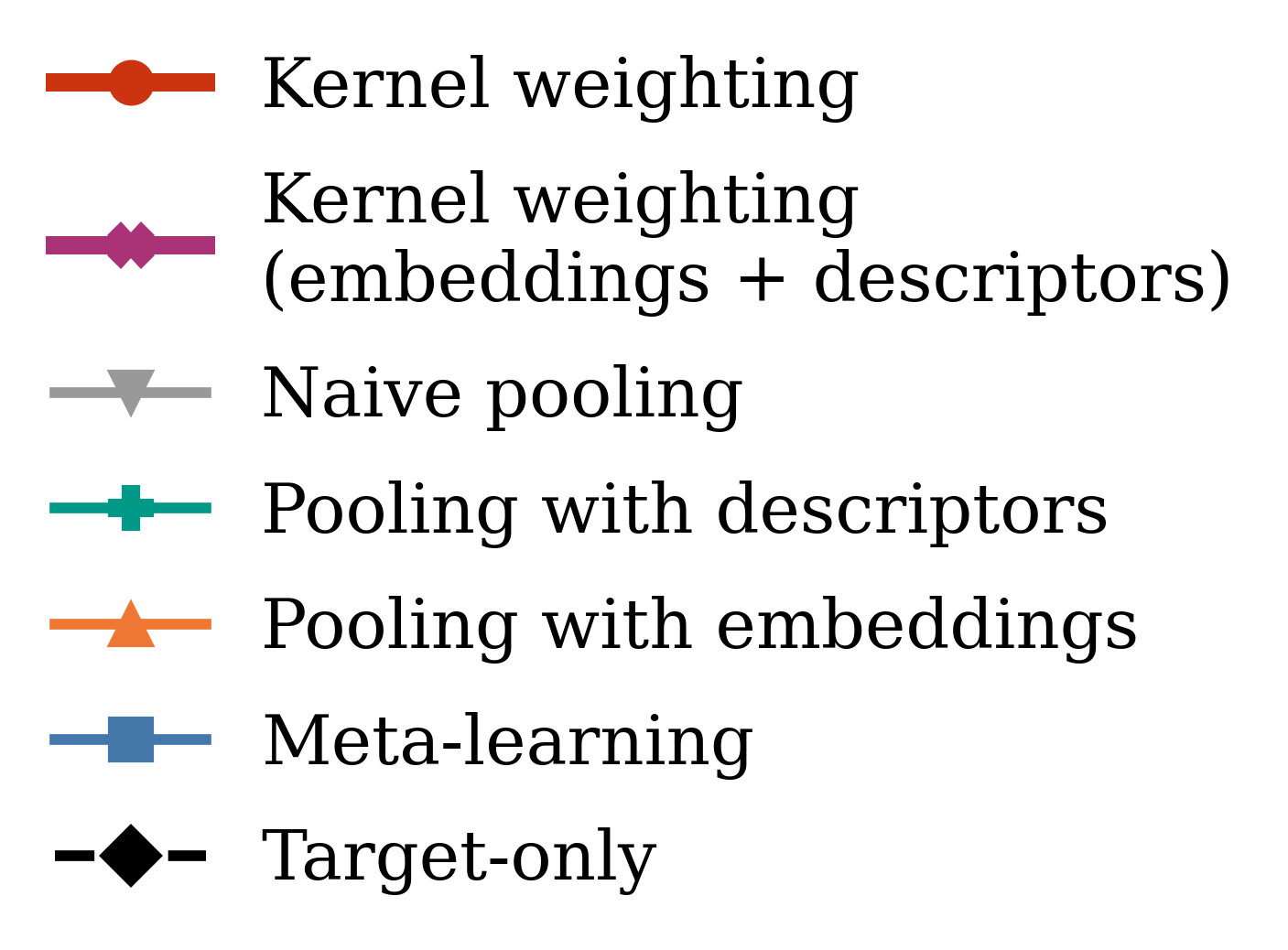}
    \end{minipage}
    \caption{RMISE relative to the full-data reference versus $N_0$ for Cefepime in MIMIC-Sepsis and Ohio in air pollution. Lines show means and shaded bands $\pm 1.96$ standard errors over ten target subsampling seeds. Results for all targets are in Appendices~\ref{suppsec:mimic-results} and~\ref{suppsec:airpoll-results}.}
    \label{fig:target-rmise}
\end{figure}

In both experiments, the kernel weights provide an interpretable summary of the borrowing mechanism. Figure \ref{fig:mimic-sepsis} compares ERF estimates from the target-only and kernel weighting estimators and shows the corresponding task weights for small $N_0$.  
As the target sample size $N_0$ increases, both estimators approach the full-data reference. 
In the MIMIC-Sepsis experiment, with cumulative fluid balance under Cefepime as the target task, the second- and third-largest task weights at $N_0 = 10 $ are assigned to antibiotic regimens that also include Cefepime. %
In the air pollution experiment, with Ohio's PM$_{2.5}$ mixture as the target task, the largest source weights at $N_0 = 10$ go to Indiana, Pennsylvania, and Illinois, two of which border Ohio.
Figure~\ref{fig:target-rmise} compares RMISE across all methods for these two targets. These examples illustrate the intended behavior of the embedding-based transfer framework: the few-shot estimator borrows most heavily from similar, well-represented source tasks while increasing the weight on the observed target task data as $N_0$ grows. %

\begin{figure}[!ht]
    \centering
   \textbf{\small MIMIC-Sepsis}\par
\smallskip
   \includegraphics[width = 0.8\linewidth]{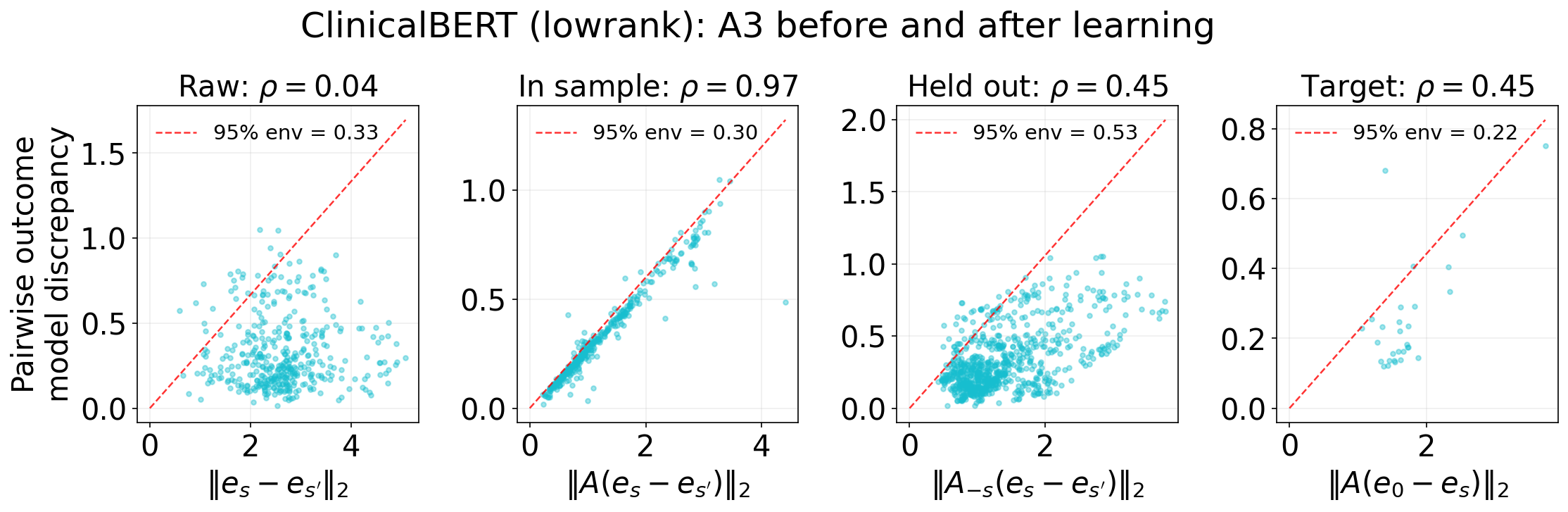}\par
\smallskip
\textbf{\small Air pollution}\par
\smallskip
   \includegraphics[width = 0.8\linewidth]{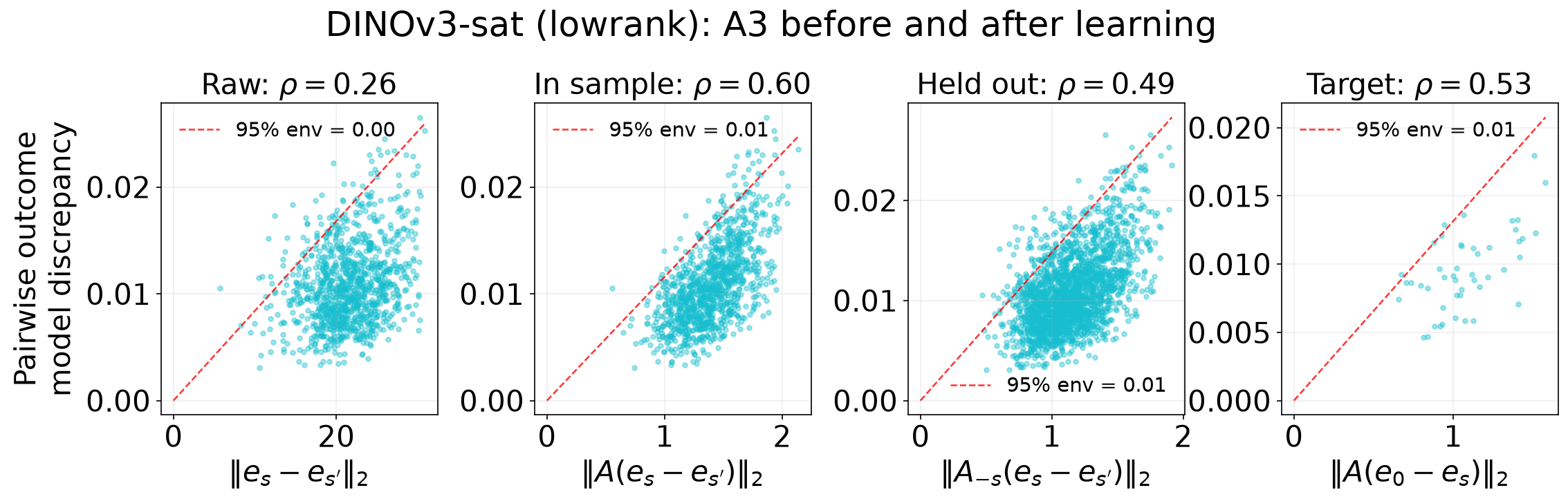}
    \caption{Validation of Assumption A3, before and after learning the embedding distance metric. Each point is a source-task pair, with a measure of outcome model discrepancy $\overline D_{ss'}$ (Appendix \ref{suppsec:learned-distance}) plotted against %
    raw $\ell_2$ distance $\lVert e_s-e_{s'}\rVert_2$ (first panel), the learned distance $\lVert A(e_s-e_{s'})\rVert_2$ in sample (second), the learned distance $\lVert A_{-s}(e_s-e_{s'})\rVert_2$ with source $s$ held out (third), and the learned distance $\lVert A(e_0-e_s)\rVert_2$ between the target and each source task $s$, with the discrepancy taken between $\hat\gamma_s$ and the target's full-data reference (fourth). Dashed lines show the 95\% envelope slopes, and panel titles report Spearman's rank correlations. \textit{Top:} ClinicalBERT embeddings in the MIMIC-Sepsis experiment. \textit{Bottom:} DINOv3 (satellite) embeddings in the air pollution experiment.}
    \label{fig:learned_metric_plot}
\end{figure}

The learned low-rank distance has the lowest RMISE among the distances we consider in MIMIC-Sepsis, whereas in the air pollution experiment fixed distances such as $L_1$ achieve lower RMISE (Appendix \ref{suppsec:sensitivity}). To assess whether these learned distances better reflect outcome model similarity, Figure \ref{fig:learned_metric_plot} compares embedding distances with discrepancies between estimated outcome models. %
Each point represents a pair of source tasks, with embedding distance on the x-axis %
and a measure of outcome model discrepancy on the y-axis. %
Raw $L_2$ distances are only weakly associated with outcome model discrepancy. Learning a low-rank weighted distance from source tasks substantially strengthens this association in both the MIMIC-Sepsis and air pollution experiments. %
This figure is consistent with the task smoothness assumption (Assumption A3 of Proposition \ref{prop:fs_finite_sample}) among source tasks and suggests that the learned weighted distance helps align embedding distance with outcome model similarity, thereby identifying source tasks that are relevant for borrowing.  %

\section{Conclusion}
We proposed an embedding-based transfer framework for estimating the ERF of a new continuous treatment by transferring information from related treatment types. The resulting estimators have two practical advantages. First, their weighting structure makes transfer interpretable: researchers can inspect which source tasks contribute to the target estimate. %
Second, the estimators require only task-specific outcome model estimates and task weights, rather than pooled individual-level data. This makes the approach compatible with distributed or federated settings in which individual-level data cannot be shared across tasks \citep{vo2021federated,vo2022adaptive,han2025federated}.
 
\paragraph{Limitations.} %
The central assumption in our theoretical analysis is task smoothness in embedding space: treatments with attribute embeddings close to the target treatment are assumed to have similar outcome models. %
Although learning a weighted distance provides a flexible way to define closeness in embedding space, this assumption may still fail when the embeddings do not capture clinically or biologically relevant properties. For example, some treatments are close in chemical structure but have substantially different effects \citep{stumpfe2019evolving, martin2002structurally}. Even when treatment attributes are informative, differences in measurement quality across tasks may affect which source tasks appear closest to the target in embedding space and how much weight they receive. Future work could therefore study how to tune treatment embeddings for causal transfer. 

\paragraph{Methodological extensions.} %
We focused on plug-in ERF estimators based on task-specific outcome model estimates but did not develop %
doubly robust estimators that also model the treatment density \citep{kennedy2017non}, or uncertainty quantification. %
Potential approaches for uncertainty quantification include hierarchical Bayesian models, bootstrap procedures that refit the full estimation pipeline, and conformal methods. %

Our framework assumes that a common set of measured covariates suffices to control confounding in every task. Future work could examine how to borrow information when the set of measured confounders varies across tasks or when unmeasured confounding is present in only some tasks. Another promising direction is transfer across outcome types, where one could leverage both outcome embeddings and within-unit dependence among jointly observed outcomes. Finally, future work could extend the framework to spatiotemporal settings, using treatment embeddings to construct weights that vary over time and space. %

\subsection*{Code availability}
Code to replicate the experiments is provided at \url{https://github.com/NSAPH-Projects/causal_learning}, although the Medicare data are restricted and cannot be shared.

\subsection*{Acknowledgments}
 The computations in this paper were run on the FASRC Cannon cluster, supported by the FAS Division of Science Research Computing Group at Harvard University, as well as the Regulated Data (ReD) Environment, operated by Harvard University Information Technology and supported by the Office of the Vice Provost for Research at Harvard University.

\subsection*{AI use statement}

In this work, we used generative AI tools to help formulate mathematical claims, provide critical ingredients for proving mathematical claims, assist in the writing of proofs, refine hypotheses, provide feedback on research methodology or experiments, implement methods, clean and reformat datasets,  draft parts of the research paper, summarize or analyze existing literature, and edit the research paper to improve readability. We have not used generative AI tools to develop theoretical models or conceptual frameworks, interpret results, discover research topics or identify gaps. 

We have reviewed all AI-assisted work. For example, any LLM-generated code was verified and tested for correctness by the authors, all LLM-assisted proofs were checked line by line by the authors, and any LLM-suggested edits to the writing were manually approved by the authors. We take responsibility for the final content of this work, including text, claims, or artifacts produced with the aid of generative AI.

\bibliography{main}

@article{makhija2024federated,
  title={Leveraging Data from Disparate Sources for {ITE} Estimation in Federated Learning Settings},
  author={Makhija, Disha and Kim, Yejin and Ghosh, Joydeep},
  journal={arXiv preprint arXiv:2402.17705 (v2)},
  year={2024}
}

@article{lim2025estimation,
  title={Estimation of Causal Dose-Response Functions under Data Fusion},
  author={Lim, Jaewon and Luedtke, Alex},
  journal={arXiv preprint arXiv:2510.19094},
  year={2025}
}

@inproceedings{stith2026causal,
  title={Causal Foundation Models with Continuous Treatments},
  author={Stith, Christopher and Barath, Medha and Balazadeh, Vahid and Cresswell, Jesse C. and Krishnan, Rahul G.},
  booktitle={International Conference on Machine Learning},
  year={2026}
}

@misc{simeoni2025dinov3,
  title={{DINOv3}},
  author={Sim{\'e}oni, Oriane and Vo, Huy V. and Seitzer, Maximilian and Baldassarre, Federico and Oquab, Maxime and Jose, Cijo and Khalidov, Vasil and Szafraniec, Marc and Yi, Seungeun and Ramamonjisoa, Micha{\"e}l and Massa, Francisco and Haziza, Daniel and Wehrstedt, Luca and Wang, Jianyuan and Darcet, Timoth{\'e}e and Moutakanni, Th{\'e}o and Sentana, Leonel and Roberts, Claire and Vedaldi, Andrea and Tolan, Jamie and Brandt, John and Couprie, Camille and Mairal, Julien and J{\'e}gou, Herv{\'e} and Labatut, Patrick and Bojanowski, Piotr},
  year={2025},
  eprint={2508.10104},
  archivePrefix={arXiv},
  primaryClass={cs.CV},
  url={https://arxiv.org/abs/2508.10104},
}

@article{morris1983parametric,
  title={Parametric empirical Bayes inference: theory and applications},
  author={Morris, Carl N},
  journal={Journal of the American statistical Association},
  volume={78},
  number={381},
  pages={47--55},
  year={1983},
  publisher={Taylor \& Francis}
}

@inproceedings{tan2022tree,
  title={A Tree-based Model Averaging Approach for Personalized Treatment Effect Estimation from Heterogeneous Data Sources},
  author={Tan, Xiaoqing and Chang, Chung-Chou H. and Zhou, Ling and Tang, Lu},
  booktitle={International Conference on Machine Learning},
  pages={21013--21036},
  year={2022},
  organization={PMLR}
}

@article{moran2021bayesian,
  title={Bayesian Joint Modeling of Chemical Structure and Dose Response Curves},
  author={Moran, Kelly R. and Dunson, David and Wheeler, Matthew W. and Herring, Amy H.},
  journal={The Annals of Applied Statistics},
  volume={15},
  number={3},
  pages={1405--1430},
  year={2021},
  doi={10.1214/21-AOAS1461}
}

@article{zhang2022exploring,
  title={Exploring Transformer Backbones for Heterogeneous Treatment Effect Estimation},
  author={Zhang, Yi-Fan and Zhang, Hanlin and Lipton, Zachary C. and Li, Li Erran and Xing, Eric P.},
  journal={Transactions on Machine Learning Research},
  year={2023}
}

@inproceedings{davis_information-theoretic_2007,
	address = {Corvalis Oregon USA},
	title = {Information-theoretic metric learning},
	isbn = {978-1-59593-793-3},
	url = {https://dl.acm.org/doi/10.1145/1273496.1273523},
	doi = {10.1145/1273496.1273523},
	language = {en},
	urldate = {2026-11-19},
	booktitle = {Proceedings of the 24th international conference on {Machine} learning},
	publisher = {ACM},
	author = {Davis, Jason V. and Kulis, Brian and Jain, Prateek and Sra, Suvrit and Dhillon, Inderjit S.},
	month = jun,
	year = {2007},
	pages = {209--216},
}

@inproceedings{nie2021vcnet,
  title={{VCNet} and Functional Targeted Regularization for Learning Causal Effects of Continuous Treatments},
  author={Nie, Lizhen and Ye, Mao and Liu, Qiang and Nicolae, Dan},
  booktitle={International Conference on Learning Representations},
  year={2021}
}

@inproceedings{gui2022causal,
  title={Causal Estimation for Text Data with (Apparent) Overlap Violations},
  author={Gui, Lin and Veitch, Victor},
  booktitle={International Conference on Learning Representations},
  year={2023}
}

@inproceedings{vo2021federated,
  title={Bayesian Federated Estimation of Causal Effects from Observational Data},
  author={Vo, Thanh Vinh and Lee, Young and Hoang, Trong Nghia and Leong, Tze-Yun},
  booktitle={Conference on Uncertainty in Artificial Intelligence},
  pages={2024--2034},
  year={2022},
  organization={PMLR}
}

@article{imai2025genai,
  title={Leveraging Generative {AI} for Causal Inference with Unstructured Data},
  author={Imai, Kosuke and Nakamura, Kentaro},
  journal={Proceedings of the National Academy of Sciences},
  volume={123},
  number={36},
  pages={e2530532123},
  year={2026},
  doi={10.1073/pnas.2530532123}
}

@misc{nakamura2026genaipowereddynamiccausal,
      title={GenAI Powered Dynamic Causal Inference with Unstructured Data}, 
      author={Kentaro Nakamura and Kosuke Imai},
      year={2026},
      eprint={2605.07834},
      archivePrefix={arXiv},
      primaryClass={stat.ME},
      url={https://arxiv.org/abs/2605.07834}, 
}

@article{imai_causal_2026,
	title = {Causal {Inference} with {Generative} {Artificial} {Intelligence}: {Application} to {Texts} as {Treatments}},
	issn = {0162-1459},
	shorttitle = {Causal {Inference} with {Generative} {Artificial} {Intelligence}},
	url = {https://www.tandfonline.com/doi/abs/10.1080/01621459.2026.2689629},
	doi = {10.1080/01621459.2026.2689629},
	urldate = {2026-10-06},
	journal = {Journal of the American Statistical Association},
	publisher = {Taylor \& Francis},
	author = {Imai, Kosuke and Nakamura, Kentaro},
	month = jul,
	year = {2026},
	pages = {1--14},
}

@misc{nakamura2026causalinferencevideofeatures,
      title={Causal Inference with Video Features as Treatments}, 
      author={Kentaro Nakamura and Adam Breuer and Michael H. Crespin and Bryce J. Dietrich and Kosuke Imai},
      year={2026},
      eprint={2607.06126},
      archivePrefix={arXiv},
      primaryClass={stat.AP},
      url={https://arxiv.org/abs/2607.06126}, 
}

@inproceedings{zhang2023towards,
  title={Towards Causal Foundation Model: On Duality between Optimal Balancing and Attention},
  author={Zhang, Jiaqi and Jennings, Joel and Hilmkil, Agrin and Pawlowski, Nick and Zhang, Cheng and Ma, Chao},
  booktitle={International Conference on Machine Learning},
  pages={59042--59065},
  year={2024},
  organization={PMLR}
}

@inproceedings{ma2025foundation,
  title={Foundation Models for Causal Inference via Prior-Data Fitted Networks},
  author={Ma, Yuchen and Frauen, Dennis and Javurek, Emil and Feuerriegel, Stefan},
  booktitle={International Conference on Learning Representations},
  year={2026}
}

@inproceedings{balazadeh2025causalpfn,
  title={{CausalPFN}: Amortized Causal Effect Estimation via In-Context Learning},
  author={Balazadeh, Vahid and Kamkari, Hamidreza and Thomas, Valentin and Ma, Junwei and Li, Bingru and Cresswell, Jesse C. and Krishnan, Rahul G.},
  booktitle={Advances in Neural Information Processing Systems},
  volume={38},
  year={2025}
}

@inproceedings{robertson2025pfn,
  title={Do-{PFN}: In-Context Learning for Causal Effect Estimation},
  author={Robertson, Jake and Reuter, Arik and Guo, Siyuan and Hollmann, Noah and Hutter, Frank and Sch{\"o}lkopf, Bernhard},
  booktitle={Advances in Neural Information Processing Systems},
  volume={38},
  year={2025}
}

@inproceedings{cadei2025prediction,
  title={Prediction-Powered Causal Inferences},
  author={Cadei, Riccardo and Demirel, Ilker and De Bartolomeis, Piersilvio and Lindorfer, Lukas and Cremer, Sylvia and Schmid, Cordelia and Locatello, Francesco},
  booktitle={Advances in Neural Information Processing Systems},
  volume={38},
  year={2025}
}

@inproceedings{wu2020understanding,
  title={Understanding and Improving Information Transfer in Multi-Task Learning},
  author={Wu, Sen and Zhang, Hongyang R. and R{\'e}, Christopher},
  booktitle={International Conference on Learning Representations},
  year={2020}
}

@article{pearl2022external,
  title={External Validity: From Do-Calculus to Transportability Across Populations},
  author={Pearl, Judea and Bareinboim, Elias},
  journal={Statistical Science},
  volume={29},
  number={4},
  pages={579--595},
  year={2014},
  doi={10.1214/14-STS486}
}

@book{national_academies_of_sciences_advancing_2022,
	address = {Washington, DC},
	title = {Advancing the {Framework} for {Assessing} {Causality} of {Health} and {Welfare} {Effects} to {Inform} {National} {Ambient} {Air} {Quality} {Standard} {Reviews}},
	isbn = {978-0-309-69011-9},
	doi = {10.17226/26612},
	publisher = {The National Academies Press},
	author = {{National Academies of Sciences, Engineering, and Medicine}},
	year = {2022},
}

@inproceedings{aloui2023transfer,
  title={Transfer learning for individual treatment effect estimation},
  author={Aloui, Ahmed and Dong, Juncheng and Le, Cat P and Tarokh, Vahid},
  booktitle={Uncertainty in Artificial Intelligence},
  pages={56--66},
  year={2023},
  organization={PMLR}
}

@article{henneman2023inequitable,
  title={Inequitable exposures to US coal power plant--related PM2. 5: 22 years and counting},
  author={Henneman, Lucas RF and Rasel, Munshi Md and Choirat, Christine and Anenberg, Susan C and Zigler, Corwin},
  journal={Environmental health perspectives},
  volume={131},
  number={3},
  pages={037005},
  year={2023}
}

@article{franklin2008role,
  title={The role of particle composition on the association between PM2. 5 and mortality},
  author={Franklin, Meredith and Koutrakis, Petros and Schwartz, Joel},
  journal={Epidemiology (Cambridge, Mass.)},
  volume={19},
  number={5},
  pages={680--689},
  year={2008}
}

@article{sangkham2026pm2,
  title={PM2. 5 Is a Toxic Mixture: Not Just a Matter of Concentration},
  author={Sangkham, Sarawut},
  journal={Chemical Research in Toxicology},
  volume={39},
  number={3},
  pages={249--252},
  year={2026},
  doi={10.1021/acs.chemrestox.5c00455}
}

@article{di2016assessing,
  title={Assessing PM2. 5 exposures with high spatiotemporal resolution across the continental United States},
  author={Di, Qian and Kloog, Itai and Koutrakis, Petros and Lyapustin, Alexei and Wang, Yujie and Schwartz, Joel},
  journal={Environmental science \& technology},
  volume={50},
  number={9},
  pages={4712--4721},
  year={2016}
}

@inproceedings{wei2023transfer,
  title={Transfer causal learning: Causal effect estimation with knowledge transfer},
  author={Wei, Song and Moore, Ronald and Zhang, Hanyu and Xie, Yao and Kamaleswaran, Rishikesan},
  booktitle={ICML 3rd Workshop on Interpretable Machine Learning in Healthcare (IMLH)},
  year={2023}
}

@article{magliacane2018domain,
  title={Domain adaptation by using causal inference to predict invariant conditional distributions},
  author={Magliacane, Sara and Van Ommen, Thijs and Claassen, Tom and Bongers, Stephan and Versteeg, Philip and Mooij, Joris M},
  journal={Advances in neural information processing systems},
  volume={31},
  year={2018}
}

@article{rojas2018invariant,
  title={Invariant models for causal transfer learning},
  author={Rojas-Carulla, Mateo and Sch{\"o}lkopf, Bernhard and Turner, Richard and Peters, Jonas},
  journal={Journal of Machine Learning Research},
  volume={19},
  number={36},
  pages={1--34},
  year={2018}
}

@article{bach2024adventures,
  title={Adventures in demand analysis using ai},
  author={Bach, Philipp and Chernozhukov, Victor and Klaassen, Sven and Spindler, Martin and Teichert-Kluge, Jan and Vijaykumar, Suhas},
  journal={arXiv preprint arXiv:2501.00382},
  year={2024}
}

@inproceedings{veitch2020adapting,
  title={Adapting text embeddings for causal inference},
  author={Veitch, Victor and Sridhar, Dhanya and Blei, David},
  booktitle={Conference on uncertainty in artificial intelligence},
  pages={919--928},
  year={2020},
  organization={PMLR}
}

@inproceedings{zhang2023causal,
  title={Causal matching with text embeddings: A case study in estimating the causal effects of peer review policies},
  author={Zhang, Raymond and Kennard, Neha Nayak and Smith, Daniel and McFarland, Dan and McCallum, Andrew and Keith, Katherine},
  booktitle={Findings of the Association for Computational Linguistics: ACL 2023},
  pages={1284--1297},
  year={2023}
}

@inproceedings{weld2022adjusting,
  title={Adjusting for confounders with text: Challenges and an empirical evaluation framework for causal inference},
  author={Weld, Galen and West, Peter and Glenski, Maria and Arbour, David and Rossi, Ryan A and Althoff, Tim},
  booktitle={Proceedings of the international AAAI conference on web and social media},
  volume={16},
  pages={1109--1120},
  year={2022}
}

@article{mozer2023leveraging,
  title={Leveraging text data for causal inference using electronic health records},
  author={Mozer, Reagan and Kaufman, Aaron R and Celi, Leo A and Miratrix, Luke},
  journal={arXiv preprint arXiv:2307.03687},
  year={2023}
}

@article{bareinboim2016causal,
  title={Causal inference and the data-fusion problem},
  author={Bareinboim, Elias and Pearl, Judea},
  journal={Proceedings of the National Academy of Sciences},
  volume={113},
  number={27},
  pages={7345--7352},
  year={2016},
  publisher={National Academy of Sciences}
}

@article{egami2022make,
  title={How to make causal inferences using texts},
  author={Egami, Naoki and Fong, Christian J and Grimmer, Justin and Roberts, Margaret E and Stewart, Brandon M},
  journal={Science Advances},
  volume={8},
  number={42},
  pages={eabg2652},
  year={2022},
  publisher={American Association for the Advancement of Science}
}

@article{feder2022causal,
  title={Causal inference in natural language processing: Estimation, prediction, interpretation and beyond},
  author={Feder, Amir and Keith, Katherine A and Manzoor, Emaad and Pryzant, Reid and Sridhar, Dhanya and Wood-Doughty, Zach and Eisenstein, Jacob and Grimmer, Justin and Reichart, Roi and Roberts, Margaret E and others},
  journal={Transactions of the Association for Computational Linguistics},
  volume={10},
  pages={1138--1158},
  year={2022},
  publisher={MIT Press One Broadway, 12th Floor, Cambridge, Massachusetts 02142, USA~…}
}

@article{mozer2020matching,
  title={Matching with text data: An experimental evaluation of methods for matching documents and of measuring match quality},
  author={Mozer, Reagan and Miratrix, Luke and Kaufman, Aaron Russell and Anastasopoulos, L Jason},
  journal={Political Analysis},
  volume={28},
  number={4},
  pages={445--468},
  year={2020},
  publisher={Cambridge University Press}
}

@inproceedings{keith2020text,
  title={Text and causal inference: A review of using text to remove confounding from causal estimates},
  author={Keith, Katherine and Jensen, David and O’Connor, Brendan},
  booktitle={Proceedings of the 58th Annual Meeting of the Association for Computational Linguistics},
  pages={5332--5344},
  year={2020}
}

@article{degtiar2023review,
  title={A review of generalizability and transportability},
  author={Degtiar, Irina and Rose, Sherri},
  journal={Annual Review of Statistics and Its Application},
  volume={10},
  number={1},
  pages={501--524},
  year={2023},
  publisher={Annual Reviews}
}

@article{chen2024proximal,
  title={Proximal causal inference with text data},
  author={Chen, Jacob and Bhattacharya, Rohit and Keith, Katherine},
  journal={Advances in Neural Information Processing Systems},
  volume={37},
  pages={135983--136017},
  year={2024}
}

@article{zhuang2020comprehensive,
  title={A comprehensive survey on transfer learning},
  author={Zhuang, Fuzhen and Qi, Zhiyuan and Duan, Keyu and Xi, Dongbo and Zhu, Yongchun and Zhu, Hengshu and Xiong, Hui and He, Qing},
  journal={Proceedings of the IEEE},
  volume={109},
  number={1},
  pages={43--76},
  year={2021},
  publisher={IEEE}
}

@book{imbens2015causal,
  title={Causal inference in statistics, social, and biomedical sciences},
  author={Imbens, Guido W and Rubin, Donald B},
  year={2015},
  publisher={Cambridge university press}
}

@inproceedings{huang2025mimic,
  title={MIMIC-Sepsis: A Curated Benchmark for Modeling and Learning from Sepsis Trajectories in the ICU},
  author={Huang, Yong and Yang, Zhongqi and Rahmani, Amir},
  booktitle={2025 IEEE EMBS International Conference on Biomedical and Health Informatics (BHI)},
  pages={1--7},
  year={2025},
  organization={IEEE}
}

@article{steenland2004practical,
  title={A practical guide to dose-response analyses and risk assessment in occupational epidemiology},
  author={Steenland, Kyle and Deddens, James A},
  journal={Epidemiology},
  volume={15},
  number={1},
  pages={63--70},
  year={2004},
  publisher={LWW}
}

@article{wu2024matching,
  title={Matching on generalized propensity scores with continuous exposures},
  author={Wu, Xiao and Mealli, Fabrizia and Kioumourtzoglou, Marianthi-Anna and Dominici, Francesca and Braun, Danielle},
  journal={Journal of the American Statistical Association},
  volume={119},
  number={545},
  pages={757--772},
  year={2024},
  publisher={Taylor \& Francis}
}

@article{colangelo2025double,
  title={Double debiased machine learning nonparametric inference with continuous treatments},
  author={Colangelo, Kyle and Lee, Ying-Ying},
  journal={Journal of Business \& Economic Statistics},
  number={just-accepted},
  pages={1--26},
  year={2025},
  publisher={Taylor \& Francis}
}

@article{westling2020causal,
  title={Causal isotonic regression},
  author={Westling, Ted and Gilbert, Peter and Carone, Marco},
  journal={Journal of the Royal Statistical Society Series B: Statistical Methodology},
  volume={82},
  number={3},
  pages={719--747},
  year={2020},
  publisher={Oxford University Press}
}

@article{fong2018covariate,
  title={Covariate balancing propensity score for a continuous treatment: Application to the efficacy of political advertisements},
  author={Fong, Christian and Hazlett, Chad and Imai, Kosuke},
  journal={The Annals of Applied Statistics},
  volume={12},
  number={1},
  pages={156--177},
  year={2018},
  publisher={JSTOR}
}

@article{vegetabile2021nonparametric,
  title={Nonparametric estimation of population average dose-response curves using entropy balancing weights for continuous exposures},
  author={Vegetabile, Brian G and Griffin, Beth Ann and Coffman, Donna L and Cefalu, Matthew and Robbins, Michael W and McCaffrey, Daniel F},
  journal={Health Services and Outcomes Research Methodology},
  volume={21},
  number={1},
  pages={69--110},
  year={2021},
  publisher={Springer}
}

@article{bica2020estimating,
  title={Estimating the effects of continuous-valued interventions using generative adversarial networks},
  author={Bica, Ioana and Jordon, James and van der Schaar, Mihaela},
  journal={Advances in Neural Information Processing Systems},
  volume={33},
  pages={16434--16445},
  year={2020}
}

@article{collier2021neural,
  title={Neural networks to estimate generalized propensity scores for continuous treatment doses},
  author={Collier, Zachary K and Leite, Walter L and Karpyn, Allison},
  journal={Evaluation Review},
  volume={45},
  number={1-2},
  pages={3--33},
  year={2021},
  publisher={SAGE Publications Sage CA: Los Angeles, CA}
}

@inproceedings{schwab2020learning,
  title={Learning counterfactual representations for estimating individual dose-response curves},
  author={Schwab, Patrick and Linhardt, Lorenz and Bauer, Stefan and Buhmann, Joachim M and Karlen, Walter},
  booktitle={Proceedings of the AAAI Conference on Artificial Intelligence},
  volume={34},
  number={04},
  pages={5612--5619},
  year={2020}
}

@article{cork2025methods,
  title={Methods for estimating the exposure-response curve to inform the new safety standards for fine particulate matter},
  author={Cork, Michael and Mork, Daniel and Dominici, Francesca},
  journal={Journal of the Royal Statistical Society Series A: Statistics in Society},
  volume={188},
  number={4},
  year={2025},
  publisher={Oxford University Press}
}

@article{kennedy2017non,
  title={Non-parametric methods for doubly robust estimation of continuous treatment effects},
  author={Kennedy, Edward H and Ma, Zongming and McHugh, Matthew D and Small, Dylan S},
  journal={Journal of the Royal Statistical Society Series B: Statistical Methodology},
  volume={79},
  number={4},
  pages={1229--1245},
  year={2017},
  publisher={Oxford University Press}
}

@article{brotfain2016positive,
  title={Positive fluid balance as a major predictor of clinical outcome of patients with sepsis/septic shock after ICU discharge},
  author={Brotfain, Evgeni and Koyfman, Leonid and Toledano, Ronen and Borer, Abraham and Fucs, Lior and Galante, Ori and Frenkel, Amit and Kutz, Ruslan and Klein, Moti},
  journal={The American journal of emergency medicine},
  volume={34},
  number={11},
  pages={2122--2126},
  year={2016},
  publisher={Elsevier}
}

@article{neyra2016cumulative,
  title={Cumulative fluid balance and mortality in septic patients with or without acute kidney injury and chronic kidney disease},
  author={Neyra, Javier A and Li, Xilong and Canepa-Escaro, Fabrizio and Adams-Huet, Beverley and Toto, Robert D and Yee, Jerry and Hedayati, S Susan},
  journal={Critical care medicine},
  volume={44},
  number={10},
  pages={1891--1900},
  year={2016},
  publisher={LWW}
}

@article{sakr2017higher,
  title={Higher fluid balance increases the risk of death from sepsis: results from a large international audit},
  author={Sakr, Yasser and Birri, Paolo Nahuel Rubatto and Kotfis, Katarzyna and Nanchal, Rahul and Shah, Bhagyesh and Kluge, Stefan and Schroeder, Mary E and Marshall, John C and Vincent, Jean-Louis},
  journal={Critical care medicine},
  volume={45},
  number={3},
  pages={386--394},
  year={2017},
  publisher={LWW}
}

@article{johnson2023mimic,
  title={MIMIC-IV, a freely accessible electronic health record dataset},
  author={Johnson, Alistair EW and Bulgarelli, Lucas and Shen, Lu and Gayles, Alvin and Shammout, Ayad and Horng, Steven and Pollard, Tom J and Hao, Sicheng and Moody, Benjamin and Gow, Brian and others},
  journal={Scientific data},
  volume={10},
  number={1},
  pages={1},
  year={2023},
  publisher={Nature Publishing Group UK London}
}

@article{chen2019closer,
  title={A closer look at few-shot classification},
  author={Chen, Wei-Yu and Liu, Yen-Cheng and Kira, Zsolt and Wang, Yu-Chiang Frank and Huang, Jia-Bin},
  journal={arXiv preprint arXiv:1904.04232},
  year={2019}
}

@article{hickey2024transfer,
  title={Transfer learning with uncertainty quantification: Random effect calibration of source to target (RECaST)},
  author={Hickey, Jimmy and Williams, Jonathan P and Hector, Emily C},
  journal={Journal of Machine Learning Research},
  volume={25},
  number={338},
  pages={1--40},
  year={2024}
}

@misc{alsentzer2019publiclyavailableclinicalbert,
      title={Publicly Available Clinical BERT Embeddings}, 
      author={Emily Alsentzer and John R. Murphy and Willie Boag and Wei-Hung Weng and Di Jin and Tristan Naumann and Matthew B. A. McDermott},
      year={2019},
      eprint={1904.03323},
      archivePrefix={arXiv},
      primaryClass={cs.CL},
      url={https://arxiv.org/abs/1904.03323}, 
}

@inproceedings{achille2019task2vec,
  title={Task2vec: Task embedding for meta-learning},
  author={Achille, Alessandro and Lam, Michael and Tewari, Rahul and Ravichandran, Avinash and Maji, Subhransu and Fowlkes, Charless C and Soatto, Stefano and Perona, Pietro},
  booktitle={Proceedings of the IEEE/CVF international conference on computer vision},
  pages={6430--6439},
  year={2019}
}

@inproceedings{zamir2018taskonomy,
  title={Taskonomy: Disentangling task transfer learning},
  author={Zamir, Amir R and Sax, Alexander and Shen, William and Guibas, Leonidas J and Malik, Jitendra and Savarese, Silvio},
  booktitle={Proceedings of the IEEE conference on computer vision and pattern recognition},
  pages={3712--3722},
  year={2018}
}

@article{zhu2024importance,
  title={Importance of aerosol composition and aerosol vertical profiles in global spatial variation in the relationship between PM 2.5 and aerosol optical depth},
  author={Zhu, Haihui and Martin, Randall V and Van Donkelaar, Aaron and Hammer, Melanie S and Li, Chi and Meng, Jun and Oxford, Christopher R and Liu, Xuan and Li, Yanshun and Zhang, Dandan and others},
  journal={Atmospheric Chemistry and Physics},
  volume={24},
  number={20},
  pages={11565--11584},
  year={2024},
  publisher={Copernicus Publications, G{\"o}ttingen, Germany}
}

@article{chung2015associations,
  title={Associations between long-term exposure to chemical constituents of fine particulate matter (PM2. 5) and mortality in Medicare enrollees in the eastern United States},
  author={Chung, Yeonseung and Dominici, Francesca and Wang, Yun and Coull, Brent A and Bell, Michelle L},
  journal={Environmental health perspectives},
  volume={123},
  number={5},
  pages={467},
  year={2015}
}

@article{aguilera2021fine,
  title={Fine particles in wildfire smoke and pediatric respiratory health in California},
  author={Aguilera, Rosana and Corringham, Thomas and Gershunov, Alexander and Leibel, Sydney and Benmarhnia, Tarik},
  journal={Pediatrics},
  volume={147},
  number={4},
  year={2021},
  publisher={American Academy of Pediatrics}
}

@article{pavrizkova2021impact,
  title={Impact of cumulative fluid balance on the pharmacokinetics of extended infusion meropenem in critically ill patients with sepsis},
  author={Pa{\v{r}}{\'\i}zkov{\'a}, Renata {\v{C}}ern{\'a} and Mart{\'\i}nkov{\'a}, Ji{\v{r}}ina and Havel, Eduard and {\v{S}}afr{\'a}nek, Petr and Ka{\v{s}}ka, Milan and Astapenko, David and Bezou{\v{s}}ka, Jan and Chl{\'a}dek, Jaroslav and {\v{C}}ern{\`y}, Vladim{\'\i}r},
  journal={Critical Care},
  volume={25},
  number={1},
  pages={251},
  year={2021},
  publisher={Springer}
}

@article{ronaldo2024impact,
  title={Impact of fluid balance on beta-lactam antibiotics target attainment: insights from a simulation-based meropenem study},
  author={Ronaldo Morales, Junior and Mizuno, Tomoyuki and Paice, Kelli M and Hambrick, H Rhodes and Punt, Nieko and Girdwood, Sonya Tang},
  journal={International journal of antimicrobial agents},
  volume={64},
  number={3},
  pages={107267},
  year={2024}
}

@article{repin2017investigation,
  title={Investigation of mechanisms involved in postprandial glycemia and insulinemia attenuation with dietary fibre consumption},
  author={Repin, Nikolay and Kay, Brittney A and Cui, Steve W and Wright, Amanda J and Duncan, Alison M and Douglas Goff, H},
  journal={Food \& Function},
  volume={8},
  number={6},
  pages={2142--2154},
  year={2017},
  publisher={The Royal Society of Chemistry}
}

@article{chen2015relating,
  title={Relating chemical structure to cellular response: an integrative analysis of gene expression, bioactivity, and structural data across 11,000 compounds},
  author={Chen, B and Greenside, P and Paik, H and Sirota, M and Hadley, D and Butte, AJ},
  journal={CPT: pharmacometrics \& systems pharmacology},
  volume={4},
  number={10},
  pages={576--584},
  year={2015},
  publisher={Wiley Online Library}
}

@article{chen2020mate,
  title={Mate: Plugging in model awareness to task embedding for meta learning},
  author={Chen, Xiaohan and Wang, Zhangyang and Tang, Siyu and Muandet, Krikamol},
  journal={Advances in neural information processing systems},
  volume={33},
  pages={11865--11877},
  year={2020}
}

@article{liu2025wasserstein,
  title={Wasserstein task embedding for measuring task similarities},
  author={Liu, Xinran and Bai, Yikun and Lu, Yuzhe and Soltoggio, Andrea and Kolouri, Soheil},
  journal={Neural Networks},
  volume={181},
  pages={106796},
  year={2025},
  publisher={Elsevier}
}

@article{maurer2016benefit,
  title={The benefit of multitask representation learning},
  author={Maurer, Andreas and Pontil, Massimiliano and Romera-Paredes, Bernardino},
  journal={Journal of Machine Learning Research},
  volume={17},
  number={81},
  pages={1--32},
  year={2016}
}

@article{iwata2024meta,
  title={Meta-learning for heterogeneous treatment effect estimation with closed-form solvers},
  author={Iwata, Tomoharu and Chikahara, Yoichi},
  journal={Machine Learning},
  volume={113},
  number={9},
  pages={6093--6114},
  year={2024},
  publisher={Springer}
}

@article{abatzoglou2013development,
  title={Development of gridded surface meteorological data for ecological applications and modelling},
  author={Abatzoglou, John T},
  journal={International journal of climatology},
  volume={33},
  number={1},
  pages={121--131},
  year={2013},
  publisher={John Wiley \& Sons, Ltd. Chichester, UK}
}

@article{spoto2026long,
  title={Long-term impact of fine particulate matter on mortality is exacerbated when wildfire events occur},
  author={Spoto, Federica and Dominici, Francesca and Benmarhnia, Tarik and Braun, Danielle and Casey, Joan A},
  journal={American Journal of Epidemiology},
  volume={195},
  number={6},
  pages={1782--1785},
  year={2026},
  publisher={Oxford University Press}
}

@article{ma2022long,
  title={Long-term air pollution exposure and incident stroke in American older adults: A national cohort study},
  author={Ma, Tszshan and Yazdi, Mahdieh Danesh and Schwartz, Joel and R{\'e}quia, Weeberb J and Di, Qian and Wei, Yaguang and Chang, Howard H and Vaccarino, Viola and Liu, Pengfei and Shi, Liuhua},
  journal={Global epidemiology},
  volume={4},
  pages={100073},
  year={2022},
  publisher={Elsevier}
}

@article{crouse2016new,
  title={A new method to jointly estimate the mortality risk of long-term exposure to fine particulate matter and its components},
  author={Crouse, Dan L and Philip, Sajeev and Van Donkelaar, Aaron and Martin, Randall V and Jessiman, Barry and Peters, Paul A and Weichenthal, Scott and Brook, Jeffrey R and Hubbell, Bryan and Burnett, Richard T},
  journal={Scientific reports},
  volume={6},
  number={1},
  pages={18916},
  year={2016},
  publisher={Nature Publishing Group UK London}
}

@inproceedings{pryzant2021causal,
  title={Causal effects of linguistic properties},
  author={Pryzant, Reid and Card, Dallas and Jurafsky, Dan and Veitch, Victor and Sridhar, Dhanya},
  booktitle={Proceedings of the 2021 Conference of the North American Chapter of the Association for Computational Linguistics: Human Language Technologies},
  pages={4095--4109},
  year={2021}
}

@article{roberts2020adjusting,
  title={Adjusting for confounding with text matching},
  author={Roberts, Margaret E and Stewart, Brandon M and Nielsen, Richard A},
  journal={American Journal of Political Science},
  volume={64},
  number={4},
  pages={887--903},
  year={2020},
  publisher={Wiley Online Library}
}

@article{wang2017long,
  title={Long-term exposure to PM2. 5 and mortality among older adults in the southeastern US},
  author={Wang, Yan and Shi, Liuhua and Lee, Mihye and Liu, Pengfei and Di, Qian and Zanobetti, Antonella and Schwartz, Joel D},
  journal={Epidemiology (Cambridge, Mass.)},
  volume={28},
  number={2},
  pages={207--214},
  year={2017}
}

@article{kilpatrick2024geographic,
  title={Geographic variations in urban-rural particulate matter (PM2. 5) concentrations in the United States, 2010--2019},
  author={Kilpatrick, Daniel J and Hung, Peiyin and Crouch, Elizabeth and Self, Stella and Cothran, Jeremy and Porter, Dwayne E and Eberth, Jan M},
  journal={GeoHealth},
  volume={8},
  number={9},
  pages={e2023GH000920},
  year={2024},
  publisher={Wiley Online Library}
}

@article{lyapustin2018modis,
  title={MODIS collection 6 MAIAC algorithm},
  author={Lyapustin, Alexei and Wang, Yujie and Korkin, Sergey and Huang, Dong},
  journal={Atmospheric Measurement Techniques},
  volume={11},
  number={10},
  pages={5741--5765},
  year={2018},
  publisher={Copernicus Publications G{\"o}ttingen, Germany}
}

@article{gorelick2017google,
  title={Google Earth Engine: Planetary-scale geospatial analysis for everyone},
  author={Gorelick, Noel and Hancher, Matt and Dixon, Mike and Ilyushchenko, Simon and Thau, David and Moore, Rebecca},
  journal={Remote sensing of Environment},
  volume={202},
  pages={18--27},
  year={2017},
  publisher={Elsevier}
}

@article{di2017air,
  title={Air pollution and mortality in the Medicare population},
  author={Di, Qian and Wang, Yan and Zanobetti, Antonella and Wang, Yun and Koutrakis, Petros and Choirat, Christine and Dominici, Francesca and Schwartz, Joel D},
  journal={New England Journal of Medicine},
  volume={376},
  number={26},
  pages={2513--2522},
  year={2017},
  publisher={Mass Medical Soc}
}

@misc{openai2024textembedding,
  author       = {{OpenAI}},
  title        = {\texttt{text-embedding-3-small}},
  year         = {2024},
  howpublished = {\url{https://developers.openai.com/api/docs/models/text-embedding-3-small}},
  note         = {Accessed September 8, 2026}
}

@article{klaassen2024doublemldeep,
  title={Doublemldeep: Estimation of causal effects with multimodal data},
  author={Klaassen, Sven and Teichert-Kluge, Jan and Bach, Philipp and Chernozhukov, Victor and Spindler, Martin and Vijaykumar, Suhas},
  journal={arXiv preprint arXiv:2402.01785},
  year={2024}
}

@article{nie2021quasi,
  title={Quasi-oracle estimation of heterogeneous treatment effects},
  author={Nie, Xinkun and Wager, Stefan},
  journal={Biometrika},
  volume={108},
  number={2},
  pages={299--319},
  year={2021},
  publisher={Oxford University Press}
}

@article{nilforoshan2023zero,
  title={Zero-shot causal learning},
  author={Nilforoshan, Hamed and Moor, Michael and Roohani, Yusuf and Chen, Yining and {\v{S}}urina, Anja and Yasunaga, Michihiro and Oblak, Sara and Leskovec, Jure},
  journal={Advances in Neural Information Processing Systems},
  volume={36},
  pages={6862--6901},
  year={2023}
}

@article{sauter2025activa,
  title={ACTIVA: Amortized Causal Effect Estimation without Graphs via Transformer-based Variational Autoencoder},
  author={Sauter, Andreas and Salehkaleybar, Saber and Plaat, Aske and Acar, Erman},
  journal={arXiv preprint arXiv:2503.01290},
  year={2025}
}

@inproceedings{harada2021graphite,
  title={Graphite: Estimating individual effects of graph-structured treatments},
  author={Harada, Shonosuke and Kashima, Hisashi},
  booktitle={Proceedings of the 30th ACM international conference on information \& knowledge management},
  pages={659--668},
  year={2021}
}

@article{thorat2024see,
  title={I see, therefore i do: Estimating causal effects for image treatments},
  author={Thorat, Abhinav and Kolla, Ravi and Pedanekar, Niranjan},
  journal={arXiv preprint arXiv:2412.06810},
  year={2024}
}

@article{kaddour2021causal,
  title={Causal effect inference for structured treatments},
  author={Kaddour, Jean and Zhu, Yuchen and Liu, Qi and Kusner, Matt J and Silva, Ricardo},
  journal={Advances in Neural Information Processing Systems},
  volume={34},
  pages={24841--24854},
  year={2021}
}

@article{tripuraneni2020theory,
  title={On the theory of transfer learning: The importance of task diversity},
  author={Tripuraneni, Nilesh and Jordan, Michael and Jin, Chi},
  journal={Advances in neural information processing systems},
  volume={33},
  pages={7852--7862},
  year={2020}
}

@article{baxter2000model,
  title={A model of inductive bias learning},
  author={Baxter, Jonathan},
  journal={Journal of artificial intelligence research},
  volume={12},
  pages={149--198},
  year={2000}
}

@article{aglietti2020multi,
  title={Multi-task causal learning with gaussian processes},
  author={Aglietti, Virginia and Damoulas, Theodoros and {\'A}lvarez, Mauricio and Gonz{\'a}lez, Javier},
  journal={Advances in neural information processing systems},
  volume={33},
  pages={6293--6304},
  year={2020}
}

@inproceedings{isele2016using,
  title={Using task features for zero-shot knowledge transfer in lifelong learning.},
  author={Isele, David and Rostami, Mohammad and Eaton, Eric},
  booktitle={Ijcai},
  volume={16},
  pages={1620--1626},
  year={2016}
}

@inproceedings{devlin2019bert,
  title={Bert: Pre-training of deep bidirectional transformers for language understanding},
  author={Devlin, Jacob and Chang, Ming-Wei and Lee, Kenton and Toutanova, Kristina},
  booktitle={Proceedings of the 2019 conference of the North American chapter of the association for computational linguistics: human language technologies, volume 1 (long and short papers)},
  pages={4171--4186},
  year={2019}
}

@article{zeng2025efficient,
  title={Efficient generalization and transportation},
  author={Zeng, Zhenghao and Kennedy, Edward H and Bodnar, Lisa M and Naimi, Ashley I},
  journal={Statistical Science},
  volume={40},
  number={3},
  pages={495--514},
  year={2025},
  publisher={Institute of Mathematical Statistics}
}

@article{vo2022adaptive,
  title={An adaptive kernel approach to federated learning of heterogeneous causal effects},
  author={Vo, Thanh Vinh and Bhattacharyya, Arnab and Lee, Young and Leong, Tze-Yun},
  journal={Advances in Neural Information Processing Systems},
  volume={35},
  pages={24459--24473},
  year={2022}
}

@article{ward2022effect,
  title={The effect of fluid initiation timing on sepsis mortality: A meta-analysis},
  author={Ward, Michael A and Kuttab, Hani I and Tuck, Nicholas and Taleb, Ali and Okut, Hayrettin and Badgett, Robert G},
  journal={Journal of Intensive Care Medicine},
  volume={37},
  number={11},
  pages={1504--1511},
  year={2022},
  publisher={SAGE Publications Sage CA: Los Angeles, CA}
}

@incollection{smith2008factors,
  title={Factors influencing clinical decision making},
  author={Smith, Megan and Higgs, Joy and Ellis, Elizabeth},
  booktitle={Clinical Reasoning in the Health Professions},
  editor={Higgs, Joy and Jones, Mark A. and Loftus, Stephen and Christensen, Nicole},
  edition={3rd},
  pages={89--100},
  year={2008},
  publisher={Elsevier}
}

@article{kuttab2019evaluation,
  title={Evaluation and predictors of fluid resuscitation in patients with severe sepsis and septic shock},
  author={Kuttab, Hani I and Lykins, Joseph D and Hughes, Michelle D and Wroblewski, Kristen and Keast, Eric P and Kukoyi, Omobolawa and Kopec, Jason A and Hall, Stephen and Ward, Michael A},
  journal={Critical care medicine},
  volume={47},
  number={11},
  pages={1582--1590},
  year={2019},
  publisher={LWW}
}

@article{evans2021surviving,
  title={Surviving sepsis campaign: international guidelines for management of sepsis and septic shock 2021},
  author={Evans, Laura and Rhodes, Andrew and Alhazzani, Waleed and Antonelli, Massimo and Coopersmith, Craig M and French, Craig and Machado, Fl{\'a}via R and Mcintyre, Lauralyn and Ostermann, Marlies and Prescott, Hallie C and others},
  journal={Critical care medicine},
  volume={49},
  number={11},
  pages={e1063--e1143},
  year={2021},
  publisher={LWW}
}

@article{driessen2021early,
  title={Early ICU-mortality in sepsis--causes, influencing factors and variability in clinical judgement: a retrospective cohort study},
  author={Driessen, Rob GH and Heijnen, Nanon FL and Hulsewe, Riquette PMG and Holtkamp, Johanna WM and Winkens, Bjorn and van De Poll, Marcel CG and van Der Horst, Iwan CC and Bergmans, Dennis CJJ and Schnabel, Ronny M},
  journal={Infectious diseases},
  volume={53},
  number={1},
  pages={61--68},
  year={2021},
  publisher={Taylor \& Francis}
}

@article{rochwerg2015fluid,
  title={Fluid type and the use of renal replacement therapy in sepsis: a systematic review and network meta-analysis},
  author={Rochwerg, B and Alhazzani, W and Gibson, A and Ribic, CM and Sindi, A and Heels-Ansdell, D and Thabane, L and Fox-Robichaud, A and Mbuagbaw, L and Szczeklik, Wojciech and others},
  journal={Intensive care medicine},
  volume={41},
  number={9},
  pages={1561--1571},
  year={2015},
  publisher={Springer}
}

@article{lee2014increased,
  title={Increased fluid administration in the first three hours of sepsis resuscitation is associated with reduced mortality: a retrospective cohort study},
  author={Lee, Sarah J and Ramar, Kannan and Park, John G and Gajic, Ognjen and Li, Guangxi and Kashyap, Rahul},
  journal={Chest},
  volume={146},
  number={4},
  pages={908--915},
  year={2014},
  publisher={Elsevier}
}

@article{peltan2019ed,
  title={ED door-to-antibiotic time and long-term mortality in sepsis},
  author={Peltan, Ithan D and Brown, Samuel M and Bledsoe, Joseph R and Sorensen, Jeffrey and Samore, Matthew H and Allen, Todd L and Hough, Catherine L},
  journal={Chest},
  volume={155},
  number={5},
  pages={938--946},
  year={2019},
  publisher={Elsevier}
}

@article{martin2002structurally,
  title={Do structurally similar molecules have similar biological activity?},
  author={Martin, Yvonne C and Kofron, James L and Traphagen, Linda M},
  journal={Journal of medicinal chemistry},
  volume={45},
  number={19},
  pages={4350--4358},
  year={2002},
  publisher={ACS Publications}
}

@article{vaswani2017attention,
  title={Attention is all you need},
  author={Vaswani, Ashish and Shazeer, Noam and Parmar, Niki and Uszkoreit, Jakob and Jones, Llion and Gomez, Aidan N and Kaiser, {\L}ukasz and Polosukhin, Illia},
  journal={Advances in neural information processing systems},
  volume={30},
  year={2017}
}

@article{brown2020language,
  title={Language models are few-shot learners},
  author={Brown, Tom and Mann, Benjamin and Ryder, Nick and Subbiah, Melanie and Kaplan, Jared D and Dhariwal, Prafulla and Neelakantan, Arvind and Shyam, Pranav and Sastry, Girish and Askell, Amanda and others},
  journal={Advances in neural information processing systems},
  volume={33},
  pages={1877--1901},
  year={2020}
}

@article{han2025federated,
  title={Federated adaptive causal estimation (face) of target treatment effects},
  author={Han, Larry and Hou, Jue and Cho, Kelly and Duan, Rui and Cai, Tianxi},
  journal={Journal of the American Statistical Association},
  volume={120},
  number={551},
  pages={1503--1516},
  year={2025},
  publisher={Taylor \& Francis}
}

@article{bengio2013representation,
  title={Representation learning: A review and new perspectives},
  author={Bengio, Yoshua and Courville, Aaron and Vincent, Pascal},
  journal={IEEE transactions on pattern analysis and machine intelligence},
  volume={35},
  number={8},
  pages={1798--1828},
  year={2013},
  publisher={IEEE}
}

@article{stumpfe2019evolving,
  title={Evolving concept of activity cliffs},
  author={Stumpfe, Dagmar and Hu, Huabin and Bajorath, Jurgen},
  journal={ACS omega},
  volume={4},
  number={11},
  pages={14360--14368},
  year={2019},
  publisher={ACS Publications}
}

@article{di2019ensemble,
  title={An ensemble-based model of {PM2.5} concentration across the contiguous {United States} with high spatiotemporal resolution},
  author={Di, Qian and Amini, Heresh and Shi, Liuhua and Kloog, Itai and Silvern, Rachel and Kelly, James and Sabath, M. Benjamin and Choirat, Christine and Koutrakis, Petros and Lyapustin, Alexei and Wang, Yujie and Mickley, Loretta J. and Schwartz, Joel},
  journal={Environment International},
  volume={130},
  pages={104909},
  year={2019},
  doi={10.1016/j.envint.2019.104909}
}

@article{couetoux2025predicting,
  title={Predicting effect of novel treatments using molecular pathways and real-world data},
  author={Couetoux, Adrien and Devenyns, Thomas and Diagne, Lise and Champagne, David and Mousset, Pierre-Yves and Anagnostopoulos, Chris},
  journal={arXiv preprint arXiv:2509.07204},
  year={2025}
}

@article{blanchon2026causal,
  title={Causal Inference and Pathway Embeddings with Real-World Data for Enhanced Trial Design Across Diseases},
  author={Blanchon, Margot and Heller, Carrie and Kriukov, Maksim and Mousset, Pierre-Yves and Broadbent, Jonathan and Sartori, Ilaria and Diagne, Lise and Frau, Francesca and Devenyns, Thomas and Dormont, Flavio and Hao, Lichen and Hatton, Edouard and Rufino, Brandon and Hernandez Vecino, Ramon and Anagnostopoulos, Chris and Peluffo, Alex},
  journal={Mathematical and Computational Applications},
  volume={31},
  number={5},
  pages={179},
  year={2026},
  doi={10.3390/mca31050179}
}

@article{lee_biobert_2020 ,
	title = {{BioBERT}: a pre-trained biomedical language representation model for biomedical text mining},
	volume = {36},
	issn = {1367-4803},
	url = {https://doi.org/10.1093/bioinformatics/btz682},
	doi = {10.1093/bioinformatics/btz682},
	number = {4},
	journal = {Bioinformatics},
	author = {Lee, Jinhyuk and Yoon, Wonjin and Kim, Sungdong and Kim, Donghyeon and Kim, Sunkyu and So, Chan Ho and Kang, Jaewoo},
	month = feb,
	year = {2020},
	pages = {1234--1240},
}

@inproceedings{weinberger_metric_2007,
	title = {Metric {Learning} for {Kernel} {Regression}},
	issn = {1938-7228},
	url = {https://proceedings.mlr.press/v2/weinberger07a.html},
	language = {en},
	urldate = {2026-11-19},
	booktitle = {Proceedings of the {Eleventh} {International} {Conference} on {Artificial} {Intelligence} and {Statistics}},
	publisher = {PMLR},
	author = {Weinberger, Kilian Q. and Tesauro, Gerald},
	month = mar,
	year = {2007},
	pages = {612--619},
}

@inproceedings{hetzel_predicting_2022,
	title = {Predicting {Cellular} {Responses} to {Novel} {Drug} {Perturbations} at a {Single}-{Cell} {Resolution}},
	volume = {35},
	url = {https://proceedings.neurips.cc/paper_files/paper/2022/hash/aa933b5abc1be30baece1d230ec575a7-Abstract-Conference.html},
	doi = {10.52202/068431-1937},
	urldate = {2026-11-19},
	booktitle = {Advances in {Neural} {Information} {Processing} {Systems}},
	publisher = {Curran Associates, Inc.},
	author = {Hetzel, Leon and Boehm, Simon and Kilbertus, Niki and Günnemann, Stephan and lotfollahi, mohammad and Theis, Fabian},
	year = {2022},
	pages = {26711--26722},
}

@misc{bockel-rickermann_learning_2023,
	title = {Learning continuous-valued treatment effects through representation balancing},
	url = {http://arxiv.org/abs/2309.03731},
	doi = {10.48550/arXiv.2309.03731},
	urldate = {2026-11-20},
	publisher = {arXiv},
	author = {Bockel-Rickermann, Christopher and Vanderschueren, Toon and Berrevoets, Jeroen and Verdonck, Tim and Verbeke, Wouter},
	month = sep,
	year = {2023},
	note = {arXiv:2309.03731 [cs.LG]
version: 1},
}

@misc{kazemi_adversarially_2023,
	title = {Adversarially {Balanced} {Representation} for {Continuous} {Treatment} {Effect} {Estimation}},
	url = {http://arxiv.org/abs/2312.10570},
	doi = {10.48550/arXiv.2312.10570},
	urldate = {2026-11-20},
	publisher = {arXiv},
	author = {Kazemi, Amirreza and Ester, Martin},
	month = dec,
	year = {2023},
	note = {arXiv:2312.10570 [cs.LG]},
}

\appendix
\thispagestyle{empty}

\begin{center}
{\Large\bfseries Supplementary Materials}
\end{center}

\section{Proofs and theoretical results}
\label{suppsec:proofs}
In this section, we provide proofs of the results stated in the main paper and additional theoretical results.

\noindent \textbf{Proof of Proposition \ref{prop:fs_finite_sample}.}
\label{suppsec:prop1}
\begin{proof}
Fix $z \in (0,1)$ and $\eta \in (0,1)$. Write
$$
\hat{\gamma}^{\mathrm{fs}}_0(z,x)
=
\sum_{s \in \mathcal{S}_{\mathrm{tr},n}\cup\{0\}} w_{n,s}\hat{\gamma}_s(z,x),
\qquad
\hat{\tau}^{\mathrm{fs}}_0(z)
=
\frac{1}{N_0}\sum_{i:S_i=0}\hat{\gamma}^{\mathrm{fs}}_0(z,X_i).
$$
We have
\begin{align*}
\bigl|\hat{\tau}^{\mathrm{fs}}_0(z)-\tau_0(z)\bigr|
&\le
\left|
\frac{1}{N_0}\sum_{i:S_i=0}\hat{\gamma}^{\mathrm{fs}}_0(z,X_i)
-
\E_{P_{X\mid S=0}}\{\hat{\gamma}^{\mathrm{fs}}_0(z,X)\}
\right| \\
&\quad+
\left|
\E_{P_{X\mid S=0}}
\left\{
\hat{\gamma}^{\mathrm{fs}}_0(z,X)
-
\sum_{s\in\mathcal{S}_{\mathrm{tr},n}\cup\{0\}}w_{n,s}\gamma_s(z,X)
\right\}
\right| \\
&\quad+
\left|
\E_{P_{X\mid S=0}}
\left\{
\sum_{s\in\mathcal{S}_{\mathrm{tr},n}\cup\{0\}}w_{n,s}\gamma_s(z,X)
-
\gamma_0(z,X)
\right\}
\right| \\
&=: T_{\mathrm{emp}}(z)+T_{\mathrm{est}}(z)+T_{\mathrm{embed}}(z).
\end{align*}

\noindent We bound the three terms separately. First, assume $N_0 \geq 1$ and condition on $N_0$ and the source data. %
By boundedness and stability
in (A2), replacing one target observation changes the quantity $\frac{1}{N_0}\sum_{i:S_i=0}\hat{\gamma}^{\mathrm{fs}}_0(z,X_i)
-
\E_{P_{X\mid S=0}}\{\hat{\gamma}^{\mathrm{fs}}_0(z,X)\}$
by at most $2(B_0+H_z)/N_0$. 
Replacing each target observation in turn by an independent copy, we bound the absolute value of
the expectation of this quantity by $H_z/N_0$. Combining this bound with McDiarmid's inequality gives
\[
\begin{aligned}
T_{\mathrm{emp}}(z)
&\le
\frac{H_z}{N_0}
+(B_0+H_z)\sqrt{\frac{2\log(4/\eta)}{N_0}}\\
&\le
B\sqrt{\frac{2\log(4/\eta)}{N_0}}
\end{aligned}
\]
with probability at least $1-\eta/2$. Next, by linearity and the triangle inequality,
\begin{align*}
T_{\mathrm{est}}(z)
&\le
\sum_{s\in\mathcal{S}_{\mathrm{tr},n}\cup\{0\}} w_{n,s}
\E_{P_{X\mid S=0}}
\bigl|
\hat{\gamma}_s(z,X)-\gamma_s(z,X)
\bigr| \\
&=
w_{n,0}\E_{P_{X\mid S=0}}
\bigl|
\hat{\gamma}_0(z,X)-\gamma_0(z,X)
\bigr| \\
&\quad+
\sum_{s\in\mathcal{S}_{\mathrm{tr},n}} w_{n,s}
\E_{P_{X\mid S=0}}
\bigl|
\hat{\gamma}_s(z,X)-\gamma_s(z,X)
\bigr|.
\end{align*}
For each source task \(s\in\mathcal{S}_{\mathrm{tr},n}\), Assumptions (A4)--(A5) imply
\begin{align*}
\E_{P_{X\mid S=0}}
\bigl|
\hat{\gamma}_s(z,X)-\gamma_s(z,X)
\bigr|
&\le
C\E_{P_{X\mid S=s}}
\bigl|
\hat{\gamma}_s(z,X)-\gamma_s(z,X)
\bigr|
\le
CKN_s^{-\alpha}\\
\text{and }\E_{P_{X\mid S=0}}
\bigl|
\hat{\gamma}_0(z,X)-\gamma_0(z,X)
\bigr|
&\le
K_0N_0^{-\beta}.
\end{align*} with probability at least $1-\eta/2$. Hence,
$$
T_{\mathrm{est}}(z)
\le
K_0 w_{n,0}N_0^{-\beta}
+
CK\sum_{s\in\mathcal{S}_{\mathrm{tr},n}} w_{n,s}N_s^{-\alpha}
$$
with probability at least $1-\eta/2$. Finally,
\begin{align*}
T_{\mathrm{embed}}(z)
&=
\left|
\E_{P_{X\mid S=0}}
\left[
\sum_{s\in\mathcal{S}_{\mathrm{tr},n}} w_{n,s}\{\gamma_s(z,X)-\gamma_0(z,X)\}
+
w_{n,0}\{\gamma_0(z,X)-\gamma_0(z,X)\}
\right]
\right| \\
&\le
\sum_{s\in\mathcal{S}_{\mathrm{tr},n}} w_{n,s}
\sup_{x\in\supp(P_{X\mid S=0})}
|\gamma_s(z,x)-\gamma_0(z,x)|.
\end{align*}
By Assumption A3,
$$
T_{\mathrm{embed}}(z)
\le
L(z)\sum_{s\in\mathcal{S}_{\mathrm{tr},n}} w_{n,s}\delta(e_s,e_0).
$$

\noindent Combining the three bounds and applying a union bound yields, with probability at least \(1-\eta\),
$$
\bigl|
\hat{\tau}^{\mathrm{fs}}_0(z)-\tau_0(z)
\bigr|
\le
B\sqrt{\frac{2\log(4/\eta)}{N_0}}
+
K_0 w_{n,0}N_0^{-\beta}
+
CK\sum_{s \in \mathcal{S}_{\mathrm{tr},n}} w_{n,s}N_s^{-\alpha}
+
L(z)\sum_{s \in \mathcal{S}_{\mathrm{tr},n}} w_{n,s}\delta(e_s,e_0).
$$
This proves the result.
\end{proof}

\noindent \textbf{Few-shot estimator: two regimes.}
\label{suppsec:corollaries}
\begin{corollary}[Few-shot consistency with target task dominance]
\label{cor:fs_consistency_target}
Suppose that (A1)--(A4) of Proposition \ref{prop:fs_finite_sample} hold for
each $n$, with constants $B$, $C$, and $L(z)$ not depending on $n$. Suppose
also that the embedding distances $\delta(e_s, e_0)$ are uniformly bounded, i.e. $\sup_n \sup_{s \in  \mathcal S_{\mathrm{tr},n}} \delta(e_s, e_0) < \infty$, and
that, for some $\alpha,\beta>0$ and constants $K,K_0<\infty$,
\[
\Pr\left\{
\max_{s\in\mathcal S_{\mathrm{tr},n}}
N_s^\alpha
\E_{P_{X\mid S=s}}
\left|
\hat\gamma_s(z,X)-\gamma_s(z,X)
\right|
\le K
\right\}
\to 1
\]
and
\[
\Pr\left\{
N_0^\beta
\E_{P_{X\mid S=0}}
\left|
\hat\gamma_0(z,X)-\gamma_0(z,X)
\right|
\le K_0
\right\}
\to 1.
\]
If $w_{n,0}\stackrel{p}{\to}1$, then
\[
\hat\tau_0^{\mathrm{fs}}(z)\stackrel{p}{\to}\tau_0(z)
\quad\text{for each fixed } z\in(0,1).
\]
\end{corollary}
\begin{proof}
Fix $z\in\mathcal Z$. Decompose
\[
\hat\tau_0^{\mathrm{fs}}(z)-\tau_0(z)
=
\left[
\frac{1}{N_0}\sum_{i:S_i=0}
\hat\gamma_0^{\mathrm{fs}}(z,X_i)
-
\E\{\hat\gamma_0^{\mathrm{fs}}(z,X)\mid S=0\}
\right]
+
\left[
\E\{\hat\gamma_0^{\mathrm{fs}}(z,X)\mid S=0\}
-
\tau_0(z)
\right].
\]
\noindent %
By (A2), the first term is $o_p(1)$. For the second term, write
\[
\begin{aligned}
&\left|
\E\{\hat\gamma_0^{\mathrm{fs}}(z,X)\mid S=0\}
-
\tau_0(z)
\right| \\
&\qquad\le
w_{n,0}
\E_{P_{X\mid S=0}}
\left|
\hat\gamma_0(z,X)-\gamma_0(z,X)
\right| \\
&\qquad\quad+
\sum_{s\in\mathcal S_{\mathrm{tr},n}}w_{n,s}
\E_{P_{X\mid S=0}}
\left|
\hat\gamma_s(z,X)-\gamma_0(z,X)
\right|.
\end{aligned}
\]
For the source task terms,
\[
\begin{aligned}
&\E_{P_{X\mid S=0}}
\left|
\hat\gamma_s(z,X)-\gamma_0(z,X)
\right| \\
&\qquad\le
\E_{P_{X\mid S=0}}
\left|
\hat\gamma_s(z,X)-\gamma_s(z,X)
\right|
+
\E_{P_{X\mid S=0}}
\left|
\gamma_s(z,X)-\gamma_0(z,X)
\right|.
\end{aligned}
\]
By the asymptotic target-estimation condition,
\[
\E_{P_{X\mid S=0}}
\left|
\hat\gamma_0(z,X)-\gamma_0(z,X)
\right|
\le
K_0 N_0^{-\beta}
\]
and 
\[
\E_{P_{X\mid S=0}}
\left|
\hat\gamma_s(z,X)-\gamma_s(z,X)
\right|
\le
CKN_s^{-\alpha}
\]
with probability
tending to one uniformly over $s\in\mathcal S_{\mathrm{tr},n}$. By Assumption A3,
\[
\E_{P_{X\mid S=0}}
\left|
\gamma_s(z,X)-\gamma_0(z,X)
\right|
\le
L(z)\delta(e_s, e_0).
\]
Therefore,
\[
\begin{aligned}
&\left|
\E\{\hat\gamma_0^{\mathrm{fs}}(z,X)\mid S=0\}
-
\tau_0(z)
\right| \\
&\qquad\le
K_0 w_{n,0}N_0^{-\beta}
+
CK\sum_{s\in\mathcal S_{\mathrm{tr},n}}w_{n,s}N_s^{-\alpha}
+
L(z)\sum_{s\in\mathcal S_{\mathrm{tr},n}}w_{n,s}\delta(e_s, e_0)
+
o_p(1).
\end{aligned}
\]
Since $0 \leq w_{n,0}\le1$ and $N_0\stackrel{p}{\to}\infty$, the first term is
$o_p(1)$. Since $N_s\ge1$ for all $s\in\mathcal S_{\mathrm{tr},n}$,
\[
\sum_{s\in\mathcal S_{\mathrm{tr},n}}w_{n,s}N_s^{-\alpha}
\le
\sum_{s\in\mathcal S_{\mathrm{tr},n}}w_{n,s}
=
1-w_{n,0}
\stackrel{p}{\to}0.
\]
By uniform boundedness of the embedding distances, there exists
$M<\infty$ such that
\[
\sum_{s\in\mathcal S_{\mathrm{tr},n}}w_{n,s}\delta(e_s, e_0)
\le
M(1-w_{n,0})
\stackrel{p}{\to}0.
\]
Hence the second term is $o_p(1)$, and therefore
\[
\hat\tau_0^{\mathrm{fs}}(z)\stackrel{p}{\to}\tau_0(z).
\]
\end{proof} 

 \begin{corollary}[Beneficial borrowing from source tasks]
\label{cor:fs_beneficial_borrowing}
Suppose that the assumptions of Corollary \ref{cor:fs_consistency_target}
hold, except that $w_{n,0}$ need not converge to one. Suppose that, for some
deterministic sequence $r_n\to0$,
\[
\sum_{s\in\mathcal S_{\mathrm{tr},n}} w_{n,s}N_s^{-\alpha}=O_p(r_n),
\qquad
\sum_{s\in\mathcal S_{\mathrm{tr},n}} w_{n,s}\delta(e_s, e_0)=O_p(r_n).
\]
Then, for each fixed $z\in\mathcal Z$,
\[
\bigl|
\hat\tau_0^{\mathrm{fs}}(z)-\tau_0(z)
\bigr|
=
O_p\!\left(
N_0^{-1/2}
+
w_{n,0}N_0^{-\beta}
+
r_n
\right).
\]
In particular, if
\(
r_n N_0^\beta = o_p(1)
\text{ and }
w_{n,0}N_0^{-\beta} = O_p(r_n),
\)
then
\[
\bigl|
\hat\tau_0^{\mathrm{fs}}(z)-\tau_0(z)
\bigr|
=
O_p\!\left(
N_0^{-1/2}+r_n
\right).
\]
If additionally $\beta<1/2$, then
\(
N_0^{-1/2}+r_n=o_p(N_0^{-\beta}),
\)
so this improves the rate guarantee relative to the target-only rate
\(
O_p\!(N_0^{-1/2}+N_0^{-\beta}).
\)
\end{corollary}
\begin{proof}
Fix $z\in\mathcal Z$. As in the proof of Corollary
\ref{cor:fs_consistency_target}, the empirical averaging term satisfies
\[
\frac{1}{N_0}\sum_{i:S_i=0}
\hat\gamma_0^{\mathrm{fs}}(z,X_i)
-
\E\{\hat\gamma_0^{\mathrm{fs}}(z,X)\mid S=0\}
=
O_p(N_0^{-1/2}),
\]
by the boundedness and stability conditions in (A2). For the second term, by the definition of $\hat\gamma_0^{\mathrm{fs}}$,
\[
\begin{aligned}
\left|
\E\{\hat\gamma_0^{\mathrm{fs}}(z,X)\mid S=0\}
-
\tau_0(z)
\right|
&\le
w_{n,0}
\E_{P_{X\mid S=0}}
\left|
\hat\gamma_0(z,X)-\gamma_0(z,X)
\right| \\
&\quad+
\sum_{s\in\mathcal S_{\mathrm{tr},n}}w_{n,s}
\E_{P_{X\mid S=0}}
\left|
\hat\gamma_s(z,X)-\gamma_0(z,X)
\right|.
\end{aligned}
\]
For each source task $s$,
\[
\begin{aligned}
\E_{P_{X\mid S=0}}
\left|
\hat\gamma_s(z,X)-\gamma_0(z,X)
\right|
&\le
\E_{P_{X\mid S=0}}
\left|
\hat\gamma_s(z,X)-\gamma_s(z,X)
\right| \\
&\quad+
\E_{P_{X\mid S=0}}
\left|
\gamma_s(z,X)-\gamma_0(z,X)
\right|.
\end{aligned}
\]
By Assumption A3,
\[
\E_{P_{X\mid S=0}}
\left|
\gamma_s(z,X)-\gamma_0(z,X)
\right|
\le
L(z)\delta(e_s, e_0).
\]
By the asymptotic target-estimation condition,
\[
\E_{P_{X\mid S=0}}
\left|
\hat\gamma_0(z,X)-\gamma_0(z,X)
\right|
\le K_0 N_0^{-\beta}
\]
with probability tending to one. Similarly, by (A4) and the asymptotic
source estimation condition,
\[
\E_{P_{X\mid S=0}}
\left|
\hat\gamma_s(z,X)-\gamma_s(z,X)
\right|
\le CK N_s^{-\alpha}
\]
uniformly over $s\in\mathcal S_{\mathrm{tr},n}$ with probability tending to
one. Therefore, with probability tending to one,
\[
\begin{aligned}
\left|
\E[\hat\gamma_0^{\mathrm{fs}}(z,X)\mid S=0]
-
\tau_0(z)
\right|
&\le
K_0 w_{n,0}N_0^{-\beta}
+
CK\sum_{s\in\mathcal S_{\mathrm{tr},n}}w_{n,s}N_s^{-\alpha} \\
&\quad+
L(z)\sum_{s\in\mathcal S_{\mathrm{tr},n}}w_{n,s}\delta(e_s, e_0).
\end{aligned}
\]
By assumption, the two source task sums are $O_p(r_n)$, so
\(
\left|
\E[\hat\gamma_0^{\mathrm{fs}}(z,X)\mid S=0]
-
\tau_0(z)
\right|
=
O_p(
w_{n,0}N_0^{-\beta}+r_n
).
\)
Combining the bounds gives
\(
\bigl|
\hat\tau_0^{\mathrm{fs}}(z)-\tau_0(z)
\bigr|
=
O_p(
N_0^{-1/2}
+
w_{n,0}N_0^{-\beta}
+
r_n
).
\) If %
$w_{n,0}N_0^{-\beta} = O_p(r_n)$, then %
\[
\bigl|
\hat\tau_0^{\mathrm{fs}}(z)-\tau_0(z)
\bigr|
=
O_p\left(
N_0^{-1/2}+r_n
\right).
\]

Since $N_0\stackrel{p}{\to}\infty$, if additionally
$\beta<1/2$ and $r_nN_0^\beta=o_p(1)$, then
\[
N_0^\beta
\bigl|\hat\tau_0^{\mathrm{fs}}(z)-\tau_0(z)\bigr|
=
O_p\!\left(N_0^{\beta-1/2}+r_nN_0^\beta\right)
=o_p(1).
\]
This gives a sharper rate guarantee than the target-only bound
$O_p(N_0^{-1/2}+N_0^{-\beta})$.
\end{proof}

\noindent \textbf{Few-shot kernel weights.}
\label{suppsec:few-shot-kernel}

\begin{remark}[Sufficient conditions for few-shot kernel weights]
\label{rem:fewshot_kernel_weights}
Consider weights $w_{n,0}\in[0,1]$ and $w_{n,s}=(1-w_{n,0})\pi_{n,s}$ for $s\in\mathcal S_{\mathrm{tr},n}$, where
\[
\pi_{n,s}=\frac{\exp(-R_{n,s}/\lambda_n)}{\sum_{t\in\mathcal S_{\mathrm{tr},n}}\exp(-R_{n,t}/\lambda_n)},\qquad R_{n,s}=\delta(e_s,e_0)+\kappa_n q_{n,s},
\]
as in \eqref{eqn:fewshot-scores}, and assume the embedding distances $\delta(e_s,e_0)$ are uniformly bounded. For Corollary \ref{cor:fs_consistency_target}, it suffices that $w_{n,0}\stackrel{p}{\to}1$. For $w_{n,0}=\hat b^2/(\hat b^2+\hat v_0)$ as in \eqref{eqn:target-weight}, this holds whenever $\hat v_0/\hat b^2\stackrel{p}{\to}0$, for example if $\hat v_0\stackrel{p}{\to}0$ and $\hat b^2\ge c$ with probability tending to one for some $c>0$, since $1-w_{n,0}=\hat v_0/(\hat b^2+\hat v_0)\le \hat v_0/\hat b^2$.

Now we consider Corollary \ref{cor:fs_beneficial_borrowing}. Suppose there exists a deterministic
sequence of source task labels $s_n\neq 0$ such that
\[
N_{s_n}^{-\alpha}+\delta(e_{s_n},e_0)=O_p(r_n).
\]
Suppose also that, with probability tending to one,
$s_n\in\mathcal S_{\mathrm{tr},n}$ and
\[
R_{n,s}\ge R_{n,s_n}+\xi_{1,n}
\qquad
\text{for all }
s\in\mathcal S_{\mathrm{tr},n}\setminus\{s_n\},
\]
where $\xi_{1,n}>0$ is deterministic and
\[
|\mathcal S_{\mathrm{tr},n}|
e^{-\xi_{1,n}/\lambda_n}=O_p(r_n).
\]
These conditions imply $1-\pi_{n,s_n}=O_p(r_n)$. Because $w_{n,s}=(1-w_{n,0})\pi_{n,s}$, for any
$w_{n,0}\in[0,1]$,
\[
\sum_{s\in\mathcal S_{\mathrm{tr},n}}
w_{n,s}N_s^{-\alpha}=O_p(r_n),
\qquad
\sum_{s\in\mathcal S_{\mathrm{tr},n}}
w_{n,s}\delta(e_s,e_0)=O_p(r_n).
\]
Hence the first conclusion of
Corollary \ref{cor:fs_beneficial_borrowing} applies. If additionally %
$r_nN_0^\beta = o_p(1)$ and
$\hat b^2/\hat v_0 = O_p(r_n N_0^\beta)$%
, then
\[
w_{n,0}
=\frac{\hat b^2}{\hat b^2+\hat v_0}
\le \frac{\hat b^2}{\hat v_0}
=%
O_p(r_n N_0^\beta),
\]
so the second conclusion also applies.
\end{remark}

\begin{proof}
The conditions for Corollary \ref{cor:fs_consistency_target} were verified in the statement. For Corollary \ref{cor:fs_beneficial_borrowing}, let $\mathcal E_n$ be the event that $s_n\in\mathcal S_{\mathrm{tr},n}$ and $R_{n,s}\ge R_{n,s_n}+\xi_{1,n}$ for all $s\in\mathcal S_{\mathrm{tr},n}\setminus\{s_n\}$, and set $\pi_{n,s_n}=0$ when $s_n\notin\mathcal S_{\mathrm{tr},n}$. On $\mathcal E_n$, $\pi_{n,s}/\pi_{n,s_n}=\exp\{-(R_{n,s}-R_{n,s_n})/\lambda_n\}\le e^{-\xi_{1,n}/\lambda_n}$ for $s\neq s_n$, so
\[
1-\pi_{n,s_n}=\pi_{n,s_n}\sum_{s\in\mathcal S_{\mathrm{tr},n}\setminus\{s_n\}}\frac{\pi_{n,s}}{\pi_{n,s_n}}\le |\mathcal S_{\mathrm{tr},n}|e^{-\xi_{1,n}/\lambda_n}.
\]
\(\Pr(\mathcal E_n)\to1\) and \(|\mathcal S_{\mathrm{tr},n}|e^{-\xi_{1,n}/\lambda_n}=O_p(r_n)\), it follows that \(1-\pi_{n,s_n}=O_p(r_n)\). Because $w_{n,s}\le\pi_{n,s}$ and $N_s^{-\alpha}\le 1$,
\[
\sum_{s\in\mathcal S_{\mathrm{tr},n}}w_{n,s}N_s^{-\alpha}\le N_{s_n}^{-\alpha}+(1-\pi_{n,s_n})=O_p(r_n),
\]
and, with $M:=\sup_n\sup_{s}\delta(e_s,e_0)<\infty$,
\[
\sum_{s\in\mathcal S_{\mathrm{tr},n}}w_{n,s}\delta(e_s,e_0)\le \delta(e_{s_n},e_0)+M(1-\pi_{n,s_n})=O_p(r_n).
\]
Therefore, the hypotheses of Corollary \ref{cor:fs_beneficial_borrowing} hold. 
\end{proof}

    \begin{proposition}[General form of Proposition 1]
\label{prop:fs_general}
Fix $z \in (0,1)$ and $\eta \in (0,1)$. Assume the task weights $w_{n,s}$ are common across exposure values. %
For each task $s$, let $g_s(z,x)$ be a measurable function satisfying
$\E_{P_{X\mid S=s}}|g_s(z,X)|<\infty$, and let $\hat g_s(z,x)$ be an estimator of $g_s(z,x)$. Define the target estimand \( \theta_0(z) := \E_{P_{X\mid S=0}}\{g_0(z,X)\}. \)
Consider the estimators
\begin{align*}
\hat g_0^{\mathrm{fs}}(z,x)
&=
\sum_{s\in\mathcal S_{\mathrm{tr},n}\cup\{0\}}
w_{n,s}\hat g_s(z,x),\\
\hat\theta_0^{\mathrm{fs}}(z)
&=
\frac{1}{N_0}\sum_{i:S_i=0}
\hat g_0^{\mathrm{fs}}(z,X_i),
\end{align*}
where $w_{n,s}\ge0$ and
$\sum_{s\in\mathcal S_{\mathrm{tr},n}\cup\{0\}}w_{n,s}=1$. Suppose the following assumptions hold.
\begin{enumerate}
    \item[\textnormal{(A1)}] \textbf{Target sample.} $N_0>0$ and $\Pr(S=0)>0$.
    
    \item[\textnormal{(A2)}] \textbf{Uniform boundedness and stability.} There exist $B_0, H_z < \infty$ with $B:= B_0 + 2H_z$ such that
    $
    \sup_{x\in\supp(P_{X\mid S=0})}|\hat g_0^{\mathrm{fs}}(z,x)|\le B_0
    $
    almost surely, and, whenever target samples \(D,D'\) of size \(N_0\) differ in one observation,
\(
\sup_{x\in\supp(P_{X\mid S=0})}
|\hat g_{0,D}^{\mathrm{fs}}(z,x)
-\hat g_{0,D'}^{\mathrm{fs}}(z,x)|
\le \frac{H_z}{N_0}.
\)
    
   \item[\textnormal{(A3)}] \textbf{Task smoothness in embedding space.} There exist $L(z) < \infty$ and a pseudometric\footnote{A pseudometric satisfies the usual metric axioms except that $\delta(e,e')=0$ need not imply $e=e'$. For simplicity, we refer to $\delta$ as a distance throughout.} $\delta$ on $\mathbb R^d$ such that for every $s \in \mathcal{S}_{\mathrm{tr},n}$,
    $
    \sup_{x \in \supp(P_{X \mid S=0})}
    \bigl|g_s(z,x) - g_0(z,x)\bigr|
    \le
    L(z)\delta(e_s, e_0).
    $

    \item[\textnormal{(A4)}] \textbf{Bounded covariate shift.} For every $s \in \mathcal{S}_{\mathrm{tr},n}$, $P_{X \mid S=0} \ll P_{X \mid S=s}$ and
\[
\left\| dP_{X \mid S=0}/dP_{X \mid S=s} \right\|_{\infty} \leq C
\]
for some $C < \infty$.
    
    \item[\textnormal{(A5)}] \textbf{Task-specific estimation rates.} There exist $\alpha, \beta > 0$ and constants $K, K_0 < \infty$ such that, with probability at least $1-\eta/2$ simultaneously over all $s\in \mathcal{S}_{\mathrm{tr},n} \cup \{0\}$,
    \begin{align*}
\E_{P_{X\mid S=s}}
\bigl|
\hat{g}_s(z,X)-g_s(z,X)
\bigr|
&\le
K N_s^{-\alpha}
\hspace{0.1in }\forall s\in\mathcal{S}_{\mathrm{tr},n},\\
\E_{P_{X\mid S=0}}
\bigl|
\hat{g}_0(z,X)-g_0(z,X)
\bigr|
&\le
K_0 N_0^{-\beta}.
\end{align*}
\end{enumerate}

Then, with probability at least $1-\eta$,
$$
    \bigl|
\hat{\theta}_0^{\mathrm{fs}}(z)-\theta_0(z)
\bigr|
\le
B\sqrt{\frac{2\log(4/\eta)}{N_0}}
+
K_0 w_{n,0}N_0^{-\beta} +
CK\sum_{s \in \mathcal{S}_{\mathrm{tr},n}} w_{n,s}N_s^{-\alpha}
+
L(z)\sum_{s \in \mathcal{S}_{\mathrm{tr},n}} w_{n,s}\delta(e_s,e_0).
$$
\end{proposition}

\begin{proof}
The proof of Proposition \ref{prop:fs_finite_sample} directly applies by replacing $\gamma_s$ and $\tau_0$ throughout with $g_s$ and $\theta_0$, respectively.
\end{proof}

Proposition \ref{prop:fs_finite_sample} is recovered from Proposition \ref{prop:fs_general} by taking $g_s(z,x)=\gamma_s(z,x)$ and $\hat g_s(z,x)=\hat\gamma_s(z,x)$. The following corollary gives two additional cases.

\begin{corollary}[Two additional cases]
    \label{cor:fs_contrasts_derivatives}
Fix $z,z_0\in(0,1)$ and $\eta\in(0,1)$. For each of the following cases, suppose the conditions of
Proposition \ref{prop:fs_general} hold for the specified functions $g_s$ and estimators $\hat g_s$.

\begin{enumerate}
    \item \textbf{Contrasts of the ERF.} Take $g_s(z,x)=\gamma_s(z,x)-\gamma_s(z_0,x)$ and $
\hat g_s(z,x)=\hat\gamma_s(z,x)-\hat\gamma_s(z_0,x).$ Then
$
\theta_0(z)=\tau_0(z)-\tau_0(z_0)$ and $
\hat\theta_0^{\mathrm{fs}}(z)
=
\hat\tau_0^{\mathrm{fs}}(z)
-
\hat\tau_0^{\mathrm{fs}}(z_0).$
In this case, Assumption A3 becomes
\[
\sup_{x\in\supp(P_{X\mid S=0})}
\bigg\vert
[\gamma_s(z,x)-\gamma_s(z_0,x)]
-
[\gamma_0(z,x)-\gamma_0(z_0,x)]
\bigg \vert
\le L(z)\delta(e_s,e_0).
\]

\item \textbf{Derivatives of the ERF.} Suppose $\gamma_s(\cdot,x)$ and $\hat\gamma_s(\cdot,x)$
are differentiable in a neighborhood $I_z$ of $z$. Suppose also $\sup_{u\in I_z} |\partial_u\gamma_0(u,x)|\le M(x)$ for $x \in \text{supp}(P_{X\mid S=0})$ for some measurable function $M$ satisfying $\E_{P_{X\mid S=0}}\{M(X)\}<\infty$. Take $g_s(z,x)=\partial_z\gamma_s(z,x)
$ and $\hat g_s(z,x)=\partial_z\hat\gamma_s(z,x)$. Then $\hat\theta_0^{\mathrm{fs}}(z) = \frac{\partial}{\partial z} \hat\tau_0^{\mathrm{fs}}(z)$ and differentiation under the expectation gives $\theta_0(z)=\tau_0'(z)$. In this case, Assumption A3 becomes
\[
\sup_{x\in\supp(P_{X\mid S=0})}
\left|
\partial_z\gamma_s(z,x)
-
\partial_z\gamma_0(z,x)
\right|
\le L(z)\delta(e_s,e_0).
\]
\end{enumerate}
In each case,  the corresponding estimator satisfies the bound in Proposition \ref{prop:fs_general} with probability at least $1-\eta$.
\end{corollary}

\begin{proof}
Apply Proposition \ref{prop:fs_general} with the choices of $g_s$ and $\hat g_s$ as specified above.
\end{proof}

\section{Extended related work}

\label{suppsec:related-work}

\paragraph{Causal foundation models and amortized causal estimation.}
Recent work has started to develop amortized procedures for causal inference, including estimators based on transformers and prior-data fitted networks trained across many simulated or semi-synthetic causal tasks \citep{zhang2023towards,zhang2022exploring,ma2025foundation,balazadeh2025causalpfn,robertson2025pfn,sauter2025activa}. By learning from many causal tasks during training, these methods aim to find reusable structure across causal problems so that %
a new task can be performed with limited retraining. Our framework %
is a special case of this problem setting. We study how treatment embeddings can be used to borrow information across treatment types when estimating the exposure-response function for a new continuous treatment, and theoretically characterize when treatment embeddings can support %
few-shot causal inference.

\paragraph{Embedding-based transfer and new treatments.}
A related literature uses embeddings to represent similarity across tasks or domains for transfer learning \citep{achille2019task2vec,chen2020mate,liu2025wasserstein,zamir2018taskonomy}. In causal inference, embeddings have also been used to represent complex treatments, such as text, images, graphs, or molecular structures, and to generalize causal effects to new treatment types \citep{kaddour2021causal,harada2021graphite,nilforoshan2023zero,thorat2024see,cadei2025prediction}. These papers are closest in spirit to our setting. However, most of this work focuses on binary, categorical, or discrete treatments, where the target task corresponds to a scalar treatment contrast or the conditional average treatment effect for a new treatment. We instead consider continuous treatments, where the target estimand is an exposure-response function. We additionally consider few-shot settings and provide a theoretical characterization of error in relation to several operating characteristics. %

\paragraph{Causal transfer across domains.}
Transfer learning has also been studied in causal inference through transportability, domain adaptation, invariant prediction, and multi-environment causal learning \citep{zhuang2020comprehensive,aloui2023transfer,rojas2018invariant,magliacane2018domain,aglietti2020multi,wei2023transfer}. This literature asks when causal information from one population, domain, or environment %
is reproducible in another, and typically relies on assumptions about shared mechanisms, invariant conditional distributions, or structured distribution shift. Our setting is related. We use AI model-derived embeddings of treatment attributes to represent the structure of distribution shift across treatment types. Specifically, we assume that proximity in embedding space corresponds to similarity in treatment-specific outcome models.

\paragraph{Exposure-response function estimation.}
A large literature studies causal estimation with continuous treatments, including generalized propensity score methods, matching and balancing approaches, doubly robust estimators, nonparametric methods, and neural-network estimators for dose-response functions \citep{fong2018covariate, steenland2004practical,fong2018covariate,wu2024matching,vegetabile2021nonparametric,kennedy2017non,westling2020causal,colangelo2025double,bica2020estimating,collier2021neural,nie2021vcnet,schwab2020learning}. Recent deep learning methods learn balanced covariate representations for one continuous treatment \citep{bockel-rickermann_learning_2023, kazemi_adversarially_2023}, share covariate representations across treatments with dosages \citep{schwab2020learning}, or embed the treatments and dosages themselves \citep{zhang2022exploring}. These methods learn their representations during training and focus on ERF estimation in a single study, typically with a fixed set of treatments observed in training and a large amount of treatment and outcome data. Our goal differs: we study how estimates from previously observed exposure-response functions can be combined using fixed treatment embeddings to improve estimation for a new or sparsely observed continuous treatment.

\section{Algorithm}
\label{suppsec:alg}

Algorithm \ref{alg:fewshot} summarizes our few-shot ERF estimation procedure given the embedding distance $\delta$. 
The procedure first estimates outcome models in the source tasks and obtains treatment embeddings from the treatment attributes. %
It then chooses the hyperparameters $(\lambda,\kappa)$ by treating each of the $H$ source tasks closest to the target as a pseudo-target, predicting its ERF from the remaining source tasks, and minimizing the average prediction error. The target task weight $w_0$ compares this error, which estimates how far a weighted combination of source tasks typically is from a task's ERF, with the bootstrap variance of the target-only ERF estimator. To stabilize the learned distance and the tuning, we repeat these steps on $20$ random subsets (bags) of $90\%$ of the source tasks, recomputing the principal components, the embedding distance, $(\lambda,\kappa)$, and $w_0$ in each bag, and average the resulting weights over bags. The target outcome model and $\hat v_0$ are shared across bags. %

\begin{algorithm}[!ht]
\small
\caption{Few-shot ERF estimation with treatment embeddings}
\label{alg:fewshot}
\begin{algorithmic}

\Require Source task observations $\{(X_i,Z_i,Y_i,S_i): S_i \in \mathcal{S}_{\mathrm{tr}}\}$; target task observations $\{(X_i,Z_i,Y_i): S_i=0\}$; attributes $\{a_s: s\in\mathcal{S}_{\mathrm{tr}}\}$ and $a_0$; embedding model $\varphi(\cdot)$; tuning grids $\Lambda$ and $\mathcal K$; number of pseudo-target tasks $H$; number of bootstrap resamples $B$; exposure values $\mathcal{Z}=\{z_1,\ldots,z_G\}\subset(0,1)$; distance $\delta$.
\Ensure Estimated ERF $\hat{\tau}^{\mathrm{fs}}_{0}(z)$ for each $z\in\mathcal{Z}$

\State \textbf{Outcome model estimation in source tasks.}
For each source task $s\in\mathcal S_{\mathrm{tr}}$, obtain an outcome model estimator $\hat\gamma_s(\cdot,\cdot)$ using all observations of task $s$, set $q_s=N_s^{-1/2}$, and compute $e_s=\varphi(a_s)$, $e_0=\varphi(a_0)$.

\State \textbf{Compute source weights by leave-one-task-out validation.}
Let $\mathcal H\subseteq\mathcal S_{\mathrm{tr}}$ be the $H$ source tasks with at least 10 observations and the smallest $\delta(e_h,e_0)$. We treat each of these as pseudo-targets.
\For{each pseudo-target $h\in\mathcal H$}
    \State Refit the distance $\delta^{(-h)}$ using Algorithm~\ref{alg:learned-metric} with source task set $\mathcal S_{\mathrm{tr}}\setminus\{h\}$, comparing outcome models over (at most $120$) covariates of task $h$.
    \For{each $(\lambda,\kappa)\in\Lambda\times\mathcal K$}
        \State For $s\in\mathcal S_{\mathrm{tr}}\setminus\{h\}$, set $R_s^{(h)}=\delta(e_s,e_h)+\kappa q_s$ and
        \[
        w_s^{(h)}(\lambda,\kappa)=\frac{\exp\{-R_s^{(h)}/\lambda\}}{\sum_{t\in\mathcal S_{\mathrm{tr}}\setminus\{h\}}\exp\{-R_t^{(h)}/\lambda\}}.
        \]
        \State Compute the error of the weighted source combination relative to task $h$'s own outcome model,
        \[
        \epsilon_h(\lambda,\kappa)=\frac{1}{|\mathcal Z|}\sum_{z\in\mathcal Z}\Big[\frac{1}{N_h}\sum_{i:S_i=h}\Big\{\sum_{s\in\mathcal S_{\mathrm{tr}}\setminus\{h\}}w_s^{(h)}(\lambda,\kappa)\hat\gamma_s(z,X_i)-\hat\gamma_h(z,X_i)\Big\}\Big]^2.
        \]
    \EndFor
\EndFor
\State Select $(\hat\lambda,\hat\kappa)$ minimizing $|\mathcal H|^{-1}\sum_{h\in\mathcal H}\epsilon_h(\lambda,\kappa)$, and set $\hat b^2=\exp\{|\mathcal H|^{-1}\sum_{h\in\mathcal H}\log\epsilon_h(\hat\lambda,\hat\kappa)\}$, the geometric mean of $\epsilon_h$ over pseudo-targets.

\State \textbf{Outcome model estimation in the target task.}
Fit an outcome model estimator $\hat\gamma_0(\cdot,\cdot)$ on the $N_0$ complete target observations. Refit it on $B$ bootstrap resamples of these observations, and let $\hat v_0$ be the variance across resamples of $N_0^{-1}\sum_{i:S_i=0}\hat\gamma_0(z,X_i)$, averaged over $z\in\mathcal Z$.

\State \textbf{Final kernel weighting.}
Set $\hat w_0=\hat b^2/(\hat b^2+\hat v_0)$ and, for $s\in\mathcal S_{\mathrm{tr}}$, $R_s=\delta(e_s,e_0)+\hat\kappa q_s$ and
\[
\hat w_s=(1-\hat w_0)\frac{\exp(-R_s/\hat\lambda)}{\sum_{t\in\mathcal S_{\mathrm{tr}}}\exp(-R_t/\hat\lambda)}.
\]
\State \textbf{Bagging.} Repeat the two weighting steps above on $20$ random subsets of $90\%$ of the source tasks (recomputing the principal components and the embedding distance in each), reusing $\hat\gamma_0$ and $\hat v_0$, and replace each $\hat w_s$ by its average over bags.

\State \textbf{Few-shot ERF estimation.}
\For{each $z\in\mathcal Z$}
    \State Form $\hat\gamma_0^{\mathrm{fs}}(z,\cdot)=\sum_{s\in\mathcal S_{\mathrm{tr}}\cup\{0\}}\hat w_s\hat\gamma_s(z,\cdot)$ and estimate $\hat\tau_0^{\mathrm{fs}}(z)$ by averaging $\hat\gamma_0^{\mathrm{fs}}(z,X_i)$ over the target covariates.
\EndFor

\end{algorithmic}
\end{algorithm}

\section{Learned weighted distance}
\label{suppsec:learned-distance}
A central implementation choice is the distance $\delta$ used to compare task embeddings. Rather than using  Euclidean distance or another fixed distance metric, we propose to learn a weighted distance that finds embedding directions associated with variation in the outcome models. Our procedure builds on Mahalanobis metric learning \citep{davis_information-theoretic_2007}, and is most closely related to metric learning for kernel regression (MLKR) \citep{weinberger_metric_2007}, which learns a squared Mahalanobis distance inside a Gaussian kernel by minimizing the leave-one-out error of the resulting estimator. However, instead of optimizing prediction error of the observed outcomes, we fit the distance to pairwise discrepancies between source task exposure-response curves. This ensures that our distance metric follows the task smoothness condition (Assumption~A3) used in our theoretical analysis. The weighted distance is learned using discrepancies between source task outcome models, and is therefore \textit{target-blind}. Our construction allows the notion of task similarity to adapt to the estimated outcome models, while restricting the complexity of the distance-learning problem when the number of source tasks is limited.

Let $A\in\mathbb{R}^{r\times d}$ be a learned linear map, with $r \leq d$. The weighted distance induced by $A$ is
\[
  \|v\|_M:=\sqrt{v^\top M\,v}=\|Av\|_2,
  \qquad M=A^\top A\succeq 0.
\]
When $r<d$, the matrix $M$ has rank at most $r$ and the weighted distance is low-rank. Equivalently, distances are computed after mapping embedding differences to an $r$-dimensional representation. We then define 
\[
R_s=\|{e_s-e_0}\|_M+\kappa\,q_s,\quad s\in\mathcal{S}_{tr},
\]
and the weights are otherwise as in \eqref{eqn:fewshot-scores}. The task-specific outcome model estimators and final estimation step are unchanged.

\subsection{Learning the linear map $A$}

We estimate $A$ using only estimated outcome models in source tasks and consider two parsimonious parameterizations. 

\paragraph{Learned diagonal map:}
The first parametrization is a diagonal map, $A=\operatorname{Diag}_d(\theta)$, where $\theta_k\geq 0$ for $k=1,\ldots,d$. This gives
\[
  \|e_s-e_{s'}\|_M
  = \sqrt{\sum_k \theta_k^2(e_{s,k}-e_{s',k})^2}.
\]
This parameterization introduces $d$ nonnegative coordinate weights, allowing the distance to rescale individual embedding coordinates without introducing interactions between them.

\paragraph{Learned low-rank map:}
The second parameterization uses a low-rank linear map $A\in\mathbb{R}^{r\times d}$. In this case, $M=A^\top A$ is a $d\times d$ positive semidefinite matrix with rank at most $r$. This parameterization can capture interactions among embedding coordinates while avoiding estimation of an unrestricted $d\times d$ matrix. In the air pollution and MIMIC-Sepsis experiments, we set $r=\min(20, d_{\mathrm{pca}})$, where $d_{\mathrm{pca}}$ is the embedding dimension after PCA. 

Under either parameterization, we learn $A$ from pairwise discrepancies between source task outcome model estimates. For each pair of source tasks $s,s'\in\mathcal{S}_{\mathrm{tr}}$, we compare $\hat\gamma_s$ and $\hat\gamma_{s'}$ over the target covariate distribution $\{X_i:S_i = 0\}$ and the exposure values $\mathcal{Z}$. Let
\[
  \Delta_{ss'}(z,x)
  = \left|\hat\gamma_s(z,x)-\hat\gamma_{s'}(z,x)\right|.
\]
To obtain a stable summary of the discrepancy between tasks, we use
\[
  \overline{D}_{ss'}
  = \left[
      \frac{1}{|\mathcal Z |}\sum_{z\in\mathcal Z }
       \left\{
  \widehat Q_{0.95}
  \left(
  \left\{
  \Delta_{ss'}(z,X_i):S_i = 0
  \right\}
  \right)
  \right\}^2
  \right]^{1/2},
\]
where $\widehat Q_{0.95}$ denotes the empirical 95th quantile over the target covariates. %
This quantity replaces the supremum over covariates in Assumption~A3 with a robust empirical proxy. We then aggregate across treatment values using a root mean square.

We estimate $A$ by matching pairwise distances between source task embeddings to pairwise discrepancies between the corresponding outcome model estimates. Specifically, we minimize
\begin{align*}
    \mathcal{L}_{\mathrm{env}}(A,L)=\sum_{s<s'}\omega_{ss'}\,
     \ell_c\!\big(\overline D_{ss'}-L\,\|e_s-e_{s'}\|_M\big) \;+\;\rho(A),
  \qquad \text{s.t. } \text{tr}(M\hat\Sigma_e)=1 ,
\end{align*}
over $A$ and $L>0$, where $M=A^\top A$. Here, $\omega_{ss'}$ are nonnegative pair weights, $\ell_c$ is the pinball loss, and $\rho(A)$ is a penalty used to regularize the learned distance. The matrix $\widehat\Sigma_e$ denotes the empirical covariance matrix of the source task embeddings. The trace constraint normalizes the scale of $M$, making the scale of $A$ separately identifiable from the slope $L$. We set \[
  \rho(A)
  =
  -\beta\log\det(AA^\top+\epsilon I_r),
\]
which penalizes loss of effective dimension, and use
\[
  \ell_c(u)
  =
  \begin{cases}
    c u, & u\ge0,\\
    (c-1)u, & u<0,
  \end{cases}
  \qquad c\in(0,1).
\] 
For $c>0.5$, this asymmetric loss places greater penalty on source task pairs for which the observed outcome model discrepancy exceeds the fitted envelope $L\|e_s-e_{s'}\|_M$. In our experiments, we use $c=0.5$, so that $L\|e_s-e_{s'}\|_M$ tracks the median discrepancy at a given distance, which is less sensitive to a few poorly estimated pairs. We use pair weights
\(
  \omega_{ss'}=(q_s q_{s'})^{-1},
\)
so that pairs involving more difficult source tasks receive lower weight. Algorithm \ref{alg:learned-metric} summarizes the procedure.

In the implementation, optimization is initialized using a least-squares warm start that aligns the learned distances 
$\|e_s-e_{s'}\|_M$ with the empirical discrepancies $\overline D_{ss'}$ across source task pairs. %
The slope $L$ is initialized at the empirical $c$-quantile of $\{\overline D_{ss'}/\|e_s-e_{s'}\|_{M_0}: s<s',\ s,s'\in\mathcal S_{\mathrm{tr}}\}$, where $M_0=A_0^\top A_0$ is the initial trace-normalized matrix. $L$ is held fixed during the warm start and constrained to remain positive thereafter. In both real-world data experiments, we use $c=0.5$, $\beta=0.1$, $\epsilon=10^{-6}$, a learning rate of $5\times10^{-2}$, and $400$ Adam steps, including $60$ warm-start steps. The low-rank map is initialized at the first $r$ coordinates. We first apply PCA to the task embeddings ($25$ components in the main analyses), learn $A$ in the post-PCA coordinate system, so that the initialization selects the top $r$ principal components, and apply the same PCA transformation to the target embedding before computing source--target distances.

\begin{algorithm}[!ht]
\caption{Learning the embedding distance metric from source task outcome model discrepancies}
\label{alg:learned-metric}
\begin{algorithmic}

\Require
  Source embeddings $\{e_s \in \mathbb{R}^d : s \in \mathcal{S}_{\mathrm{tr}}\}$;
  source task outcome model estimators $\{\hat\gamma_s\}$;
  target covariate support $\{X_i : S_i = 0\}$;
  exposure values $\mathcal{Z}$;
  task estimation difficulty scores $\{q_s\}$;
  parametrization $\in \{\text{diagonal},\,\text{low-rank}\}$, rank $r$,
  anti-collapse weight $\beta$, pinball level $c$.
\Ensure Linear map $A$ defining $\delta_A(e_s, e_{s'}) = \|A(e_s - e_{s'})\|_2$

\State \textbf{Pairwise outcome model discrepancies.}
For each source pair $s < s'$, compute
\[
  \overline{D}_{ss'}
  =
  \left[
    \frac{1}{|\mathcal{Z}|}\sum_{z \in \mathcal{Z}}
    \Bigl\{
      \widehat{Q}_{0.95}\bigl(
        \{|\hat\gamma_s(z,X_i) - \hat\gamma_{s'}(z,X_i)| : S_i=0\}
      \bigr)
    \Bigr\}^2
  \right]^{1/2},
\]
and set pair weight
$\omega_{ss'} = (q_s q_{s'})^{-1}$, normalized to unit mean.

\State \textbf{Initialization.}
Initialize $A$ (see implementation details above), then normalize it so that $\operatorname{tr}(A^\top A\,\hat\Sigma_e) = 1$,
where $\hat\Sigma_e$ is the empirical covariance matrix of $\{e_s\}$.
Initialize the envelope slope $L$ at the empirical $c$-quantile of
$\{\overline{D}_{ss'} / \|A(e_s - e_{s'})\|_2 : s < s'\}$.

\State \textbf{Optimization.}
Jointly minimize over $A$ and $L > 0$:
\[
  \mathcal{L}_{\mathrm{env}}(A, L)
  =
  \sum_{s < s'} \omega_{ss'}\,
  \ell_c\!\bigl(\overline{D}_{ss'} - L\,\|A(e_s-e_{s'})\|_2\bigr)
  + \rho(A),
  \quad \text{s.t. } \operatorname{tr}(A^\top A\,\hat\Sigma_e) = 1,
\]
where $\ell_c$ is the pinball loss at level $c$ and $\rho(A)$ is the
anti-collapse penalty. Optimization uses a short $\ell_2$ warm start followed by Adam updates, with trace normalization enforced after each update.

\State \textbf{Return} $A$.
For LOTO hyperparameter tuning (Algorithm~\ref{alg:fewshot}), the weighted distance is refit inside each fold using only the retained source tasks.

\end{algorithmic}
\end{algorithm}

\section{Baselines and estimation}
\label{suppsec:baselines}

This section describes the baseline methods used to benchmark our proposed estimators.

\paragraph{Target-only estimation.}
The target-only baseline estimates the ERF using only the target task data $\mathcal{D}_0$, without borrowing information from other tasks. Specifically, we fit an outcome model estimator $\hat{\gamma}_0(z,x)$ using only $\mathcal{D}_0$ and average over the target covariate distribution to estimate the outcome model: $$\hat{\tau}_0^\text{target}(z):= \frac{1}{N_0}\sum_{i:S_i = 0} \hat{\gamma}_0(z, X_i), \quad z \in \mathcal{Z}.$$

\paragraph{Naive pooling.} The naive pooling baseline pools all source and target task data $\bigcup_{s\in\mathcal{S}_{\mathrm{tr}}\cup \{0\}}\mathcal{D}_s$ and fits a single outcome regression $\mu(z,x) \approx \E(Y \mid Z = z, X = x)$, ignoring task indicators and embeddings entirely. The ERF is estimated as 
$$                                          
  \hat{\tau}^{\mathrm{naive}}_0(z) = \frac{1}{N_0}\sum_{i:S_i=0}\hat{\mu}(z,X_i).              
  $$  
\paragraph{Pooling with embeddings as additional covariates.}
The pooling with embeddings baseline pools all source and target task data,
$\bigcup_{s \in \mathcal{S}_\mathrm{tr} \cup \{0\}} \mathcal{D}_s,$
and includes the task embedding $e_s$ as an additional covariate in nuisance estimation. Concretely, we fit a single outcome regression
$$
\mu(z,x,e) \approx \mathbb{E}(Y \mid Z=z, X=x, e),
$$
on the pooled dataset. We then estimate the target ERF by evaluating $\hat{\mu}$ at $(z, X_i, e_0)$ and averaging over the target covariate distribution:
$$
\hat{\tau}^\text{pool}_0(z) = \frac{1}{N_0}\sum_{i:S_i = 0} \hat{\mu}(z, X_{i}, e_0), \qquad z \in \mathcal{Z}
$$

\paragraph{Pooling with descriptors.} This baseline is identical to pooling with embeddings, except that hand-crafted task descriptors $f_s$ replace the embeddings $e_s$: in MIMIC-Sepsis, $f_s$ indicates which antibiotics are part of regimen $s$; in air pollution, $f_s$ indicates the census region of state $s$ (three indicators, with the Northeast as the reference). We then estimate the target ERF by averaging $\hat\mu(z, X_i, f_0)$ over the target covariates.

\paragraph{Kernel weighting with embeddings and descriptors.} This variant of the kernel weighting estimator represents each task by the concatenation $(e_s, f_s)$, with each block scaled to unit variance, before applying PCA and learning the distance. All other steps are the same as in Algorithm~\ref{alg:fewshot}.

\paragraph{Meta-learning over task-specific estimators.}
Following the two-stage meta-learning approach of \cite{nilforoshan2023zero}, the meta-learning baseline first constructs task-specific estimates of the outcome model and then trains a single meta-model that maps treatment intensity, covariates, and task embeddings to these estimates.

\textit{Stage 1:} For each source task $s\in\mathcal S_{\mathrm{tr}}$, we estimate the outcome model $\hat\gamma_s(z,x)$ using only $\mathcal D_s$ (the same procedure used for the kernel-weighted estimator). We additionally fit a regularized outcome model estimator $\hat\gamma_0(z,x)$ using only $\mathcal{D}_0$.

\textit{Stage 2:} %
We then train a supervised model $g_\theta:(0,1)\times\mathbb R^p\times\mathbb R^d\to\mathbb R$
to estimate the outcome model at values $(z,x,e_s)$. We form the pooled regression dataset
$$
\mathcal T
:= \bigcup_{s\in\mathcal S_{\mathrm{tr}}\cup\{0\}}\ \bigcup_{z\in\mathcal Z}  
\Big\{ \big( z,\ X_i,\ e_s,\ \hat\gamma_s(z,X_i)\big)\ :\ S_i=s\Big\},
$$

and fit $g_\theta$ by empirical risk minimization:
$$
\hat\theta \in \arg\min_\theta \sum_{s\in\mathcal S_{\mathrm{tr}} \cup \{0\}}\ \sum_{i:S_i=s}\ \sum_{z\in\mathcal Z}
\Big(\hat\gamma_s(z,X_i) - g_\theta(z,X_i,e_s)\Big)^2.
$$

\textit{Stage 3:} Given the fitted meta-model $g_{\hat\theta}$ and the target embedding $e_0$, we define the meta-model estimator of the ERF as 
$$
\hat{\tau}^{\text{meta}}_0(z) := \frac{1}{N_0}\sum_{i:S_i=0}g_{\hat\theta}(z,X_i,e_0),
\qquad z \in \mathcal{Z}.
$$

\begin{table}[t]
\centering
\small
\renewcommand{\arraystretch}{1.2}
\setlength{\tabcolsep}{3.5pt}
\caption{Summary of proposed estimators and baselines.}
\label{tab:methods_summary}

\begin{tabularx}{\linewidth}{
    @{}
    L{3cm}
    C{1.2cm}
    C{1.65cm}
    C{1.65cm}
    C{1.9cm}
    Y
    @{}
}
\toprule
Method
& Symbol
& Uses source tasks?
& Uses target task?
& Uses embeddings?
& Description \\
\midrule

\textbf{Kernel-weighted (proposed)}
& $\hat{\tau}_0^{\mathrm{fs}}$
& $\checkmark$
& $\checkmark$
& $\checkmark$
& Estimate task-specific outcome models $\hat{\gamma}_s(z,x)$ and form
$\hat{\gamma}^{\mathrm{fs}}_0=(1-w_0)\sum_{s\in\mathcal S_{\mathrm{tr}}}\pi_s\hat{\gamma}_s+w_0\hat\gamma_0$, where $\pi_s\propto\exp(-R_s/\lambda)$, $R_s=\delta(e_s,e_0)+\kappa q_s$, and $w_0=b^2/(b^2+v_0)$. \\
\addlinespace[3pt]

Target-only
& $\hat{\tau}_0^{\mathrm{target}}$
& $\times$
& $\checkmark$
& $\times$
& Estimate the outcome model in the target task $\hat{\gamma}_0(z,x)$ using only $\mathcal D_0$ and average over target covariates. \\

\addlinespace[3pt]

Naive pooling
& $\hat{\tau}_0^\mathrm{naive}$
& $\checkmark$
& $\checkmark$
& $\times$
& Pool all source and target task data and fit a single outcome regression $\mu(z,x)$; estimate the target ERF by averaging $\hat{\mu}(z,X_i)$ over target covariates. \\

\addlinespace[3pt]

\makecell[l]{Pooling with \\embeddings}
& $\hat{\tau}_0^\mathrm{pool}$
& $\checkmark$
& $\checkmark$
& $\checkmark$
& Pool all source and target task data and fit a single outcome regression $\mu(z,x,e)$; estimate the target ERF by %
averaging $\hat{\mu}(z,X_i,e_0)$ over target covariates. \\

\addlinespace[3pt]

Meta-learning
& $\hat{\tau}_0^\mathrm{meta}$
& $\checkmark$
& $\checkmark$
& $\checkmark$
& Estimate task-specific outcome models $\hat{\gamma}_s(z,x)$, then train a meta-model
$g_\theta(z,x,e_s)\approx \hat{\gamma}_s(z,x)$; estimate the target ERF by averaging $g_{\hat{\theta}}(z,X_i,e_0)$ over target covariates. \\

\addlinespace[3pt]

\makecell[l]{Pooling with \\descriptors}
& $\hat{\tau}_0^\mathrm{desc}$
& $\checkmark$
& $\checkmark$
& $\times$
& Same as pooling with embeddings, with hand-crafted task descriptors $f_s$ in place of $e_s$. \\

\addlinespace[3pt]

\makecell[l]{Kernel weighting \\(embeddings + \\descriptors)}
& $\hat{\tau}_0^{\mathrm{fs,desc}}$
& $\checkmark$
& $\checkmark$
& $\checkmark$
& Same as kernel weighting, with each task represented by $(e_s,f_s)$. \\

\bottomrule
\end{tabularx}
\end{table}
 
\paragraph{Estimation (synthetic).} %
For the synthetic experiments, we estimate each
task-specific outcome model by ridge regression on the feature map of the data-generating process, $\phi(z,x) =$ $(1, z, z^2, x_1,\dots,x_{p},$ $z x_1,\dots,z x_{p'})$, so the outcome model is correctly specified (details in Appendix Section \ref{suppsec:synthetic-experiment}). %
The ridge penalty is selected by leave-one-out cross-validation (\texttt{RidgeCV}, 20 log-spaced candidates in $[10^{-3},10^{3}]$), and each source task outcome model is constructed by averaging five models, each trained with a different fold held out, to reduce overfitting. Lastly, predictions of every outcome model are clipped to $[-B, B]$, the range of the true outcome models (Appendix~\ref{suppsec:synthetic-experiment}), so that the estimated outcome models are bounded as required by Assumption (A2).
For baselines that use the task embedding (pooling with embeddings and meta-learning), we use a gradient-boosted tree (\texttt{HistGradientBoostingRegressor}) to flexibly capture the nonlinear $\tanh(e_s)$ dependence. The hyperparameters $(\lambda,\kappa)$ are selected over the $H=10$ source tasks closest to the target, and the target task weight uses $20$ bootstrap resamples (Algorithm~\ref{alg:fewshot}). The target task outcome model uses $\min\{5,\max(2,\lfloor N_0/5\rfloor)\}$ folds. $\kappa$ is searched over $0$ and 19 log-spaced values in $[0.01,10]\times d_{\max}/(q_{\max}-q_{\min})$, where $q_{\max}$ and $q_{\min}$ are the largest and smallest estimation difficulty scores among the source tasks, and $\lambda$ over 100 log-spaced values in $[d_{\min},d_{\max}]$, the minimum and maximum embedding distances between pairs of source tasks. The tuning grid $\mathcal Z$ and the meta-learning Stage 2 grid each have 20 equally spaced points spanning the evaluation grid.

\paragraph{Estimation (MIMIC-Sepsis).} For the MIMIC-Sepsis experiment, we estimate each task-specific outcome model using a featurizer that concatenates a quadratic B-spline basis of $Z$ (3 knots, 1 interior), standardized covariates $X$, and all pairwise products between the spline basis and each covariate, followed by ridge regression with the regularization penalty selected by leave-one-out cross-validation (\texttt{RidgeCV}, 20 log-spaced candidates in $[10^{-3},10^3]$). Each source task outcome model is constructed by averaging three models, each trained with a different fold held out. The treatment $Z$ is globally scaled to $[0,1]$ prior to fitting; ERFs are evaluated for the exposure values $\mathcal{Z}=\{z_1,\dots,z_{100}\}\subset[0.4,0.8]$. For the meta-learning baseline, the Stage 2 meta-model uses \texttt{StandardScaler} and \texttt{RidgeCV} with the same quadratic B-spline basis as the task-specific outcome models. %
The hyperparameters $(\lambda,\kappa)$ and the target task weight are chosen as in the synthetic data experiment, and kernel weighting is averaged over $20$ bags of $90\%$ of the source tasks (Appendix~\ref{suppsec:alg}).

\paragraph{Estimation (Air pollution).} For the air pollution experiment, we estimate each task-specific outcome model using a featurizer that concatenates a quadratic B-spline basis of $Z$ (3 knots, 1 interior), standardized covariates $X$, and all pairwise products between the spline basis and each covariate, followed by ridge regression with the regularization penalty selected by leave-one-out cross-validation (\texttt{RidgeCV}, 20 log-spaced candidates in $[10^{-3},10^3]$). Before standardizing covariates $X$ we take a $\log(1+x)$ transform of population density, the racial and ethnic
composition variables, median home value, and median household income to reduce skew. Each source task outcome model is constructed by averaging three models, each trained with a different fold held out. The treatment $Z$ is globally scaled to $[0,1]$ prior to fitting; ERFs are evaluated at $100$ equally spaced exposure values corresponding to PM$_{2.5}$ values of $6$--$12$ $\mu g/m^3$. For the meta-learning baseline, the Stage 2 meta-model uses \texttt{StandardScaler} and \texttt{RidgeCV} with the same quadratic B-spline basis as the task-specific outcome models. The hyperparameter $\kappa$ and the target task weight are chosen in the same way as in the synthetic data experiment, except that $\lambda$ is searched over 100 log-spaced values in $[0.001, d_{\max}]$, and kernel weighting is averaged over $20$ bags of $90\%$ of the source tasks (Appendix~\ref{suppsec:alg}). 

Throughout all experiments, we use the task-specific estimation difficulty $q_s \propto N_s^{-1/2}$. 

\paragraph{Uncertainty quantification.} Because the source datasets are generally much larger than the few-shot target samples, we expect the main contribution to sampling variability to come from the target data. Our experiments therefore assess this variability by repeating the analysis over ten target subsampling seeds. Resampling the source data and refitting the source outcome models and weights would capture additional variability, but we expect its contribution to be much smaller.

Conceptually, our evaluation of uncertainty can also be considered under a conditional perspective. That is, given the observed source datasets, how well can a new target's ERF be estimated from $N_0$ observations? This conditional framing has precedents in few-shot evaluation \citep{chen2019closer} and uncertainty quantification in transfer learning \citep{hickey2024transfer}. Under this conditional framing, target-only subsampling assesses how estimation performance varies with the available target observations, given the sources already observed.

\paragraph{Computation}
The synthetic experiment was run on a computing cluster, with each regime using 8 CPU cores and 6 GB of RAM (about 20 minutes to 1 hour per regime). The MIMIC-Sepsis experiment was run locally on a MacBook Air with Apple M1 chip and 8 GB RAM. The air pollution analysis, which uses restricted-access Medicare data, was run on a secure computing environment for regulated data using 32 CPU cores and 60 GB of RAM.

\section{Synthetic data experiment}
\label{suppsec:synthetic-experiment}
\textbf{Simulation settings.}
Each simulation replicate consists of one target task $s=0$ and $K$ source tasks $s \in \{1,\dots,K\}$. Each task is associated with an embedding $e_s \in \mathbb{R}^{d}$. The target embedding is drawn as $e_0 = r_0 u_0,$ where $u_0$ is sampled uniformly from the positive-orthant unit sphere, $\{x \in \mathbb{R}^{d}: x_i \geq 0, i = 1, \ldots, d, ||x||_2 = 1\}$ and $r_0 \sim \mathrm{Unif}(r_{\min}, r_{\max})$. Source embeddings $e_s = r_s u_s$ are drawn independently, with $u_s$ uniform on the full unit sphere and $r_s \sim \mathrm{Unif}(r_{\min}, r_{\max})$. By varying the distribution of radii of task embeddings $\{r_s\}$, we control the distribution of source--target embedding distances; restricting the target embedding to the positive-orthant unit sphere ensures that the target embedding is not on average in the center of the embedding distribution.

Conditional on task $s$, we generate covariates $X_i \in \mathbb{R}^p$ from a normal distribution with truncation. Specifically, we generate
$
X_i \mid S_i=s \sim N(\mu_s, I_p) \text{ truncated to } \mathcal{X} = [\mu_{\mathrm{fixed}} - c\mathbf{1},\ \mu_{\mathrm{fixed}} + c\mathbf{1}],
$
with $c = 5$, where $\mu_{\mathrm{fixed}} \sim N(0, I_p)$ is drawn once and held fixed across replicates, and the task-specific mean vectors $\mu_s \in \mathbb{R}^p$ are drawn independently across tasks. To control the degree of covariate shift, we set
$
\mu_s \sim N(\mu_{\mathrm{fixed}},\sigma_X^2 I_p),
$
so that larger values of $\sigma_X$ induce greater variation in the covariate distributions $P_{X\mid S=s}$ across tasks. In particular, when $\sigma_X=0$, the covariate distribution is identical across tasks. Because each covariate density is bounded above and below on the common compact support $\mathcal{X}$, the density ratios $dP_{X\mid S=0}/dP_{X\mid S=s}$ are bounded and Assumption (A4) holds.

We then generate a continuous treatment $Z_i \in (0,1)$ from a task-specific Beta regression model. For each task $s$, let $m_s(x)=\mathrm{expit}(\alpha_s^\top x + b_s),$
where the coefficients $\alpha_s \sim N(0, I_p/p)$ and intercepts $b_s \sim N(0,1)$ are drawn independently across tasks. Conditional on $(X_i,S_i=s)$, we generate
$
Z_i \mid X_i=x,S_i=s
\sim
\mathrm{Beta}\!\left(\kappa m_s(x),\kappa\{1-m_s(x)\}\right),
$
where $\kappa>0$ controls the conditional concentration of the treatment around its mean. This construction yields a continuous treatment with task-specific confounding and preserves positivity on $(0,1)$.

To generate outcomes, let $\phi(z,x) \in \mathbb{R}^q$ denote a fixed feature map of the treatment and covariates. In our implementation, we take
$$
\phi(z,x)
=
\left(1,\ z,\ z^2,\ x_1,\dots,x_p,\ zx_1,\dots,zx_{p^\prime}\right)^\top,
$$
where $p^\prime \le p$ controls the number of treatment--covariate interaction terms. We then define the task-specific conditional exposure-response function as
$$
\gamma_s(z,x) = \phi(z,x)^\top\!\bigl(\beta_0 + \Gamma\tanh(e_s)\bigr)
$$
where $\beta_0 \in \mathbb{R}^q$ and $\Gamma \in \mathbb{R}^{q\times d}$ are fixed across replicates. To produce ERFs with pronounced curvature, the $z$-dependent components of $\beta_0$ and $\Gamma$ (those corresponding to $z$, $z^2$, and $zx_1,\dots,zx_{p^\prime}$) are scaled by a factor of $2$ after drawing. Finally, outcomes are generated as
$$
Y_i = \gamma_{S_i}(Z_i,X_i) + \varepsilon_i,
\qquad
\varepsilon_i \sim N(0,\sigma_Y^2) \text{ truncated to } [-3\sigma_Y,\ 3\sigma_Y].$$
The data generating process is designed to satisfy the causal assumptions required within each task. In potential outcome notation, $Y_i(z) = \gamma_{S_i}(z, X_i) + \varepsilon_i$ for every $z \in (0,1)$ and $Y_i = Y_i(z)$ for $Z_i = z$, so consistency holds within each task. Since $Z_i$ is drawn from a distribution that depends only on $(X_i, S_i)$, and $\varepsilon_i$ is independent of $(X_i, Z_i, S_i)$, conditional ignorability $Z_i \indep Y_i(z) \mid X_i, S_i$ holds by construction. Lastly, because the covariates lie in the compact box $\mathcal{X}$, $m_s(x)$ is bounded away from $0$ and $1$, so the conditional density of $Z_i$ given $(X_i, S_i)$ is bounded away from zero on the evaluation range $z \in [0.01, 0.99]$.

Furthermore, the data generating process is designed to satisfy the assumptions of our theoretical framework (A1-A5). Since covariates lie in the compact box $\mathcal{X}$ and $z \in [0,1]$, $\phi(z,x)$ is bounded, and
\begin{align*}
    |\gamma_s(z,x)-\gamma_0(z,x)| &\le \|\phi(z,x)\|_2\,\|\Gamma\|_{\mathrm{op}}\,\|\tanh(e_s)-\tanh(e_0)\|_2 \le L(z)\,\|e_s-e_0\|_2,\\
    L(z) &= \sup_{x \in \mathcal{X}}\|\phi(z,x)\|_2\,\|\Gamma\|_{\mathrm{op}} < \infty,
\end{align*} 
where the second inequality uses that $\tanh$ is $1$-Lipschitz componentwise. Hence Assumption A3 holds with $\delta(e_s,e_0)=\|e_s-e_0\|_2$. Moreover, since $|\tanh(\cdot)| \le 1$, every outcome model is bounded, $|\gamma_s(z,x)| \le B := \sum_{j}\sup_{z\in[0,1],\,x\in\mathcal{X}}|\phi_j(z,x)|\,\bigl(|\beta_{0j}| + \sum_{k}|\Gamma_{jk}|\bigr)$ for all $s$, $z$ and $x \in \mathcal{X}$, and outcomes are bounded by $B + 3\sigma_Y$.

For each replicate, we observe $N_s$ complete observations $(X_i,Z_i,Y_i)$ from each source task $s \in \{1,\dots,K\}$ and $N_0$ complete target task observations $(X_i,Z_i,Y_i)$, with $N_0 \ll \min_{s \ge 1} N_s$. An additional $N_{\mathrm{eval}}$ unlabeled target covariate observations $\{X_i:S_i=0\}$ are used for ERF averaging. We estimate the target task ERF $\tau_0(z)$ for $G= 100$ equally-spaced exposure values $z \in \mathcal Z \subset (0,1)$.   

We vary five main aspects of the simulation design, to examine how performance varies with the key quantities in Proposition \ref{prop:fs_finite_sample}. First, to study the role of covariate shift, we vary $\sigma_X$. Second, to study the role of the number of available source tasks, we vary $K$. Third, to study the role of source task estimation error, we vary the task-specific sample sizes $\{N_s\}_{s=1}^K$. Fourth, to study the role of embedding mismatch, we vary the distribution of source task distances $\{r_s\}_{s=1}^K$, thereby controlling how close the nearest source task is to the target in embedding space. Fifth, we vary the number $N_0$ of target task observations. Throughout, we take the embedding distance metric to be the $L_2$ norm. Table \ref{tab:simulation-settings} summarizes the simulation regimes used in our experiments. We perform $1000$ replications for every regime, and evaluate all estimators via root mean integrated squared error (RMISE) relative to the true ERF for $G = 100$ equally spaced exposure  values $z_g$ in $[0.01, 0.99]$. RMISE is defined as 
\[
\mathrm{RMISE}(\hat{\tau}_0, \tau_0)
=
\sqrt{
\frac{1}{G}
\sum_{g=1}^{G}
\left\{
\hat{\tau}_0(z_g) - \tau_0(z_g)
\right\}^2
}.
\]

\begin{table}[!ht]
\centering
\small
\begin{tabular}{lccccccc}
\toprule
 Regime & $\sigma_X$ & $K$ & $N_s$ & $r_s$ distribution & $N_{\mathrm{eval}}$ & $N_0$ $(X_i, Z_i, Y_i)$\\
\midrule
A1: Baseline                     & 0.5  & 10 & 1000 & $\mathrm{Unif}(0,3)$   & 500 & 10 \\                                                                                          
A2: Low covariate shift          & 0.25 & 10 & 1000 & $\mathrm{Unif}(0,3)$   & 500 & 10 \\                                                                                          
A3: High covariate shift         & 1.0  & 10 & 1000 & $\mathrm{Unif}(0,3)$   & 500 & 10 \\                                                                                          
A4: Few source tasks             & 0.5  &  5 & 1000 & $\mathrm{Unif}(0,3)$   & 500 & 10 \\                                                                                          
A5: Many source tasks            & 0.5  & 25 & 1000 & $\mathrm{Unif}(0,3)$   & 500 & 10 \\                                                                                          
A6: Small source samples         & 0.5  & 10 &  500 & $\mathrm{Unif}(0,3)$   & 500 & 10 \\                                                                                          
A7: Large source samples         & 0.5  & 10 & 2000 & $\mathrm{Unif}(0,3)$   & 500 & 10 \\                                                                                          
A8: Near sources                 & 0.5  & 10 & 1000 & $\mathrm{Unif}(0,1)$   & 500 & 10 \\                                                                                          
A9: Far sources                  & 0.5  & 10 & 1000 & $\mathrm{Unif}(0,6)$   & 500 & 10 \\                                                                                          
A10: Very near sources           & 0.5  & 10 & 1000 & $\mathrm{Unif}(0,0.5)$ & 500 & 10 \\                                                                                          
A11: Very far sources            & 0.5  & 10 & 1000 & $\mathrm{Unif}(0,9)$   & 500 & 10 \\                                                                                          
A12: No covariate shift          & 0    & 10 & 1000 & $\mathrm{Unif}(0,3)$   & 500 & 10 \\                                                                                          
A13: Very high covariate shift   & 2.0  & 10 & 1000 & $\mathrm{Unif}(0,3)$   & 500 & 10 \\                                                                                          
A14: Very few source tasks       & 0.5  &  3 & 1000 & $\mathrm{Unif}(0,3)$   & 500 & 10 \\                                                                                          
A15: Very many source tasks      & 0.5  & 50 & 1000 & $\mathrm{Unif}(0,3)$   & 500 & 10 \\                                                                                          
A16: Very small source samples   & 0.5  & 10 &  100 & $\mathrm{Unif}(0,3)$   & 500 & 10 \\                                                                                          
A17: Very large source samples   & 0.5  & 10 & 5000 & $\mathrm{Unif}(0,3)$   & 500 & 10 \\            

A18: Very few target covariates  & 0.5  & 10 & 1000 & $\mathrm{Unif}(0,3)$   &   10 & 10 \\                                                                                          
A19: Few target covariates       & 0.5  & 10 & 1000 & $\mathrm{Unif}(0,3)$   &  20 & 10 \\                                                                                          
A20: Moderate target covariates  & 0.5  & 10 & 1000 & $\mathrm{Unif}(0,3)$   &  50 & 10 \\            

A21: Many target covariates      & 0.5  & 10 & 1000 & $\mathrm{Unif}(0,3)$   &  100 & 10 \\                                                                                          
A22: Very many target covariates & 0.5  & 10 & 1000 & $\mathrm{Unif}(0,3)$   & 200 & 10 \\  
\midrule
B1: Very near sources    & 0.5 & 10 & 1000 & $\mathrm{Unif}(0,0.5)$ & 500 & 10, 25, 50 \\                                                                                               
B2: Near sources         & 0.5 & 10 & 1000 & $\mathrm{Unif}(0,1)$   & 500 & 10, 25, 50 \\                                                                                               
B3: Baseline             & 0.5 & 10 & 1000 & $\mathrm{Unif}(0,3)$   & 500 & 10, 25, 50 \\                                                                                               
B4: Far sources          & 0.5 & 10 & 1000 & $\mathrm{Unif}(0,6)$   & 500 & 10, 25, 50 \\                                                                                               
B5: Very far sources     & 0.5 & 10 & 1000 & $\mathrm{Unif}(0,9)$   & 500 & 10, 25, 50 \\  \bottomrule
\end{tabular}
\caption{Simulation regimes. Regimes A1--A17 each vary one parameter from A1 (baseline); A18--A22 vary $N_{\mathrm{eval}}$, the number of unlabeled target covariate observations used for ERF averaging. Regimes B1--B5 vary the source-target embedding distance and $N_0$, the number of labeled target observations. All regimes are run in the few-shot setting with at least $N_0=10$ labeled target observations. Fixed across all regimes: $p=10$, $p'=5$, $d=10$, $\kappa=20$, $\sigma_Y=1$, $z\text{-scale}=2$.}
\label{tab:simulation-settings}
\end{table}

\textbf{Results.}
Tables \ref{tab:zs-few-shot-results}--\ref{tab:few-shot-rmise} present the results. Kernel weighting has the lowest RMISE in 18 of the 22 A regimes and improves on the target-only estimator in all of them; meta-learning has marginally lower RMISE in regimes A4, A14, A15 and A16. In the B regimes, the advantage of kernel weighting over target-only decreases as source tasks become more distant and as $N_0$ grows; with $N_0 = 50$ in regimes B3--B5, target-only is slightly more accurate (differences at most $0.05$).

\begin{landscape}
\begin{table}[t]
\centering
\small
\begin{tabular}{llccccc}
\toprule
Regime & Description & Kernel weighting & Target-only & Naive pooling & Pooling with embeddings & Meta-learning \\
\midrule
A1 & Baseline & \textbf{1.444} & 1.699 & 2.554 & 1.701 & 1.584 \\
A2 & Low covariate shift & \textbf{1.336} & 1.539 & 2.477 & 1.538 & 1.427 \\
A3 & High covariate shift & \textbf{1.810} & 2.206 & 2.956 & 2.263 & 2.030 \\
A4 & Few source tasks & 1.548 & 1.699 & 2.800 & 1.696 & \textbf{1.493} \\
A5 & Many source tasks & \textbf{1.417} & 1.699 & 2.313 & 1.638 & 1.510 \\
A6 & Small source samples & \textbf{1.444} & 1.699 & 2.546 & 1.657 & 1.517 \\
A7 & Large source samples & \textbf{1.438} & 1.699 & 2.558 & 1.731 & 1.641 \\
A8 & Near sources & \textbf{0.856} & 1.566 & 1.082 & 0.996 & 0.920 \\
A9 & Far sources & \textbf{1.683} & 1.802 & 3.637 & 2.158 & 1.950 \\
A10 & Very near sources & \textbf{0.525} & 1.530 & 0.583 & 0.730 & 0.659 \\
A11 & Very far sources & \textbf{1.771} & 1.852 & 4.173 & 2.371 & 2.145 \\
A12 & No covariate shift & \textbf{1.300} & 1.497 & 2.460 & 1.485 & 1.381 \\
A13 & Very high covariate shift & \textbf{2.781} & 3.421 & 4.172 & 3.735 & 3.219 \\
A14 & Very few source tasks & 1.615 & 1.699 & 2.971 & 1.947 & \textbf{1.565} \\
A15 & Very many source tasks & 1.386 & 1.699 & 2.214 & 1.447 & \textbf{1.370} \\
A16 & Very small source samples & 1.465 & 1.699 & 2.491 & 1.483 & \textbf{1.369} \\
A17 & Very large source samples & \textbf{1.442} & 1.699 & 2.560 & 1.784 & 1.669 \\
A18 & Very few target covariates & \textbf{1.759} & 1.876 & 2.815 & 1.945 & 1.833 \\
A19 & Few target covariates & \textbf{1.600} & 1.800 & 2.653 & 1.810 & 1.666 \\
A20 & Moderate target covariates & \textbf{1.506} & 1.738 & 2.586 & 1.738 & 1.599 \\
A21 & Many target covariates & \textbf{1.455} & 1.718 & 2.570 & 1.716 & 1.593 \\
A22 & Very many target covariates & \textbf{1.465} & 1.719 & 2.564 & 1.714 & 1.592 \\
\bottomrule
\end{tabular}
\caption{RMISE for regimes A1--A22 ($N_0 = 10$), computed for each replicate over the $G = 100$ grid points and averaged over $S = 1000$ replicates. Bold indicates the lowest RMISE in each row.}
\label{tab:zs-few-shot-results}
\end{table}

\begin{table}[t]
\centering
\small
\begin{tabular}{llccccc}
\toprule
Regime & $N_0$ & Kernel weighting & Target-only & Naive pooling & Pooling with embeddings & Meta-learning \\
\midrule
\multirow{3}{*}{B1} & 10 & \textbf{0.525} & 1.530 & 0.583 & 0.730 & 0.659 \\
 & 25 & \textbf{0.485} & 0.977 & 0.581 & 0.697 & 0.652 \\
 & 50 & \textbf{0.440} & 0.767 & 0.576 & 0.655 & 0.618 \\
\midrule
\multirow{3}{*}{B2} & 10 & \textbf{0.856} & 1.566 & 1.082 & 0.996 & 0.920 \\
 & 25 & \textbf{0.719} & 0.995 & 1.077 & 0.922 & 0.859 \\
 & 50 & \textbf{0.631} & 0.781 & 1.068 & 0.839 & 0.784 \\
\midrule
\multirow{3}{*}{B3} & 10 & \textbf{1.444} & 1.699 & 2.554 & 1.701 & 1.584 \\
 & 25 & \textbf{1.036} & 1.065 & 2.541 & 1.476 & 1.346 \\
 & 50 & 0.867 & \textbf{0.823} & 2.520 & 1.260 & 1.137 \\
\midrule
\multirow{3}{*}{B4} & 10 & \textbf{1.683} & 1.802 & 3.637 & 2.158 & 1.950 \\
 & 25 & 1.124 & \textbf{1.123} & 3.619 & 1.800 & 1.589 \\
 & 50 & 0.910 & \textbf{0.859} & 3.588 & 1.492 & 1.322 \\
\midrule
\multirow{3}{*}{B5} & 10 & \textbf{1.771} & 1.852 & 4.173 & 2.371 & 2.145 \\
 & 25 & \textbf{1.150} & 1.157 & 4.151 & 1.959 & 1.739 \\
 & 50 & 0.920 & \textbf{0.875} & 4.117 & 1.620 & 1.432 \\
\bottomrule
\end{tabular}
\caption{RMISE for regimes B1--B5 and target sample sizes $N_0$, computed for each replicate over the $G = 100$ grid points and averaged over $S = 1000$ replicates. Bold indicates the lowest RMISE in each row.}
\label{tab:few-shot-rmise}
\end{table}

\end{landscape}

\section{MIMIC-Sepsis experiment}
\label{suppsec:mimic}

\subsection{Data}
The MIMIC-Sepsis benchmarking dataset \citep{huang2025mimic} was derived from the MIMIC-IV database \citep{johnson2023mimic} and contains longitudinal clinical measurements for critically ill patients with sepsis as well as clinical interventions relevant to sepsis management. The dataset includes $35,206$ ICU stays with time-aligned physiological variables, laboratory measurements, and treatment indicators, including fluid administration, vasopressors, mechanical ventilation, and antibiotics.%
\footnote{We use MIMIC-IV version 3.1 to create the MIMIC-Sepsis cohort. Version differences result in minor numerical discrepancies relative to the original benchmark cohort; for example, our cohort size is $35,206$ instead of $35,239$.}

We restricted the cohort to patients without mechanical ventilation or vasopressor use during the first 24 hours of the sepsis trajectory. Because treatment is also defined during this window, patients receiving early mechanical ventilation or vasopressors represent a clinically distinct, high-severity subgroup for whom fluid management and subsequent length of ICU stay may be strongly driven by organ-support needs. This restriction therefore focuses the analysis on patients whose early treatment course was not dominated by major organ-support needs, improving comparability across antibiotic-defined treatment types and making the interpretation of cumulative fluid balance as the continuous treatment more meaningful.

Of the $15,862$ ICU stays in this cohort, we exclude the $4,307$ stays without antibiotics during the first $24$ hours. After trimming the cumulative fluid balance variable to the 5th--95th percentile range (to remove implausible extreme values), $10,399$ ICU stays remain.
Our goal is to estimate the ERF linking early sepsis treatments, measured during the first $24$ hours of the sepsis trajectory, to subsequent length of ICU stay. 

\paragraph{Continuous treatments $(Z).$} 

We consider $896$ continuous treatment types (tasks), each defined as cumulative fluid balance (mL) during the first $24$ hours of the sepsis trajectory within an antibiotic-defined treatment group. Cumulative fluid balance is computed as cumulative fluid input minus cumulative urine output at the end of the first $24$ hours. Previous work has linked positive fluid balance to adverse clinical outcomes in sepsis patients \citep{brotfain2016positive, neyra2016cumulative, sakr2017higher}. We define treatment types as cumulative fluid balance paired with a specific antibiotic regimen. We retain all tasks with at least $50$ patients, yielding $30$ treatment types. Table \ref{tab:abx-regimens} summarizes the five largest treatment types.

\begin{table}[!ht]
\centering
\renewcommand{\arraystretch}{1.2}
\caption{Treatment types with the $5$ highest sample sizes considered in the MIMIC-Sepsis dataset. }
\label{tab:abx-regimens}
\small
\begin{tabularx}{\linewidth}{
  @{}
  >{\RaggedRight\arraybackslash}p{0.25\linewidth}
  c
  >{\RaggedRight\arraybackslash}X
  @{}
}\toprule
Treatment type & Number of patients & Attributes $a_s$ \\
\midrule
Cumulative fluid balance (mL) with Cefepime. &  1180 & This ICU patient group received cefepime (2g vial, intravenous) during the first 24 hours of their sepsis trajectory. CefePIME is used for: other specified bacterial diseases. Intravenous administration: Administration within or into a vein or veins.
\\
Cumulative fluid balance (mL) with Piperacillin-Tazobactam. & 1171 &  This ICU patient group received piperacillin-tazobactam (4.5 g frozen bag, intravenous) during the first 24 hours of their sepsis trajectory. Piperacillin-Tazobactam is used for: first choice: peritonitis (severe); neutropenia (high-risk); other specified pneumonia (hospital-acquired pneumonia); peritoneal abscess (severe); combined with clindamycin: necrotising fasciitis. Intravenous administration: Administration within or into a vein or veins.
\\
Cumulative fluid balance (mL) with Ceftriaxone. & 1107 & This ICU patient group received ceftriaxone (1g vial, intravenous) during the first 24 hours of their sepsis trajectory. CefTRIAXone is used for: first choice: combined with metronidazole: necrotising fasciitis. Intravenous administration: Administration within or into a vein or veins.
\\
Cumulative fluid balance (mL) with Azithromycin. & 562 &  This ICU patient group received azithromycin (250 mg tablet, oral or nasogastric tube) during the first 24 hours of their sepsis trajectory. Azithromycin is used for: first choice: trachoma; combined with ceftriaxone: gonococcal infection; second choice: combined with cefixime: gonococcal infection. Oral or nasogastric tube administration: Administration to or by way of the mouth.
\\
Cumulative fluid balance (mL) with Levofloxacin. & 386 & This ICU patient group received levofloxacin (750 mg tablet, oral or nasogastric tube) during the first 24 hours of their sepsis trajectory. Oral or nasogastric tube administration: Administration to or by way of the mouth.
\\
\bottomrule
\end{tabularx}
\end{table}

\paragraph{Treatment attributes $a_s$.} For each treatment type, we construct treatment attributes $a_s$ as a short natural-language description of the antibiotic exposure defining the group. For groups receiving antibiotics, the description includes the antibiotic agent(s), the most common product strength and administration route observed in the medication records, selected indication information from the \href{https://aware.essentialmeds.org/list}{WHO AWaRe antibiotic list}, and standardized route definitions from the \href{https://www.fda.gov/drugs/data-standards-manual-monographs/route-administration}{FDA Data Standards Manual}. Treatment attributes $a_s$ for the five largest treatment types are provided in Table \ref{tab:abx-regimens}. 

\paragraph{Embeddings $e_s = \varphi(a_s)$.} We consider two possible embedding models. 

\begin{figure}[!ht]
\centering

\includegraphics[width=0.65\linewidth]{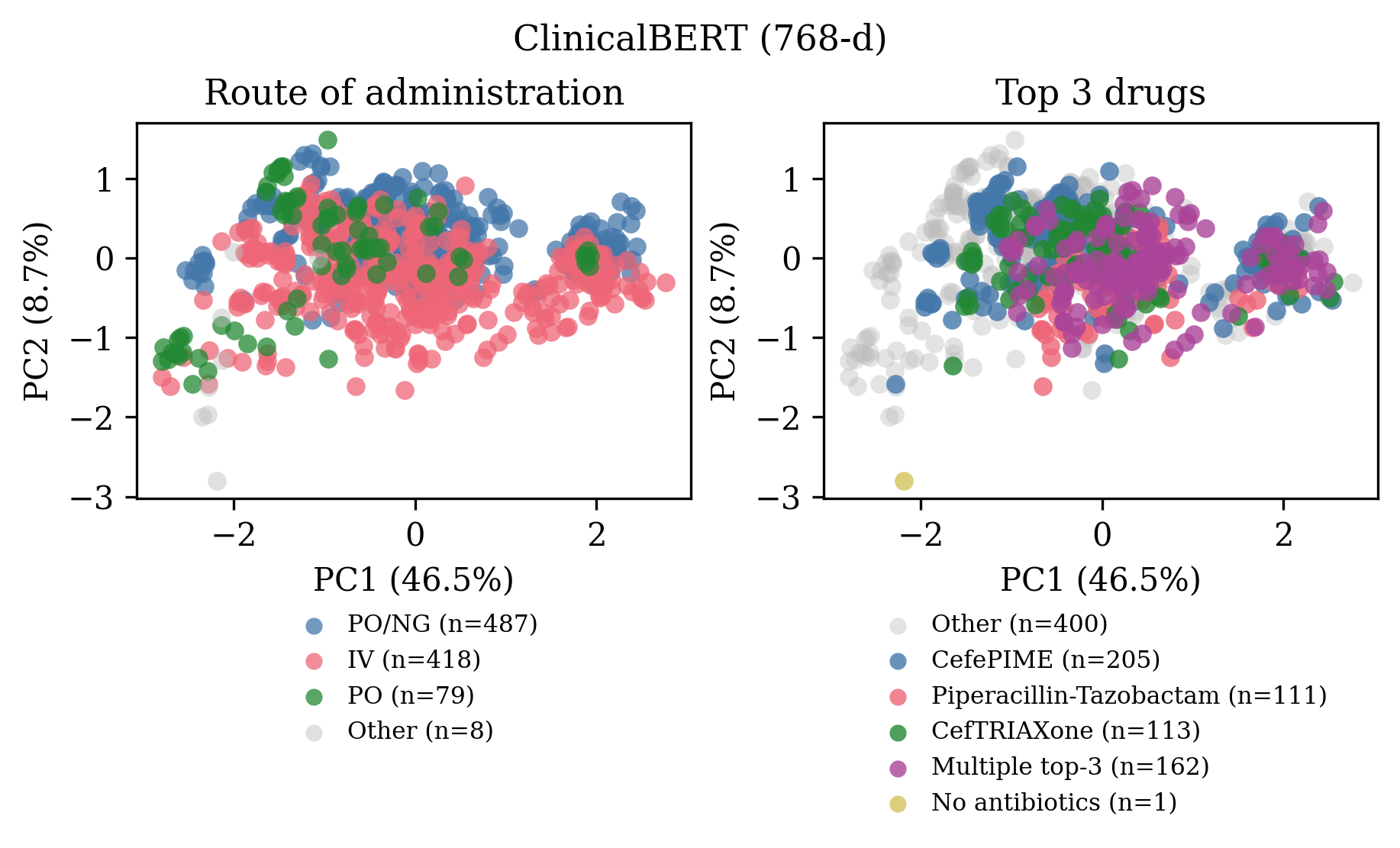}

\vspace{0.5em}

\includegraphics[width=0.65\linewidth]{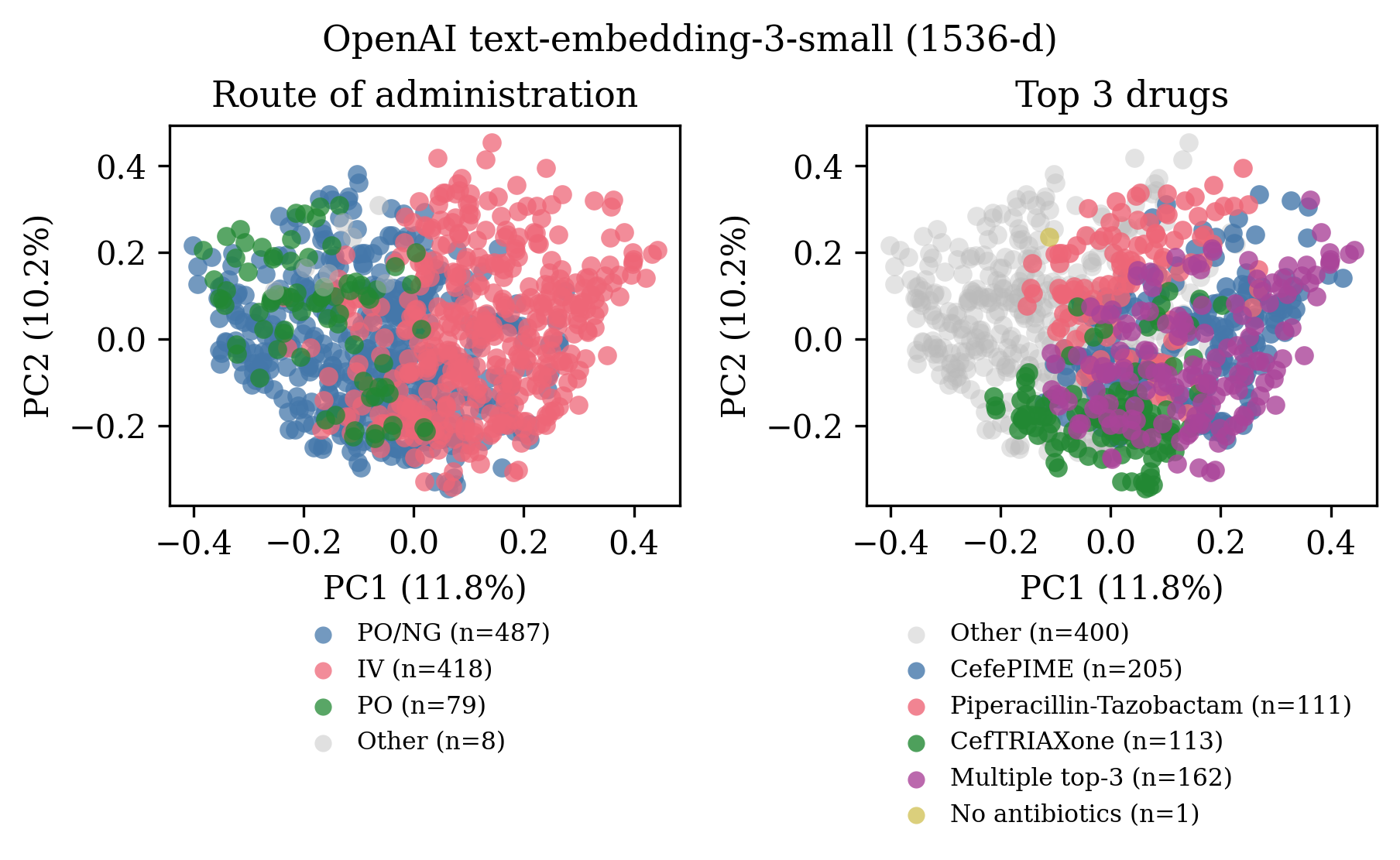}

\caption{MIMIC-Sepsis interventions cluster in embedding space according to textual attributes of the intervention descriptions. The top panel shows the first two principal components of the ClinicalBERT embeddings, and the bottom panel shows the first two principal components of the OpenAI text-embedding-3-small embeddings. In each panel, points are colored by route of administration on the left and by drug type on the right.}
\label{fig:embedding-comparison}

\end{figure}

\begin{enumerate}
    \item For each treatment type, we embed its description $a_s$ using Bio+ClinicalBERT  (Hugging Face ID: \texttt{emilyalsentzer/Bio\_ClinicalBERT})  \citep{alsentzer2019publiclyavailableclinicalbert}, a Bidirectional Encoder Representations from Transformers (BERT) model \citep{devlin2019bert} that is initialized from BioBERT \citep{lee_biobert_2020} and further pretrained on a large corpus of clinical notes and electronic health records. This procedure yields embeddings $e_s \in \mathbb{R}^{768}$ for each treatment description. 
    \item For each treatment type, we embed its description $a_s$ using OpenAI's text-embedding-3-small \citep{openai2024textembedding}, a general-purpose text embedding model. This procedure yields embeddings $e_s \in \mathbb{R}^{1536}$ for each treatment description.
\end{enumerate}Figure \ref{fig:embedding-comparison} plots the first two principal components of the ClinicalBERT and text-embedding-3-small embeddings, showing clustering by different intervention attributes.

\paragraph{Outcomes $(Y).$} 
The outcome of interest is $\log(1 + \text{length of ICU stay in days})$. Using $\log(1+\cdot)$ reduces heavy right-skewness.  

\paragraph{Confounders $(X).$} Baseline covariates $X$ include age, sex, Charlson Comorbidity Index, BMI, and two baseline severity scores, SOFA and SIRS. All covariates are measured at time zero, prior to the first $24$ hours of sepsis treatment, to avoid post-treatment adjustment.

\subsection{Task-specific causal assumptions} We briefly discuss consistency, positivity, and conditional ignorability in the context of the MIMIC-Sepsis experiment. These assumptions are nontrivial because fluid administration, urine output, antibiotics, mechanical ventilation, and vasopressor use are components of a complex longitudinal treatment process. 

Consistency, or the stable unit treatment value assumption (SUTVA), requires that cumulative fluid balance paired with a specific antibiotic regimen correspond to a well-defined treatment. In this experiment, the treatment definition captures two major components of early sepsis management: 24-hour cumulative fluid balance and antibiotic regimen. We restrict the cohort to patients without mechanical ventilation or vasopressor use during the first 24 hours to focus on a more comparable subgroup whose early fluid management is not dominated by organ-support interventions. This restriction improves the interpretability of cumulative fluid balance as a treatment summary within each antibiotic-defined task. Nevertheless, the treatment definition remains an approximation to a more complex longitudinal treatment process. Patients with the same 24-hour cumulative fluid balance and antibiotic regimen may still differ in clinically relevant ways, including fluid timing \citep{lee2014increased, ward2022effect}, fluid type \citep{rochwerg2015fluid}, antibiotic timing \citep{peltan2019ed}, or other aspects of sepsis management not encoded in the task definition.

\begin{figure}[!ht]
\centering
\includegraphics[width=0.9\linewidth]{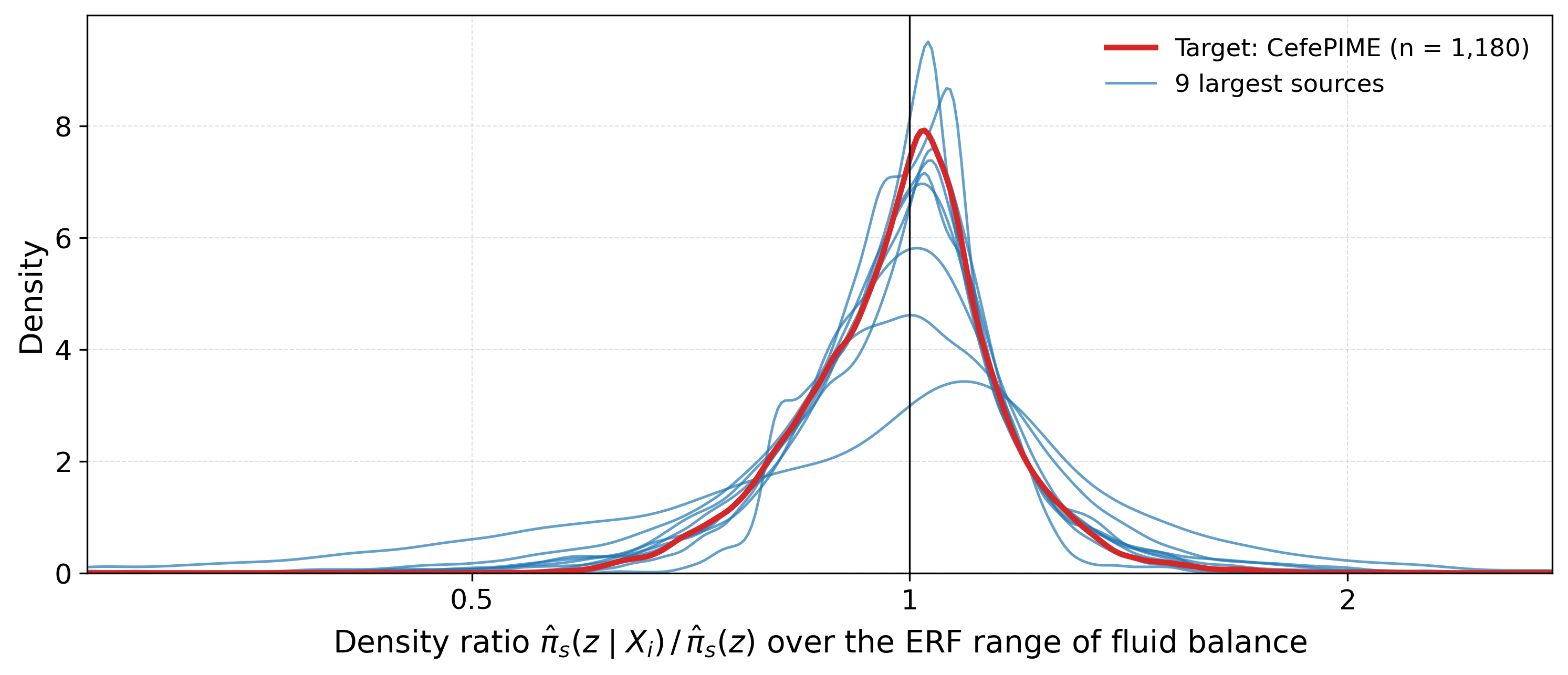}
\caption{Positivity diagnostic in the MIMIC-Sepsis experiment. Distributions of the estimated generalized propensity score ratio $\hat f(z\mid x_i,s)/\hat f(z\mid s)$ for the Cefepime target task (red) and the largest source tasks (blue), over each task's units and the exposure values $z\in\mathcal Z$.}
\label{fig:gps-mimic}
\end{figure}

Positivity requires that the conditional density of normalized cumulative fluid balance is positive for the fluid-balance values under consideration within each task. To address possible positivity violations and limit extrapolation, we restrict estimation to the normalized treatment range $z \in [0.4,0.8]$, which corresponds to a well-supported region of the empirical cumulative fluid balance distribution. This restriction makes the positivity assumption more plausible, although it may not entirely eliminate positivity concerns. Some fluid balance levels may remain uncommon for certain baseline covariate profiles. For example, patients with severe shock may be less likely to receive very low fluid volumes \citep{evans2021surviving}, whereas patients with renal dysfunction, high risk of fluid overload, extreme illness severity, or treatment-limiting clinical decisions may be less likely to receive high fluid volumes \citep{kuttab2019evaluation}. More generally, because fluid resuscitation in sepsis is guided by hemodynamic status, organ dysfunction, and clinician assessment of fluid responsiveness, some regions of the covariate-treatment space may still have limited empirical support. Figure~\ref{fig:gps-mimic} assesses positivity empirically. For the target task and the largest source tasks, it shows the distribution of generalized propensity score ratios $\hat f(z\mid x_i,s)/\hat f(z\mid s)$ over each task's units and the exposure values $z\in\mathcal Z$. Small ratios indicate limited conditional support. The ratios cluster near one, and fewer than $0.02\%$ fall below $0.1$.

Conditional ignorability requires that, within each task, cumulative fluid balance is as good as randomly assigned after adjustment for the measured baseline covariates $X$. In this experiment, $X$ includes pre-treatment demographic characteristics, comorbidity burden, BMI, and baseline SOFA and SIRS scores. These variables capture important differences in baseline patient characteristics, chronic disease burden, organ dysfunction, and systemic inflammatory response before the treatment window. Adjustment for $X$ therefore addresses several major sources of measured confounding in early sepsis management. However, conditional ignorability still remains a strong assumption because treatment decisions in sepsis may also depend on other physiological measurements, laboratory values, evolving clinical status during the first $24$ hours, clinician judgment, patient histories, and co-interventions not fully represented in the task definition or baseline covariates \citep{smith2008factors, driessen2021early}.

For these reasons, the MIMIC-Sepsis analysis should be interpreted as a methodological illustration of the proposed method rather than as definitive evidence of the causal effect of fluid balance on length of ICU stay. When the task-specific causal assumptions hold, the adjusted response curves may be interpreted as causal ERFs. When these assumptions are violated, the curves are better viewed as covariate-adjusted predictive response curves that summarize associations between early cumulative fluid balance and length of ICU stay within antibiotic-defined treatment groups.

\section{Results: MIMIC-Sepsis}
\label{suppsec:mimic-results}
We evaluate all estimators via root mean integrated squared error (RMISE) relative to the full-data reference fit on all available target task observations. 
Performance is studied across several labeled target sample sizes, $N_0 \in \{5, 6, 7, 8, 9, 10,$ $15, 20, 25, 30, 35, 40, 45, 50,$ $75, 100, 500, 1000\}$.
The values $N_0 = 500$ and $N_0 = 1000$ are evaluated only for target tasks with more than $N_0$ patients (four and three of the ten targets, respectively).

\begin{figure}[!ht]
    \centering
    \includegraphics[width = 0.9\linewidth]{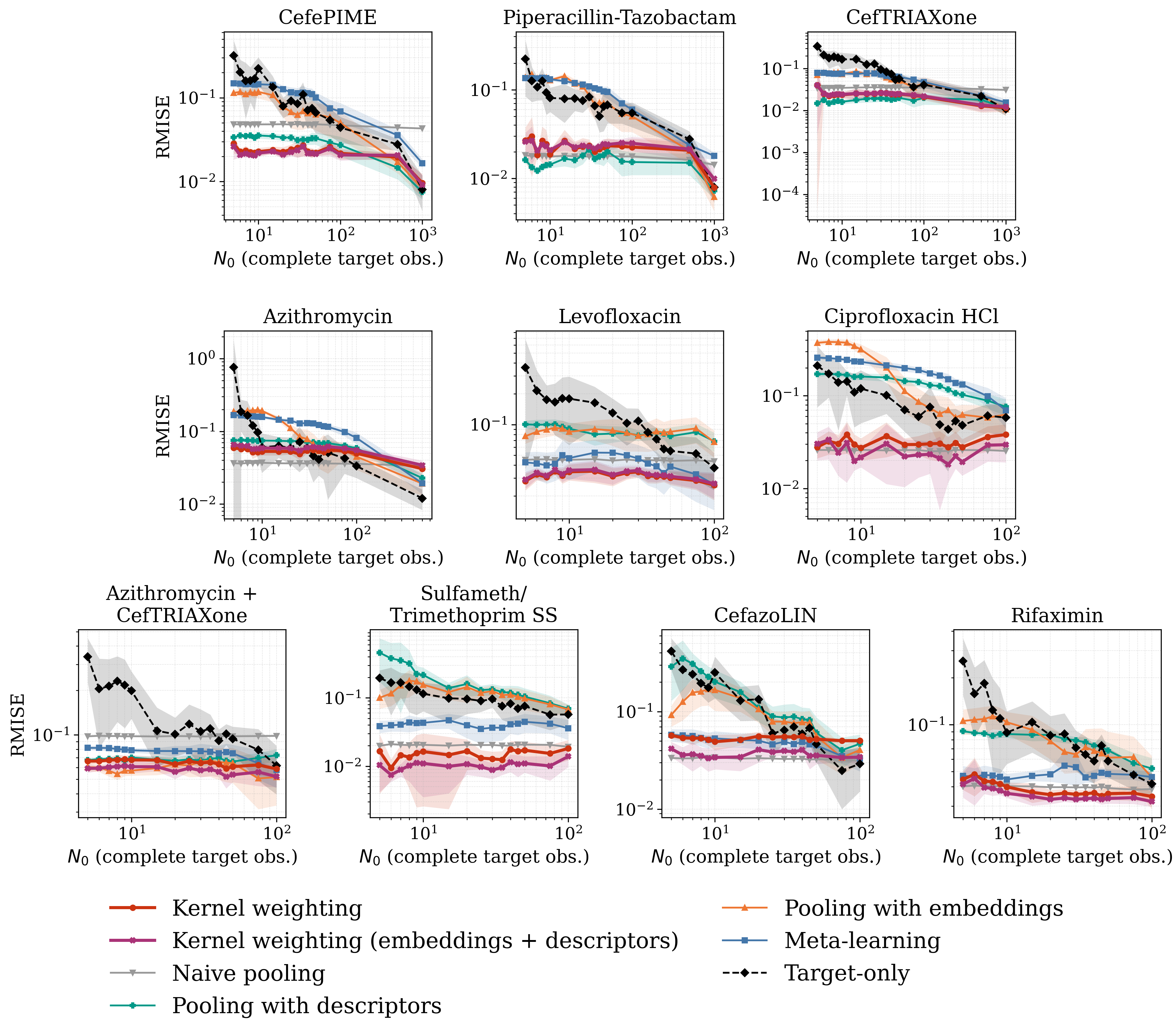}
    \caption{RMISE relative to the full-data reference versus the number of complete target observations $N_0$, for each target antibiotic regimen in MIMIC-Sepsis, using ClinicalBERT embeddings. A PCA dimension of 25 is applied to all embeddings; kernel weighting uses the learned low-rank distance. Lines show means and shaded bands $95\%$ confidence intervals over $10$ random draws of the $N_0$ target observations.}
    \label{fig:best-config}
\end{figure}

Figure \ref{fig:best-config} compares the kernel weighting estimator to the baseline methods. Kernel weighting uses the learned low-rank distance with embeddings reduced to $25$ principal components, a configuration fixed in advance for all targets. Sensitivity to these choices is reported in Appendix \ref{suppsec:sensitivity}.

As Figure \ref{fig:best-config} illustrates, kernel weighting does not uniformly dominate across target tasks. Its advantage is related to how well Assumption A3 holds, especially at the source tasks that receive the largest weights. Let $\overline D_{0s}$ be the discrepancy between the estimated outcome model of source task $s$ and the target's full-data reference model, $\delta_{0s} = \lVert A(e_0 - e_s)\rVert_2$ the learned distance between the target and source task $s$ (fourth panel of Figure~\ref{fig:learned_metric_plot}), and $L_{95}$ the 95th percentile of $\overline D_{ss'}/\delta_{ss'}$ over pairs of source tasks, i.e., the slope of the empirical A3 envelope in the second panel of Figure~\ref{fig:learned_metric_plot}. We compute
\begin{equation*}
r_0 = \frac{1}{L_{95}} \cdot \frac{1}{3}\sum_{s \in \mathcal{N}_3(0)} \frac{\overline D_{0s}}{\delta_{0s}},
\end{equation*}
where $\mathcal{N}_3(0)$ is the set of the three source tasks nearest to the target in the learned distance. Values $r_0 < 1$ indicate that, at the nearest source tasks, outcome model discrepancy is small relative to the learned distance compared with what is typical among pairs of source tasks, so that A3 holds at these source tasks with the constant estimated from the source tasks alone. 

Table~\ref{tab:a3-near-mimic} reports the RMISE of each method at $N_0 = 10$ together with $r_0$ for each target task. For comparison, it also reports $\rho$, the Spearman correlation between learned distance and outcome model discrepancy from the target to all source tasks, as in the fourth panel of Figure~\ref{fig:learned_metric_plot}. The five targets for which kernel weighting with embeddings and descriptors is significantly more accurate than naive pooling at nearly every $N_0 \le 100$ have $r_0 = 0.56$--$0.72$, whereas the three for which it is significantly less accurate at some $N_0 \le 100$ have $r_0 = 0.76$--$0.85$. Broadly, these results suggest that kernel weighting performs best when its nearest source tasks lie further below the empirical A3 envelope, consistent with Proposition~\ref{prop:fs_finite_sample}.

\begin{table}[!ht]
\centering
\caption{MIMIC-Sepsis: RMISE $\times 10^{3}$ at $N_0 = 10$, mean over the ten target subsampling seeds (standard error) per target and ordered by increasing $r_0$. Bold: lowest RMISE among the four methods. $\rho$: Spearman's rank correlation between learned distance and outcome model discrepancy from the target to all source tasks. $r_0$:  A3 ratio over the three nearest sources (see above).}
\label{tab:a3-near-mimic}
\small
\setlength{\tabcolsep}{4pt}
\begin{tabular}{lcccccc}
\toprule
Target & \makecell{Naive\\pooling} & \makecell{Meta-\\learning} & \makecell{Kernel\\weighting} & \makecell{Kernel weighting\\(emb.\ + desc.)}  & $\rho$ & $r_0$ \\
\midrule
Azithromycin + Ceftriaxone & 97.9 (0.1) & 78.5 (1.4) & 67.7 (2.6) & \textbf{60.9} (3.0)  & 0.89 & 0.56 \\
Levofloxacin & 45.1 (0.1) & 46.9 (9.3) & \textbf{34.5} (3.1) & 35.7 (3.2) & 0.73 & 0.57 \\
Ciprofloxacin & 26.1 ($<$0.1) & 232.7 (7.9) & 27.4 (3.8) & \textbf{21.7} (2.4)  & 0.46 & 0.60 \\
Cefepime & 48.1 (0.1) & 144.8 (7.9) & 22.7 (1.3) & \textbf{21.9} (0.9)  & 0.45 & 0.64 \\
Sulfamethoxazole/Trimethoprim & 20.5 (0.1) & 43.1 (4.2) & 16.3 (7.0) & \textbf{11.0} (3.8)  & 0.47 & 0.69 \\
Ceftriaxone & 34.8 (0.1) & 77.2 (4.3) & \textbf{23.7} (2.0) & 24.3 (1.7)  & 0.80 & 0.72 \\
Cefazolin & 33.9 (0.1) & 53.1 (5.0) & 49.1 (4.6) & \textbf{33.9} (4.2) & 0.66 & 0.76 \\
Piperacillin-Tazobactam & \textbf{17.6} (0.1) & 131.6 (2.6) & 18.7 (1.0) & 20.9 (0.6) & 0.79 & 0.80 \\
Azithromycin & \textbf{37.0} ($<$0.1) & 157.0 (3.7) & 53.0 (3.2) & 58.9 (3.3)  & 0.34 & 0.85 \\
Rifaximin & 40.4 (0.2) & 44.5 (2.0) & 39.9 (1.4) & \textbf{36.2} (1.2) & 0.69 & 1.36 \\
\bottomrule
\end{tabular}
\end{table}

\section{Air pollution experiment}
\label{suppsec:airpoll}
\subsection{Data}
The air pollution and mortality dataset links PM$_{2.5}$ estimates with mortality records from the Centers for Medicare and Medicaid Services beneficiary denominator files, which cover more than 96\% of U.S. adults aged 65 years or older \citep{di2017air}. We extract the number of Medicare beneficiaries and deaths for each zip code tabulation area (ZCTA) and year from 2001 through 2017. We obtained annually averaged estimates of PM$_{2.5}$ concentrations for each ZCTA from 2000 to 2016 by aggregating daily estimates from a 1\,km $\times$ 1\,km grid. The daily estimates were generated using well-validated prediction models that integrate satellite measurements, chemical transport model outputs, land-use and meteorological variables, and observations from the EPA Air Quality System \citep{di2016assessing,di2019ensemble}. We then linked PM$_{2.5}$ exposure in each ZCTA and year to mortality in the subsequent year.

We retain ZCTA-years in the contiguous United States with more than $50$ Medicare beneficiaries and with PM$_{2.5}$ exposure between the 5th and 95th percentiles of the overall exposure distribution. The latter restriction reduces practical positivity violations. We additionally exclude ZCTA-years with an annual all-cause mortality rate of 0.1 or higher to ensure stability in estimation. The resulting analytic sample includes 435,816 ZCTA-years. Our goal is to estimate the ERF %
between annual mean PM$_{2.5}$ exposure in year $t$ and the all-cause mortality rate in year $t+1$, adjusting for confounders measured in the exposure year $t$. This one-year lagged exposure–outcome specification is consistent with prior nationwide air pollution studies that link annual exposure estimates to health outcomes in the subsequent year \citep{crouse2016new, ma2022long, spoto2026long}.

\paragraph{Continuous treatments $(Z).$}

We initially consider 48 treatment types (tasks), corresponding to the 48 states in the contiguous United States. Within each task, $Z$ is the average PM$_{2.5}$ concentration, measured in $\mu\mathrm{g}/\mathrm{m}^3$ at the ZCTA-year level. The treatment type represents the chemical mixture of PM$_{2.5}$ characteristic of that state. This formulation reflects evidence that the health effects of PM$_{2.5}$ may vary with its sources and chemical composition \citep{franklin2008role,wang2017long,sangkham2026pm2}. Table \ref{tab:pm-state-tasks} summarizes the five largest treatment types.

\begin{landscape}
    
\begin{table}[!htbp]
\centering
\renewcommand{\arraystretch}{1.2}
\caption{Treatment types with the five highest sample sizes considered in the air pollution and mortality dataset. Lighter values indicate higher values of AOD and darker values indicate lower values.}
\label{tab:pm-state-tasks}
\footnotesize

\begin{tabularx}{\linewidth}{
  @{}
  >{\centering\arraybackslash}p{0.15\linewidth}
  >{\centering\arraybackslash}p{0.15\linewidth}
  >{\RaggedRight\arraybackslash}X
  @{}
}
\toprule
Treatment type
& Number of ZCTA-years
& \mbox{Image attributes: AOD (overall, winter, spring, summer, fall)}
\\
\midrule

PM$_{2.5}$ in TX
& 28,752
& 
\begin{minipage}[t]{\linewidth}
\vspace{0pt}
\centering
\includegraphics[width=.19\linewidth]{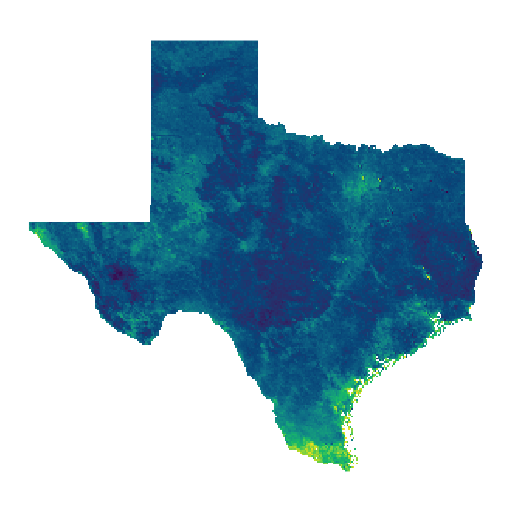}%
\includegraphics[width=.19\linewidth]{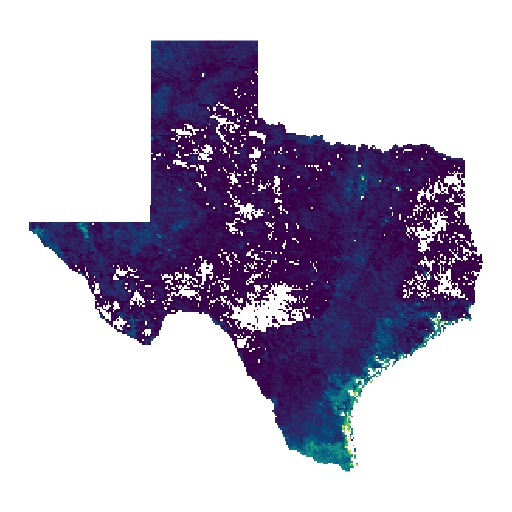}%
\includegraphics[width=.19\linewidth]{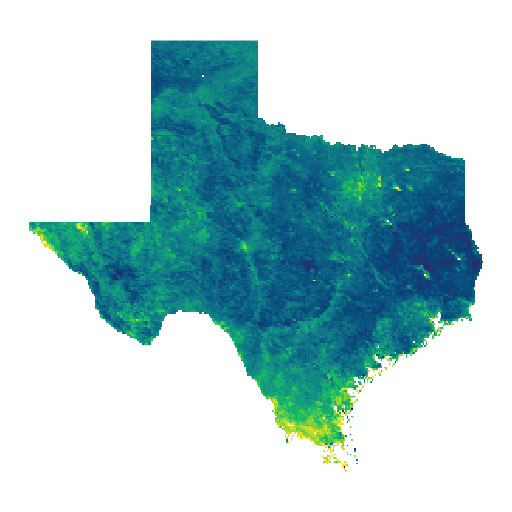}%
\includegraphics[width=.19\linewidth]{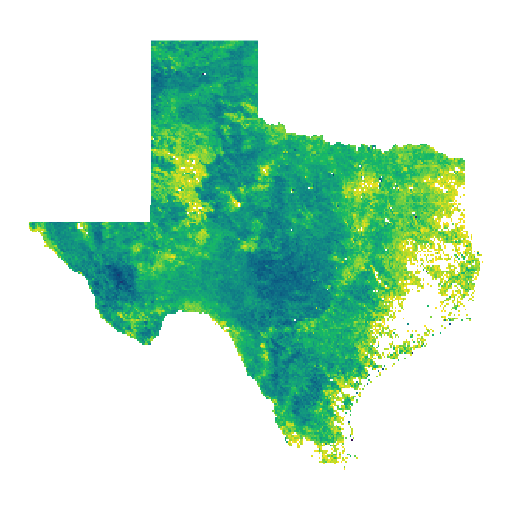}%
\includegraphics[width=.19\linewidth]{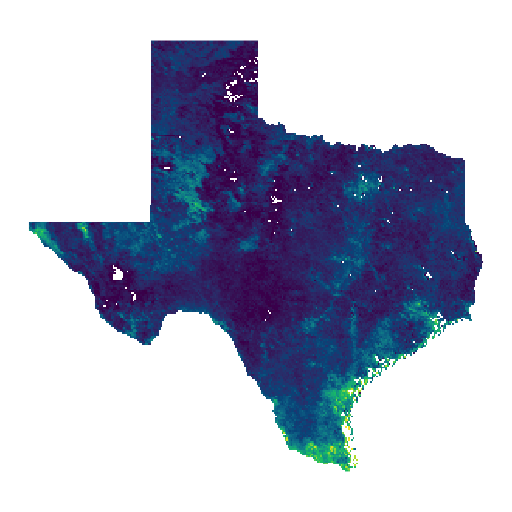}%
\end{minipage}
\\
PM$_{2.5}$ in NY
& 26,413
& 
\begin{minipage}[t]{\linewidth}
\vspace{0pt}
\centering
  \includegraphics[
    width=0.19\linewidth
  ]{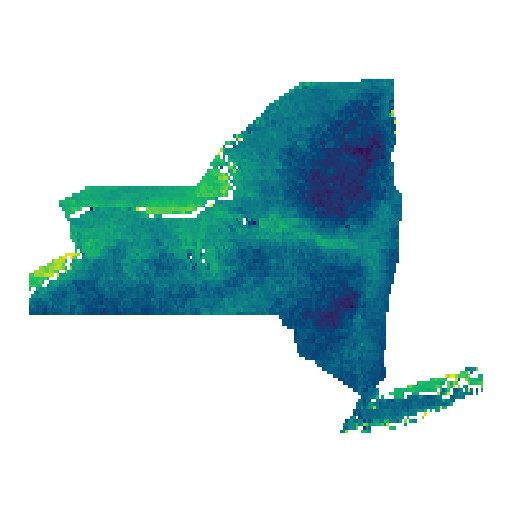}%
   \includegraphics[
    width=0.19\linewidth
  ]{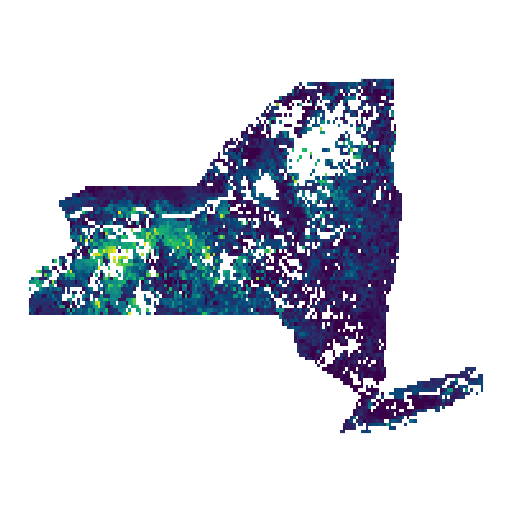}
   \includegraphics[
    width=0.19\linewidth
  ]{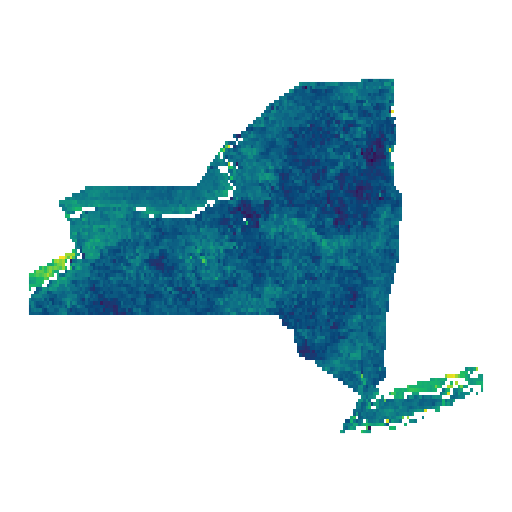}
   \includegraphics[
    width=0.19\linewidth
  ]{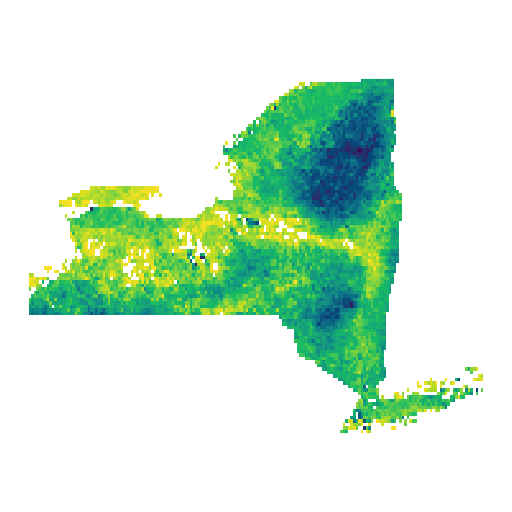}
   \includegraphics[
    width=0.19\linewidth
  ]{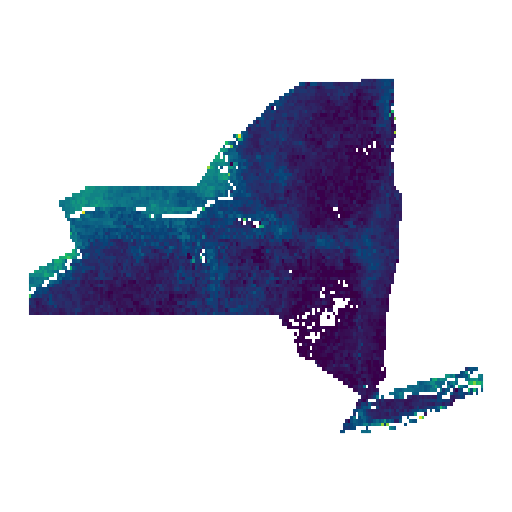}
  \end{minipage}\\
PM$_{2.5}$ in PA
& 22,982
& 
\begin{minipage}[t]{\linewidth}
\vspace{0pt}
\centering
  \includegraphics[
    width=0.19\linewidth
  ]{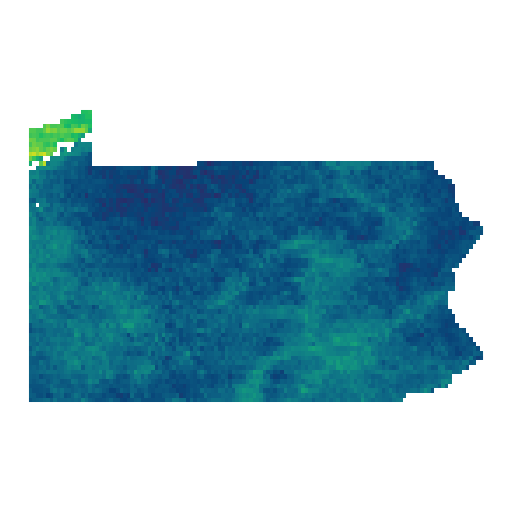}%
   \includegraphics[
    width=0.19\linewidth
  ]{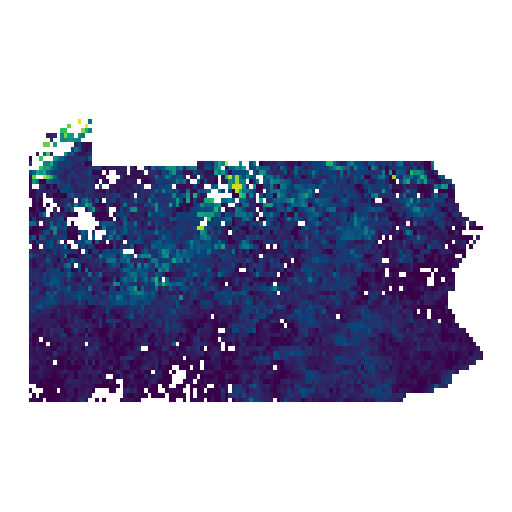}
   \includegraphics[
    width=0.19\linewidth
  ]{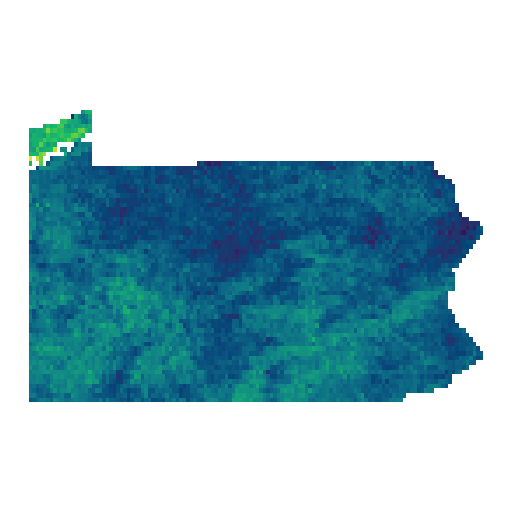}
   \includegraphics[
    width=0.19\linewidth
  ]{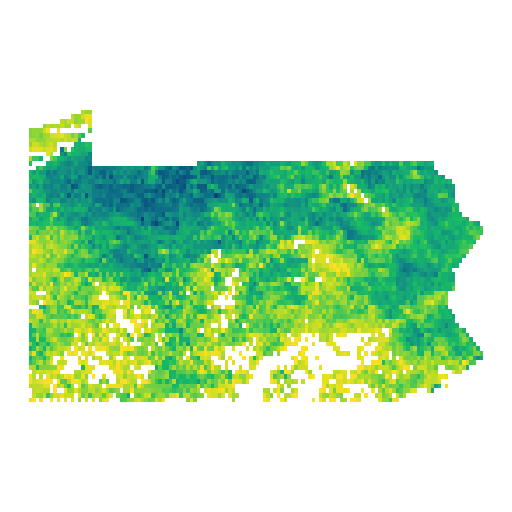}
   \includegraphics[
    width=0.19\linewidth
  ]{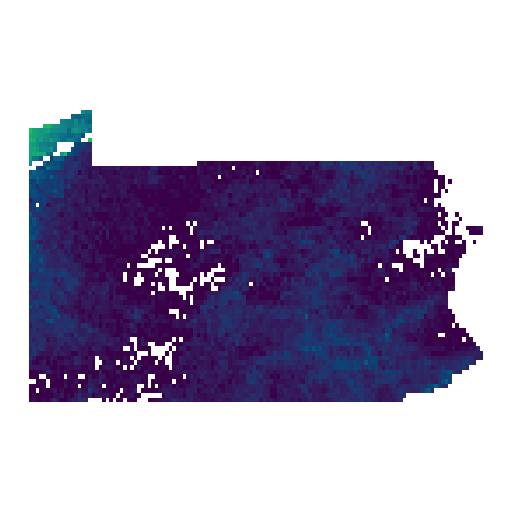}
  \end{minipage}
\\
PM$_{2.5}$ in CA
& 20,384
& 
\begin{minipage}[t]{\linewidth}
\vspace{0pt}
\centering
  \includegraphics[
    width=0.19\linewidth
  ]{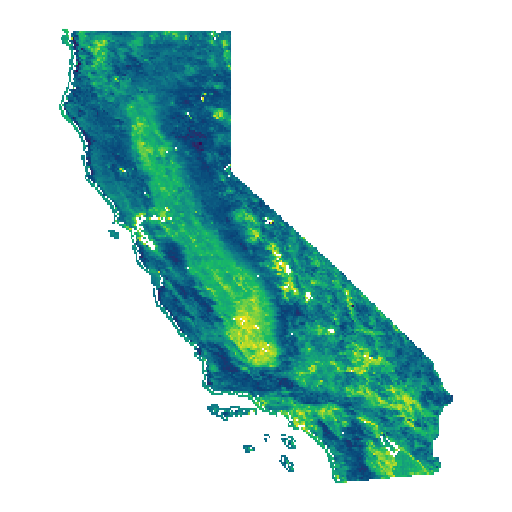}%
   \includegraphics[
    width=0.19\linewidth
  ]{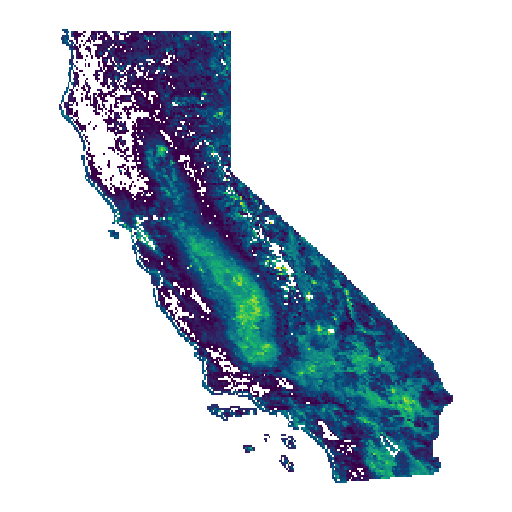}
   \includegraphics[
    width=0.19\linewidth
  ]{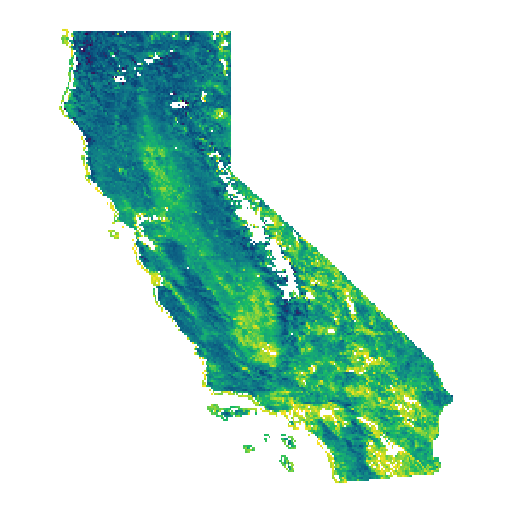}
   \includegraphics[
    width=0.19\linewidth
  ]{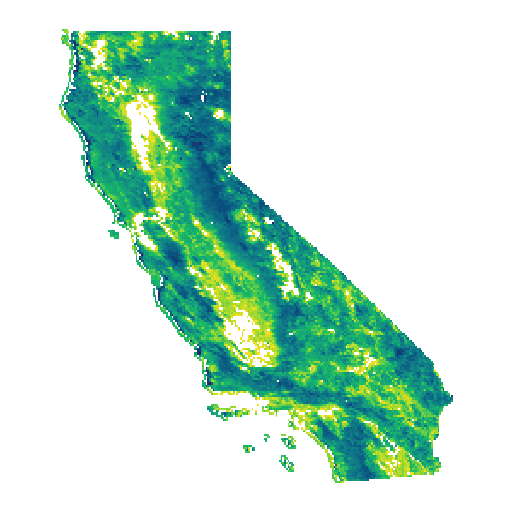}
   \includegraphics[
    width=0.19\linewidth
  ]{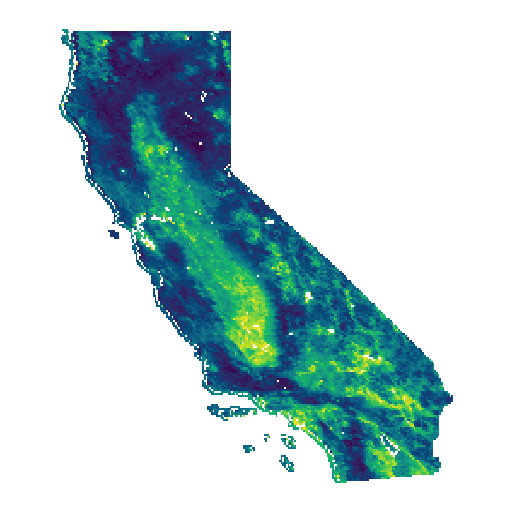}
  \end{minipage}\\
PM$_{2.5}$ in IL
& 19,385 
& 
\begin{minipage}[t]{\linewidth}
\vspace{0pt}
\centering
  \includegraphics[
    width=0.19\linewidth
  ]{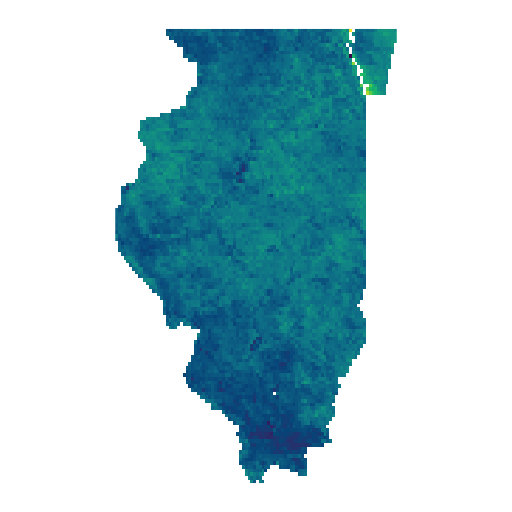}%
   \includegraphics[
    width=0.19\linewidth
  ]{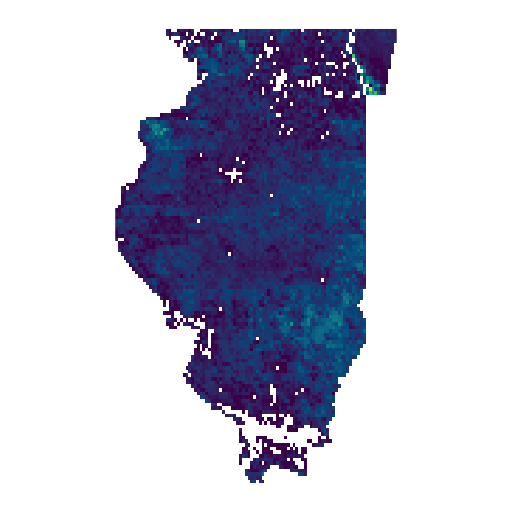}
   \includegraphics[
    width=0.19\linewidth
  ]{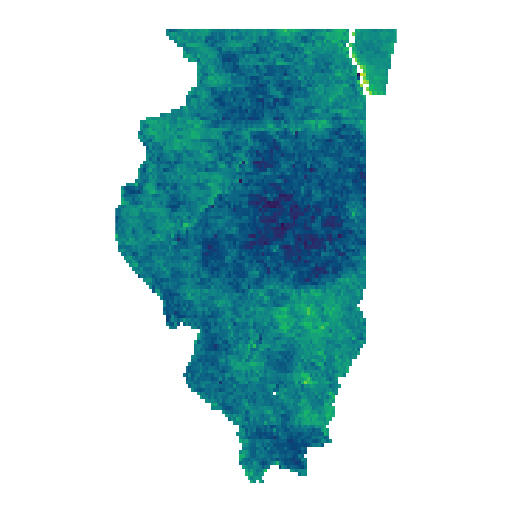}
   \includegraphics[
    width=0.19\linewidth
  ]{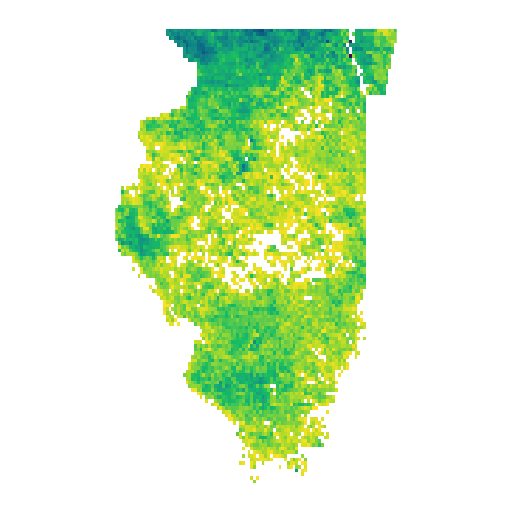}
   \includegraphics[
    width=0.19\linewidth
  ]{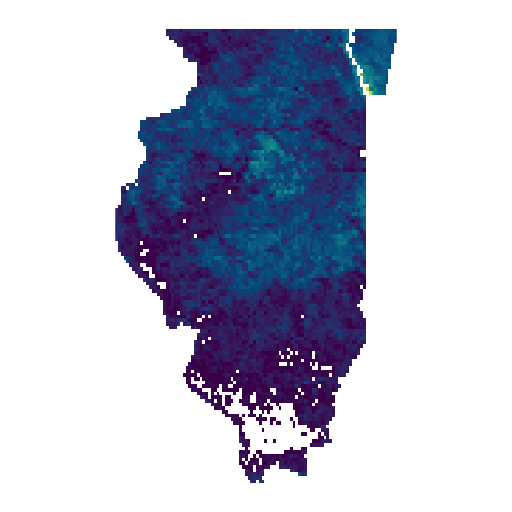}
  \end{minipage}
\\
\bottomrule
\end{tabularx}
\end{table}
\end{landscape}

\paragraph{Treatment attributes $a_s$.} 
For each treatment type (state), we construct %
five images $a_{s,1}, \ldots, a_{s,5}$ of MODIS MAIAC aerosol optical depth\footnote{Aerosol optical depth is a unitless measure of how much sunlight is blocked by particles in the atmosphere through scattering or absorption.} (AOD), averaged over 2001--2016 into overall and seasonal composites for winter, spring, summer, fall. We compute these composites as pixel-wise averages of MODIS MAIAC MCD19A2 observations from 2001--2016 obtained through Google Earth Engine \citep{lyapustin2018modis, gorelick2017google}, using granules dated on the 5th, 15th, and 25th of each month. Before averaging, we masked pixels that failed the clear-sky or best-quality criteria and multiplied \texttt{Optical\_Depth\_055} by its scale factor of 0.001. The seasonal composites use December-February, March-May, June-August, and September-November, respectively. %
The five composites for each state share a state-specific color scale, so the resulting embeddings capture relative seasonal and spatial variation in aerosol optical depth. Treatment attributes for the five largest states are provided in Table \ref{tab:pm-state-tasks}.

\begin{figure}[!ht]
\centering

\includegraphics[width=0.65\linewidth]{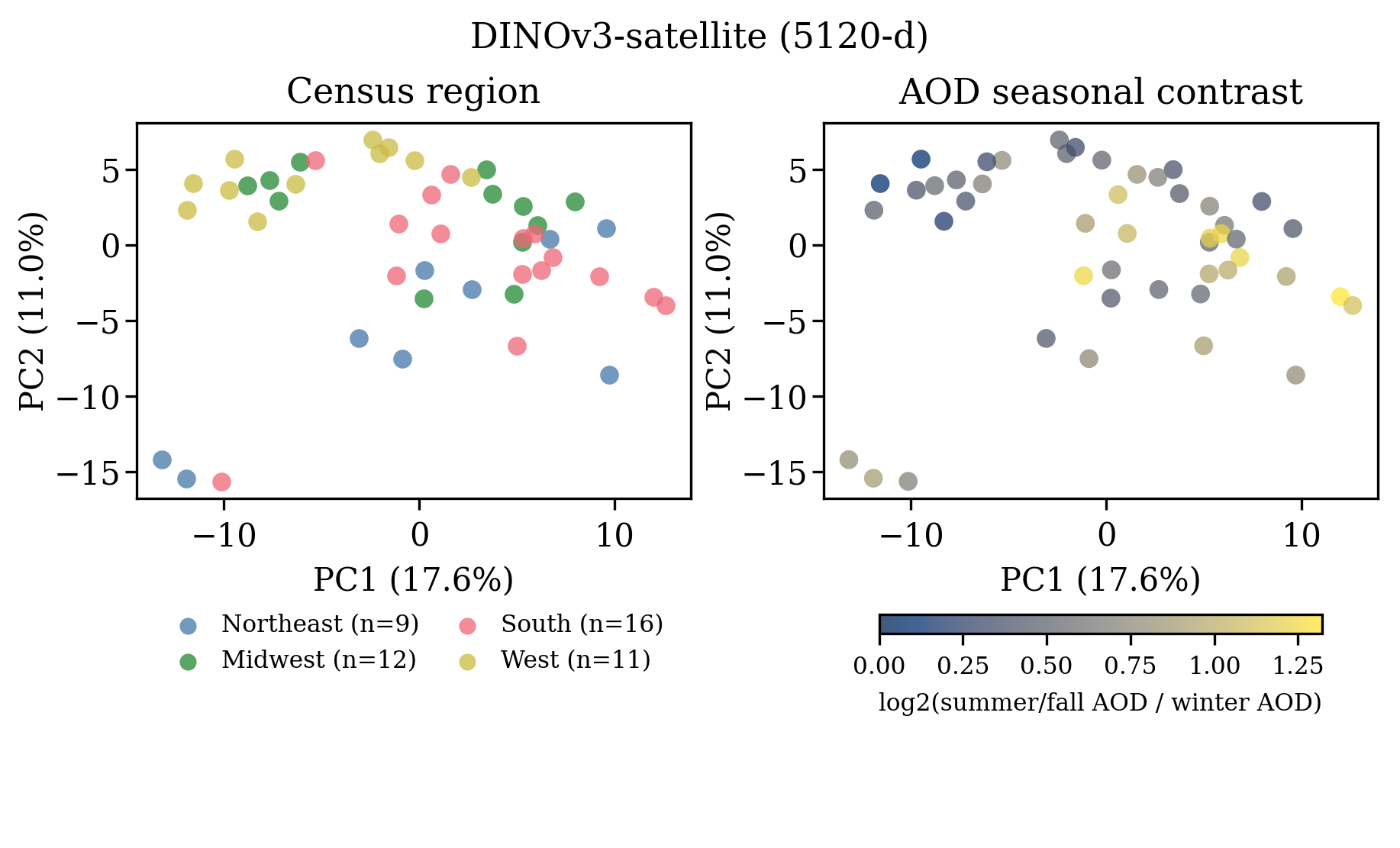}

\vspace{0.5em}

\includegraphics[width=0.65\linewidth]{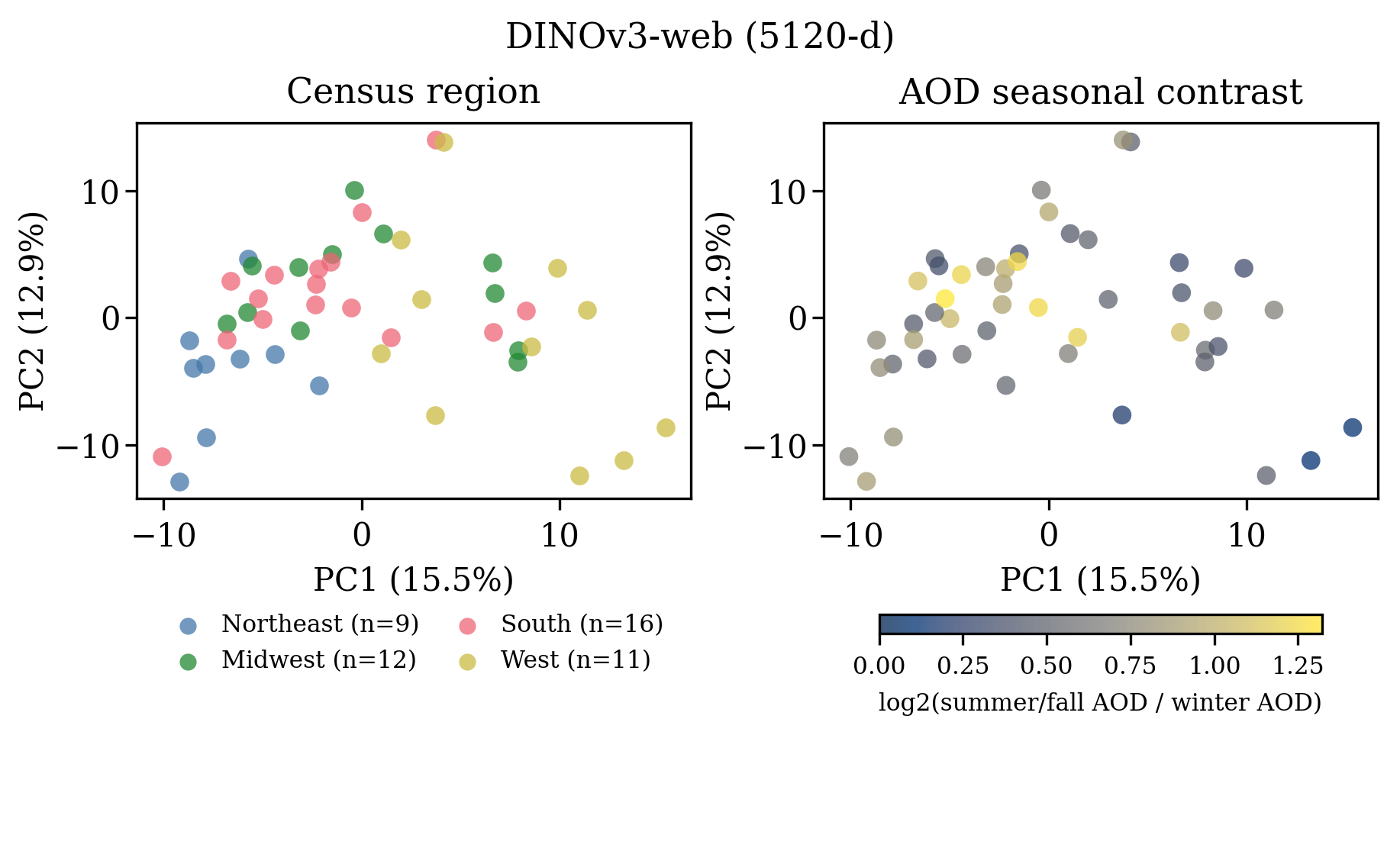}

\caption{State-specific PM$_{2.5}$ mixtures cluster in embedding space according to their image attributes. The top panel shows the first two principal components of the DINOv3-satellite embeddings, and the bottom panel shows the first two principal components of the DINOv3-web embeddings. In each panel, points are colored by Census region on the left and by the seasonal contrast in AOD on the right, defined as $\log_2$ of the ratio of mean summer and fall AOD to mean winter AOD.}
\label{fig:embedding-pcs-airpoll}

\end{figure}

\paragraph{Embeddings $e_s = \varphi(a_s)$.}
Each of the five images $a_{s,1}, \ldots, a_{s,5}$ of AOD is embedded with a vision foundation model \cite{simeoni2025dinov3}, giving
$e_{s,k} := \varphi^{\star}(a_{s,k}) \in \mathbb{R}^{1024}$ for $k \in \{1, \ldots, 5\}$. %
Specifically, we use the DINO-V3-satellite vision transformer model (Hugging Face ID: {\def\UrlBreaks{\do\/\do-}\path{facebook/dinov3-vitl16-pretrain-sat493m}}), a distilled version of the full 7B DINO-V3 satellite model \cite{simeoni2025dinov3}. %
We then concatenate the image embeddings into a single vector. The final concatenated embedding is
\[
  e_s = \bigl(e_{s,1}^{\top},\, e_{s,2}^{\top},\, \ldots,\, e_{s,5}^{\top}\bigr)^{\top}
  \in \mathbb{R}^{5120},
\]
defined for the $48$ contiguous states. %
Figure~\ref{fig:embedding-pcs-airpoll} shows the first two principal components of $\{e_s\}$ for the DINOv3-satellite and the DINOv3-web embeddings, colored by Census region and by the seasonal contrast in each state's AOD.

\paragraph{Outcomes $(Y).$} 
The outcome of interest is the annual all-cause mortality rate among Medicare beneficiaries aged 65 years or older in the year following exposure.

\paragraph{Confounders $(X).$} The confounders $X$ include ZCTA-year-level population density, median age, racial and ethnic composition, educational attainment, poverty, housing tenure, median home value, and median household income, together with annual averages of daily maximum temperature and daily maximum relative humidity from gridMET \citep{abatzoglou2013development}, the calendar year of exposure, and the ZCTA's all-cause mortality rate in the year before exposure. We selected these variables to capture demographic composition, socioeconomic conditions, and meteorological characteristics that may be associated with both PM$_{2.5}$ concentrations and subsequent mortality \citep{di2017air}. Population density, the racial and ethnic composition variables, median home value, and median household income are transformed as $\log(1+x)$, and all covariates are standardized before estimation to remove skew and encourage stability.

\subsection{Task-specific causal assumptions} 
We briefly discuss consistency, positivity, and conditional ignorability in the context of the air pollution and mortality analysis. While these assumptions are nontrivial, a substantial body of work has discussed them %
in air pollution and health research \citep{national_academies_of_sciences_advancing_2022}. %

Consistency, or the stable unit treatment value assumption (SUTVA), requires that PM$_{2.5}$ exposure in a selected state correspond to a well-defined treatment. We define PM$_{2.5}$ concentration as a state-specific treatment variable to account for geographic differences in pollutant composition. However, ZCTAs within the same state that have the same average PM$_{2.5}$ concentration may nevertheless differ in pollutant composition and in the within-ZCTA distribution. Consequently, the treatment should be interpreted as a ZCTA-level average exposure rather than as a uniform intervention applying to every individual within the ZCTA.

\begin{figure}[!ht]
\centering
\includegraphics[width=0.9\linewidth]{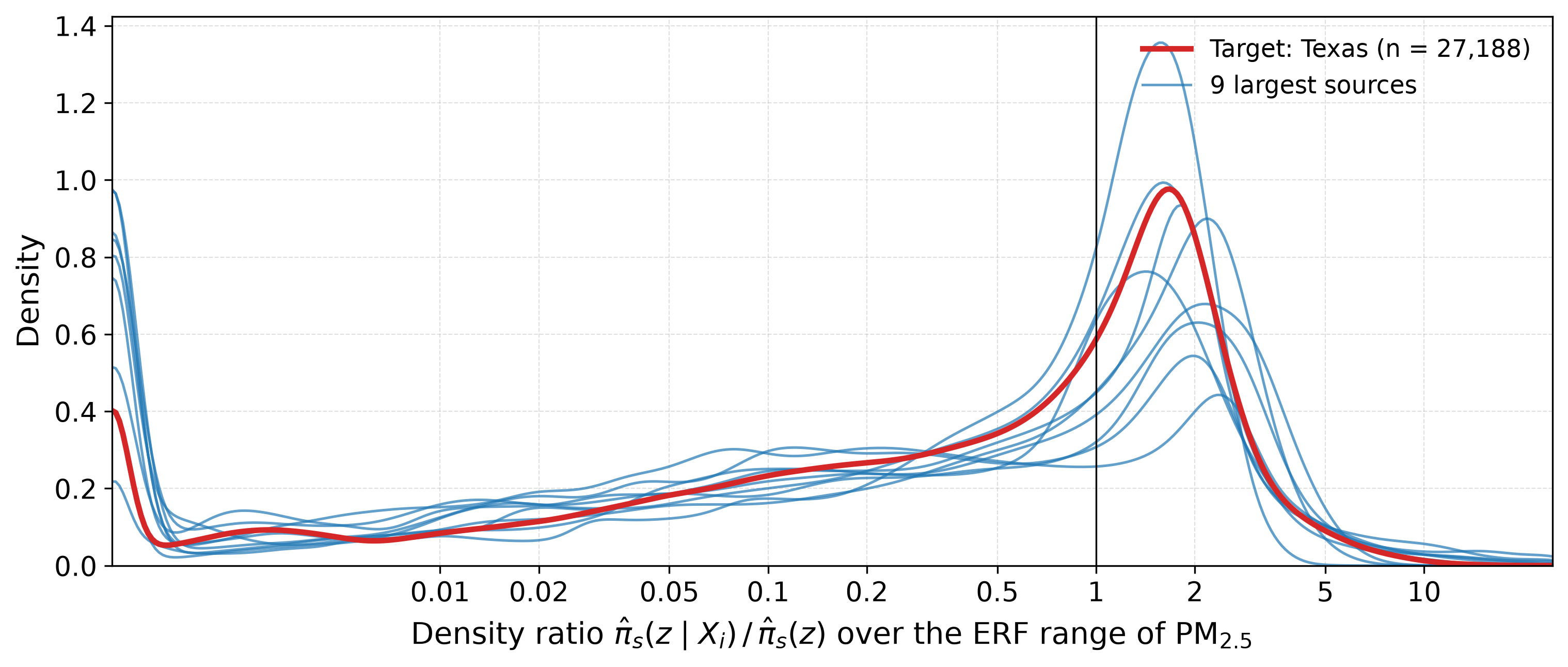}
\caption{Positivity diagnostic in the air pollution experiment. Distributions of the estimated generalized propensity score ratio $\hat f(z\mid x_i,s)/\hat f(z\mid s)$ for the ten largest states, over each state's ZCTA-years and the exposure values $z\in\mathcal Z$ (6--12 $\mu$g/m$^3$).}
\label{fig:gps-airpoll}
\end{figure}

Positivity requires that the conditional density of PM$_{2.5}$ is positive for the exposure values under consideration within each task (state). To address possible positivity violations and limit extrapolation, we restrict estimation to %
PM$_{2.5}$ values of 6--12 $\mu$g/m$^3$, which corresponds to a well-supported region of the air pollution distribution. Figure~\ref{fig:gps-airpoll} shows the corresponding distribution of generalized propensity score ratios for the ten largest states. Even within 6--12 $\mu$g/m$^3$, a substantial fraction of ratios fall below $0.1$, so estimates in these regions rely more heavily on outcome model extrapolation. This suggests that while restricting the exposure distribution to 6--12 $\mu$g/m$^3$ makes the positivity assumption more plausible, it does not entirely eliminate positivity concerns; some PM$_{2.5}$ exposure values may remain uncommon for certain baseline covariate profiles. For example, ZCTAs with low population density and limited industrial activity may rarely experience high PM$_{2.5}$ exposure levels, whereas densely populated urban ZCTAs may rarely experience very low levels \citep{kilpatrick2024geographic}.

Conditional ignorability requires that, within each task (state), PM$_{2.5}$ is as good as randomly assigned after adjustment for the measured baseline covariates $X$. In this experiment, $X$ comprises ZCTA-level demographic and socioeconomic characteristics (population density, age, race and ethnicity, educational attainment, poverty, home value, household income, and housing tenure), annual meteorology (maximum temperature and relative humidity), the calendar year, and the ZCTA's mortality rate in the year before exposure. These covariates capture important geographic and socioeconomic determinants of exposure and mortality. Large U.S. cohort studies have reported that the PM$_{2.5}$--mortality association persists even after adjusting for individual risk factors, co-pollutants, and spatial structure \citep{di2017air}. Nevertheless, individual-level factors such as health behaviors, pre-existing conditions, occupational exposures, healthcare access, and residential mobility may remain unmeasured. Therefore, conditional ignorability remains a substantive assumption that cannot be verified from the observed data alone. Separately, the finite-sample bound in Proposition~\ref{prop:fs_finite_sample} assumes independence across units. In this application, observations may be correlated across years within the same ZCTA and across nearby ZCTAs.

For these reasons, the air pollution and mortality analysis should be interpreted as a methodological illustration of the proposed method rather than as definitive evidence of the causal effect of PM$_{2.5}$ on all-cause mortality, as in the MIMIC-Sepsis experiment. As stated in Section \ref{suppsec:mimic}, when the task-specific causal assumptions hold, the adjusted response curves may be interpreted as causal ERFs. When these assumptions are violated, the estimated curves are more appropriately interpreted as covariate-adjusted response curves summarizing within-state associations between average PM$_{2.5}$ exposure and mortality among Medicare beneficiaries.

\section{Results: Air pollution}
\label{suppsec:airpoll-results}
We evaluate all estimators via RMISE relative to the full-data reference fit on all available target task observations. Performance is studied across several labeled target sample sizes, $N_0 \in \{5, 10, 20, 50, 100, 500, 1000\}$. Because each fit uses all ZCTA-years of the 47 source states and is computationally intensive, we evaluate fewer target sample sizes than in the MIMIC-Sepsis experiment.

\begin{figure}[!ht]
    \centering
    \includegraphics[width = 0.9\linewidth]{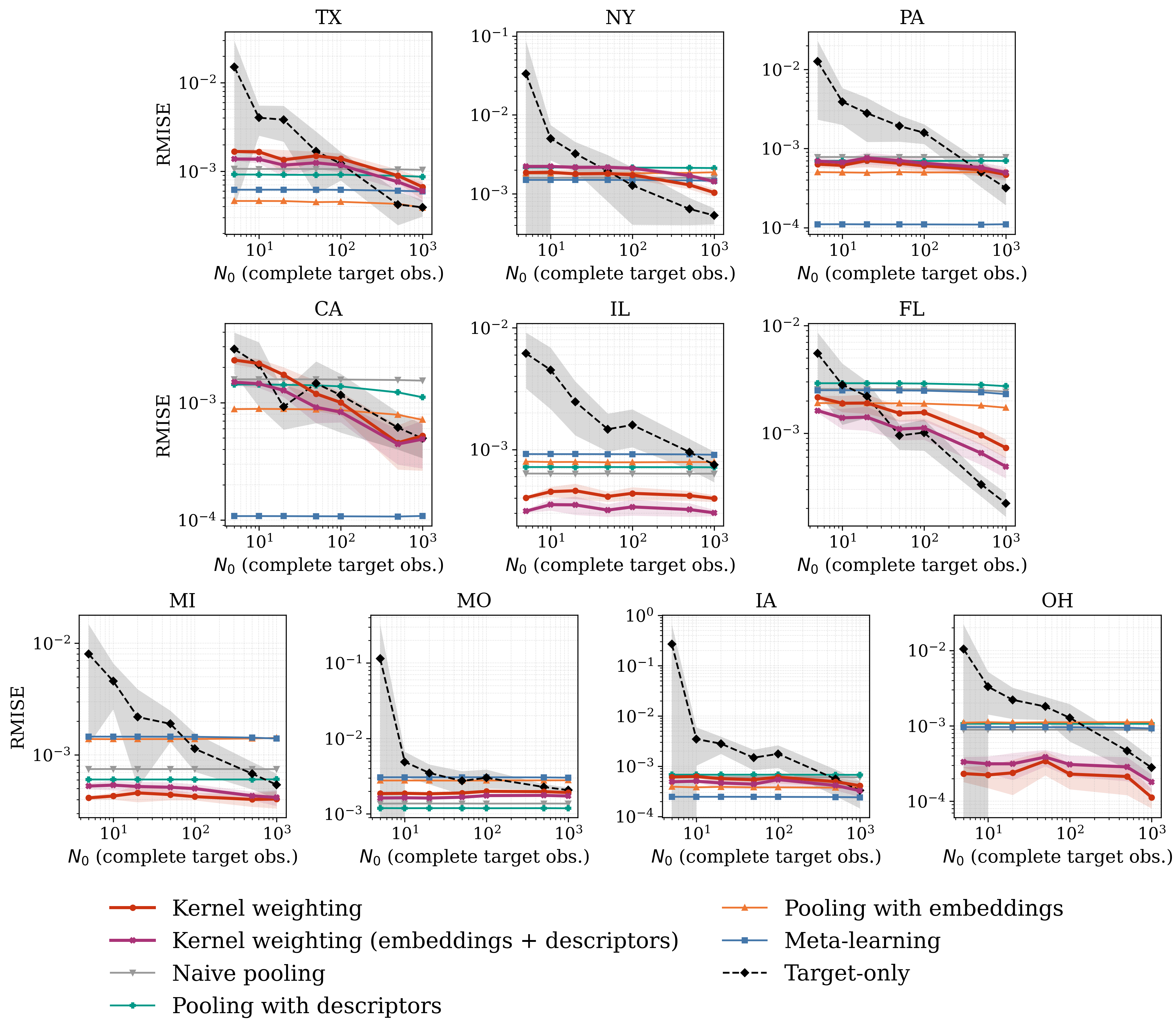}
    \caption{RMISE relative to the full-data reference versus the number of complete target observations $N_0$, for each target state in the air pollution experiment, using DINOv3-satellite embeddings. A PCA dimension of 25 is applied to all embeddings; kernel weighting uses the learned low-rank distance. Lines show means and shaded bands $95\%$ confidence intervals over $10$ random draws of the $N_0$ target observations.}
    \label{fig:headline-airpoll}
\end{figure}

Figure \ref{fig:headline-airpoll} compares the kernel weighting estimator to the baseline methods. Kernel weighting uses the learned low-rank distance with embeddings reduced to $25$ principal components, a configuration fixed in advance for all targets. Sensitivity to these choices is reported in Appendix \ref{suppsec:sensitivity}.

As Figure \ref{fig:headline-airpoll} illustrates, kernel weighting does not uniformly dominate across target tasks. Its advantage is again related to how well Assumption A3 holds, especially at the source tasks that receive the largest weights. Table~\ref{tab:a3-near-airpoll} reports the RMISE of each method at $N_0 = 10$ together with $r_0$ for each target task (see Appendix \ref{suppsec:mimic-results}). For comparison, it also reports $\rho$, the Spearman correlation between learned distance and outcome model discrepancy from the target to all source tasks, as in the fourth panel of Figure~\ref{fig:learned_metric_plot}. The five states for which kernel weighting with embeddings and descriptors is significantly more accurate than meta-learning at every $N_0 \le 100$ have $r_0 = 0.42$--$1.04$ (mean $0.77$), whereas the five for which it is significantly less accurate at every $N_0 \le 100$ have $r_0 = 0.79$--$1.31$ (mean $1.00$). These results again suggest, more weakly than in MIMIC-Sepsis, that kernel weighting performs best when its nearest source tasks lie further below the empirical A3 envelope, consistent with Proposition~\ref{prop:fs_finite_sample}. 

\begin{table}[!ht]
\centering
\caption{Air pollution: RMISE $\times 10^{3}$ at $N_0 = 10$, mean over the ten target subsampling seeds (standard error) per target state and ordered by increasing $r_0$. Bold: lowest RMISE among the four methods. $\rho$: Spearman's rank correlation between learned distance and outcome model discrepancy from the target to all source tasks. $r_0$: A3 ratio over the three nearest sources (see Appendix \ref{suppsec:mimic-results}).}
\label{tab:a3-near-airpoll}
\small
\setlength{\tabcolsep}{4pt}
\begin{tabular}{lcccccc}
\toprule
Target & \makecell{Naive\\pooling} & \makecell{Meta-\\learning} & \makecell{Kernel\\weighting} & \makecell{Kernel weighting\\(emb.\ + desc.)} & $\rho$ & $r_0$ \\
\midrule
Ohio & 0.89 ($<$0.01) & 0.96 ($<$0.01) & \textbf{0.22} (0.04) & 0.31 (0.04) & 0.53 & 0.42 \\
Illinois & 0.63 ($<$0.01) & 0.92 ($<$0.01) & 0.45 (0.02) & \textbf{0.35} (0.02) & 0.56 & 0.58 \\
California & 1.58 ($<$0.01) & \textbf{0.11} ($<$0.01) & 2.16 (0.10) & 1.45 (0.06) & 0.45 & 0.79 \\
Pennsylvania & 0.78 ($<$0.01) & \textbf{0.11} ($<$0.01) & 0.61 (0.03) & 0.67 (0.03) & 0.62 & 0.84 \\
Missouri & \textbf{1.37} ($<$0.01) & 3.06 ($<$0.01) & 1.87 (0.04) & 1.64 (0.03) & 0.39 & 0.87 \\
Michigan & 0.75 ($<$0.01) & 1.46 ($<$0.01) & \textbf{0.43} (0.02) & 0.54 (0.03) & 0.46 & 0.94 \\
Iowa & 0.61 ($<$0.01) & \textbf{0.25} ($<$0.01) & 0.62 (0.01) & 0.50 (0.01) & 0.56 & 0.99 \\
Florida & 2.57 ($<$0.01) & 2.51 ($<$0.01) & 1.90 (0.17) & \textbf{1.39} (0.15) & 0.20 & 1.04 \\
Texas & 1.06 ($<$0.01) & \textbf{0.62} ($<$0.01) & 1.66 (0.07) & 1.37 (0.07) & 0.53 & 1.07 \\
New York & 1.60 ($<$0.01) & \textbf{1.50} ($<$0.01) & 1.87 (0.07) & 2.23 (0.05) & $-0.02$ & 1.31 \\
\bottomrule
\end{tabular}
\end{table}

\newpage

\section{Sensitivity analyses}
\label{suppsec:sensitivity}
We assess the robustness of the proposed few-shot ERF estimator in the MIMIC-Sepsis and air pollution experiment by varying three aspects of the estimation pipeline, one at a time, for each of the ten target tasks: (i) the embedding model used to represent treatment attributes, (ii) the distance used to compare task embeddings, and (iii) the PCA dimension applied to embeddings before computing distances. %
Tables \ref{tab:sweep-design} and \ref{tab:sweep-design-pm} summarize the full set of configurations. Throughout this appendix, averages over $N_0 \leq 100$ are taken over $N_0 \in \{5, 10, 20, 50, 100\}$ in both experiments.
\begin{table}[!ht]
\centering
\caption{Sensitivity analyses in the MIMIC-Sepsis experiment. Starting from the main configuration (ClinicalBERT embeddings, PCA dimension 25, learned low-rank distance), we vary one factor at a time, giving $9$ configurations for each of the $10$ target tasks. Each configuration is evaluated at 18 target sample sizes, $N_0 \in \{5, 6, 7, \dots, 10, 15, 20, \dots, 50, 75, 100, 500, 1000\}$.}
\label{tab:sweep-design}
\setlength{\tabcolsep}{6pt}
\begin{tabular}{l p{10.3cm} c}
\toprule
Factor & Levels & $k$ \\
\midrule
Embedding model
  & ClinicalBERT (main), \mbox{OpenAI text-embedding-3-small}
  & 2 \\[4pt]
Embedding distance metric
  & $\ell_2$ (Euclidean), $\ell_1$ (Manhattan), $\ell_\infty$ (Chebyshev),
    learned weighted distance based on diagonal matrix,
    learned weighted distance based on low-rank matrix (main)
  & 5 \\[4pt]
Embedding PCA dimension
  & 5, 10, 20, 25 (main)
  & 4 \\[4pt]
\bottomrule
\end{tabular}
\end{table}

\begin{table}[!ht]
\centering
\caption{Sensitivity analyses in the air pollution experiment. Starting from the main configuration (DINOv3-satellite embeddings, PCA dimension 25, learned low-rank distance), we vary one factor at a time, giving $9$ configurations for each of the $10$ target tasks. Each configuration is evaluated at 7 target sample sizes, $N_0 \in \{5, 10, 20, 50, 100, 500, 1000\}$.}
\label{tab:sweep-design-pm}
\setlength{\tabcolsep}{6pt}
\begin{tabular}{p{4.55cm} p{8.85cm} c}
\toprule
Factor & Levels & $k$ \\
\midrule
Embedding model
  & DINOv3-satellite (main) \newline DINOv3-web
  & 2 \\[4pt]
Embedding distance metric
  & $\ell_2$ (Euclidean), $\ell_1$ (Manhattan), $\ell_\infty$ (Chebyshev),
    learned weighted distance based on diagonal matrix,
    learned weighted distance based on low-rank matrix (main)
  & 5 \\[4pt]
Embedding PCA dimension
  & 5, 10, 20, 25 (main)
  & 4 \\[4pt]
\bottomrule
\end{tabular}
\end{table}

\begin{figure}[!ht]
\centering
\textbf{\small MIMIC-Sepsis}\par\smallskip
\includegraphics[width=0.7\linewidth]{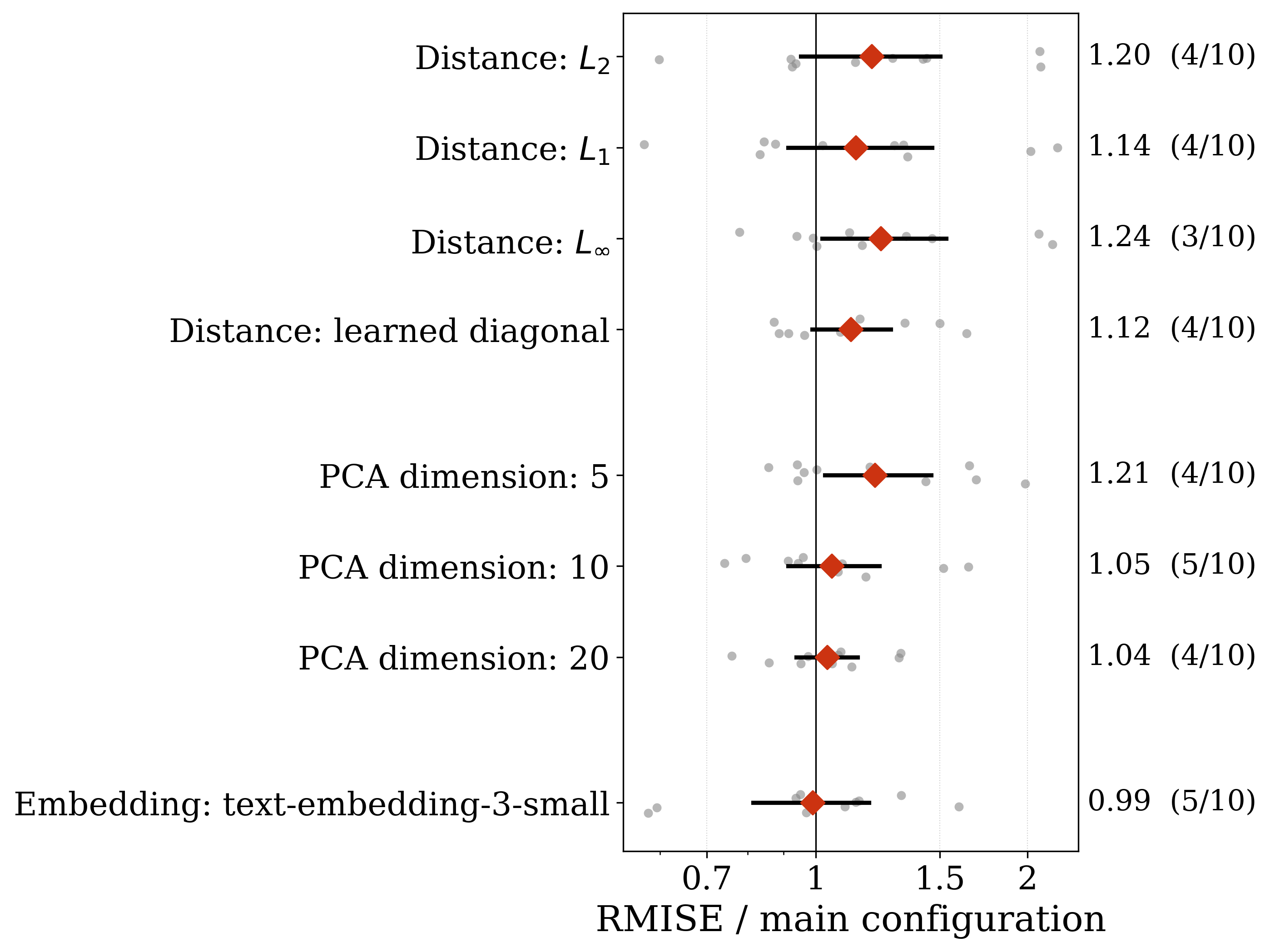}\par\medskip
\textbf{\small Air pollution}\par\smallskip
\includegraphics[width=0.7\linewidth]{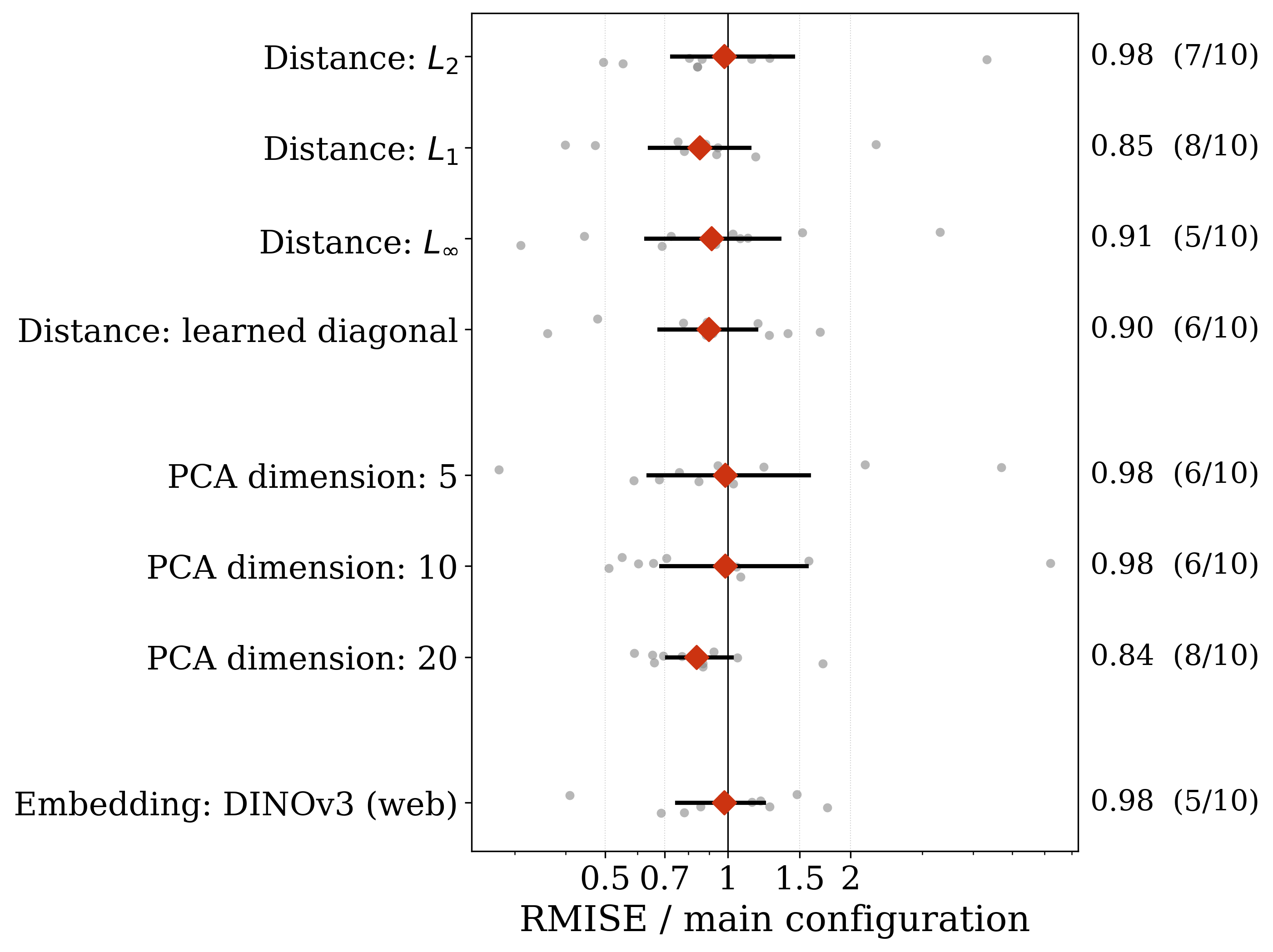}
\caption{Sensitivity of kernel weighting to the embedding distance, PCA dimension, and embedding model. Each row compares one alternative configuration with the main configuration (learned low-rank distance, PCA dimension 25, and ClinicalBERT or DINOv3-satellite embeddings) by the ratio of their RMISE, averaged over $N_0 \in \{5, 10, 20, 50, 100\}$ for each target (grey dots). Diamonds show the geometric mean over the ten targets with a 95\% bootstrap confidence interval; ratios below one favor the alternative. The right column gives the number of targets for which the alternative is more accurate.}
\label{fig:sens-forest}
\end{figure}

Figure~\ref{fig:sens-forest} summarizes all comparisons with the main configuration across the ten target tasks of each experiment.

\clearpage

\subsection{Embedding model}
To assess sensitivity to the choice of embedding model in the MIMIC-Sepsis experiment, Figure \ref{fig:sens-forest} compares the performance of the kernel weighting estimator using embeddings from the ClinicalBERT and OpenAI's text-embedding-3-small model. %
Neither embedding model performs significantly better on average across the ten target tasks. %

In the air pollution experiment, Figure \ref{fig:sens-forest} compares the DINOv3-satellite model, pretrained on satellite images, with the DINOv3-web model, pretrained on general web images. %
Neither embedding model performs significantly better on average across the ten target tasks.

\subsection{Embedding distance}
Figure \ref{fig:sens-forest} compares the performance of the kernel weighting estimator in the MIMIC-Sepsis experiment using the learned low-rank distance and several alternative distances. The learned low-rank distance has the lowest RMISE on average for $N_0 \le 100$, while the other distances have $12$--$24\%$ higher RMISE on average across targets.  %

Figure \ref{fig:sens-forest} compares the same set of distances in the air pollution experiment. Here every alternative embedding distance has lower RMISE than the learned low-rank distance on average for $N_0 \le 100$, from $2\%$ lower ($\ell_2$) to $15\%$ lower ($\ell_1$). With relatively flat outcome models, the source task outcome model discrepancies may be too noisy to learn a distance that generalizes well to the target.

\subsection{PCA dimension}
Figure \ref{fig:sens-forest} shows how performance varies with the PCA dimension in the MIMIC-Sepsis experiment. PCA dimension 25, the main configuration, has the lowest RMISE on average for $N_0 \le 100$, while dimensions 20, 10, and 5 have $4\%$, $5\%$, and $21\%$ higher RMISE on average across targets.

In the air pollution experiment (Figure \ref{fig:sens-forest}), PCA dimension 20 gives the lowest RMISE on average over $N_0 \le 100$, about $16\%$ below the main configuration (PCA dimension 25). Dimensions 5 and 10 are within $2\%$ of the main configuration.

\subsection{Additional analyses}
\label{suppsec:additional}

\paragraph{Embeddings versus hand-crafted task descriptors.} Table~\ref{tab:descriptor-ablation} compares pooling with descriptors and kernel weighting, using embeddings alone or combined with descriptors, with naive pooling. Pooling with descriptors does not outperform naive pooling. Kernel weighting with embeddings, alone or combined with descriptors, roughly halves RMISE relative to pooling with descriptors in MIMIC-Sepsis and reduces it by about a fifth in air pollution. Combining descriptors and embeddings gives the best mean rank at every $N_0$ (tied once).

\begin{table}[!ht]
\centering
\caption{RMISE relative to naive pooling (geometric mean over the 10 target tasks of the per-target ratio; below 1 = more accurate) and mean rank among these four methods (1 = best; standard error across targets in parentheses). Bold: best mean rank.}
\label{tab:descriptor-ablation}
\small
\begin{tabular}{rcccccc}
\toprule
 & \multicolumn{2}{c}{Pooling with descriptors} & \multicolumn{2}{c}{Kernel weighting} & \multicolumn{2}{c}{\makecell[c]{Kernel weighting\\(embeddings + descriptors)}} \\
\cmidrule(lr){2-3}\cmidrule(lr){4-5}\cmidrule(lr){6-7}
$N_0$ & Ratio & Rank & Ratio & Rank & Ratio & Rank \\
\midrule
\multicolumn{7}{c}{\textit{MIMIC-Sepsis}} \\
\midrule
5 & 2.18 & 3.2 (0.4) & 1.02 & 2.5 (0.3) & 0.93 & \textbf{2.1} (0.3) \\
10 & 1.92 & 3.2 (0.4) & 0.89 & 2.2 (0.2) & 0.81 & \textbf{1.8} (0.4) \\
20 & 1.74 & 3.2 (0.4) & 0.91 & 2.2 (0.2) & 0.81 & \textbf{1.9} (0.3) \\
50 & 1.51 & 3.3 (0.3) & 0.90 & 2.2 (0.2) & 0.80 & \textbf{1.9} (0.3) \\
100 & 1.28 & 3.1 (0.4) & 0.90 & 2.3 (0.3) & 0.82 & \textbf{2.0} (0.3) \\
\midrule
\multicolumn{7}{c}{\textit{Air pollution}} \\
\midrule
5 & 1.01 & 2.8 (0.4) & 0.86 & 2.4 (0.4) & 0.81 & \textbf{2.1} (0.3) \\
10 & 1.01 & 2.8 (0.4) & 0.85 & 2.4 (0.4) & 0.80 & \textbf{2.1} (0.3) \\
20 & 1.01 & 2.7 (0.4) & 0.83 & 2.4 (0.4) & 0.78 & \textbf{2.1} (0.3) \\
50 & 1.01 & 2.9 (0.4) & 0.80 & \textbf{2.1} (0.3) & 0.74 & \textbf{2.1} (0.3) \\
100 & 1.01 & 3.1 (0.4) & 0.76 & 2.2 (0.4) & 0.72 & \textbf{1.9} (0.3) \\
\bottomrule
\end{tabular}
\end{table}

\paragraph{Task-specific outcome model and reference estimator.} In MIMIC-Sepsis, we compare all methods against full-data reference models fit with spline ridge regression, gradient-boosted trees, or quadratic regression, and separately rerun all methods with boosted trees or quadratic regression as the task-specific outcome model (Table~\ref{tab:outcome-reference}). The results are robust to the reference estimator. However, the outcome model matters. With boosted trees, kernel weighting still improves on target-only estimation but ranks behind naive pooling and pooling with descriptors, likely because boosted fits to small source tasks yield high-variance estimates, whereas pooling fits one model to all source data.

\begin{table}[!ht]
\centering
\caption{MIMIC-Sepsis: mean rank by RMISE among six methods (1 = best), averaged over $N_0 \le 100$ and the ten target tasks, for each task-specific outcome model and full-data reference estimator. Bold: best in each row.}
\label{tab:outcome-reference}
\small
\resizebox{\linewidth}{!}{%
\begin{tabular}{llcccccc}
\toprule
Outcome model & Reference & \makecell[c]{Kernel\\weighting} & \makecell[c]{Naive\\pooling} & \makecell[c]{Pooling with\\descriptors} & \makecell[c]{Pooling with\\embeddings} & \makecell[c]{Meta-\\learning} & Target-only \\
\midrule
Spline ridge & Spline ridge & \textbf{1.9} & 2.2 & 3.8 & 4.3 & 4.2 & 4.6 \\
 & Boosted trees & \textbf{1.7} & 2.0 & 3.8 & 4.6 & 4.3 & 4.6 \\
 & Quadratic regression & \textbf{1.9} & 2.2 & 3.5 & 4.5 & 4.3 & 4.6 \\
\addlinespace
Boosted trees & Spline ridge & 3.5 & \textbf{2.2} & \textbf{2.2} & 3.3 & 4.0 & 5.8 \\
 & Boosted trees & 3.3 & 2.3 & \textbf{2.2} & 3.4 & 4.2 & 5.7 \\
 & Quadratic regression & 3.4 & 2.2 & \textbf{2.1} & 3.3 & 4.1 & 5.7 \\
\addlinespace
Quadratic regression & Spline ridge & \textbf{1.8} & 2.3 & 3.8 & 4.2 & 4.2 & 4.7 \\
 & Boosted trees & \textbf{1.6} & 2.2 & 3.6 & 4.4 & 4.3 & 4.8 \\
 & Quadratic regression & \textbf{1.7} & 2.3 & 3.7 & 4.4 & 4.3 & 4.7 \\
\bottomrule
\end{tabular}}
\end{table}

\end{document}